\documentclass[%
 amsmath,amssymb,
 aps, physrev,
]{revtex4-2}

\usepackage{xcolor}
\usepackage{graphicx}
\usepackage{dcolumn}
\usepackage{bm}

\begin{document}

\preprint{APS/123-QED}

\title{\textbf{A mixing-length perspective on the logarithmic law of mean velocity in canonical wall-bounded turbulence} 
}%

\author{Wei-Tao Bi}
 \email{Contact author: weitaobi@pku.edu.cn}
\affiliation{Department of Mechanics and State Key Laboratory for Turbulence and Complex Systems, School of Mechanics and Engineering Science, Peking University, Beijing 100871, China
}%

\date{\today}

\begin{abstract}
Prandtl's mixing-length hypothesis provides a classical route to the mean-velocity logarithmic law, but existing full-profile formulations do not capture the non-monotonic behavior of the log-law indicator function observed at high Reynolds numbers. Here, we revisit this hypothesis within Millikan's asymptotic overlap framework and develop a multilayer scaling model for the full mixing-length profile in canonical wall-bounded turbulence. The formulation extends the structure ensemble dynamics theory and Cantwell's mixing-length model by introducing a first-order shear-stress weighting and anomalous mesolayer scalings, together with crossover functions connecting the near-wall, overlap, bulk, and core regions. Analysis of channel-flow direct numerical simulation data suggests a sublinear layer and an overlying superlinear layer within the mesolayer. The sublinear layer underlies the near-wall dip of the log-law indicator function, whereas the superlinear layer is associated with its second near-wall peak and subsequent decrease in pipe and channel flows. Beyond these transition layers, the mixing length approaches a stress-weighted linear scaling, allowing the asymptotic logarithmic region to emerge at $Re_\tau\sim O(10^4)$ and extend progressively with increasing inner--outer scale separation. With Reynolds-number-independent parameters, the model reproduces mean-velocity profiles across experimental and numerical datasets for pipes, channels, and zero-pressure-gradient turbulent boundary layers and improves on previous mean-velocity models and baseline mixing-length models in representing the undulation of the log-law indicator function. These results provide a possible mixing-length interpretation of the two logarithmic regions identified in the previous analysis and distinguish between the baseline near-wall coefficient and the K\'{a}rm\'{a}n constant. The framework does not independently determine the K\'{a}rm\'{a}n constant; instead, it offers a falsifiable structural description of the finite-Reynolds-number approach to the logarithmic law.
 
\end{abstract}

\maketitle


\section{\label{sec:Intro}Introduction}
The logarithmic law of the streamwise mean velocity in the overlap region of canonical wall-bounded turbulent flows [e.g., pipe and channel flows, and zero-pressure-gradient (ZPG) turbulent boundary layers (TBLs)] is one of the two theoretical totemic results in turbulence research \cite{Voyage}. Compared with the other landmark, the scaling laws in homogeneous isotropic turbulence, the log law finds more direct and widespread applications in fluid engineering. In particular, many wall functions and eddy-viscosity closure models are built on the log law \cite{Wilcox2006}, whose validity determines the accuracy of model predictions, particularly under high-Reynolds-number conditions. However, nearly a century after its original formulation, the log law remains a subject of intense debate regarding its universality and the exact value of the K\'{a}rm\'{a}n constant \cite{MarusicPoF2010,Smits2011,Sreeni2025}. 

The canonical derivation of the log law originates from Millikan's dimensional analysis framework \cite{Millikan1938}. Specifically, at sufficiently large Reynolds numbers, the near-wall mean velocity becomes independent of the outer scale and admits a universal wall function \cite{Prandtl1925}. Conversely, the outer-region mean velocity becomes independent of the viscous scale and obeys a universal defect law \cite{Karman1930}. Millikan argued that these two asymptotic profiles match in a particular form within an intermediate overlap region, resulting in the log law of the wall. Although the matching ansatz has been questioned and alternative forms have been proposed \cite{Barenblatt}, Millikan's argument remains the canonical theoretical framework for the overlap-region mean velocity \cite{Panton2007,Pirozzoli2014}, and presents the foundation of the current work.

Nevertheless, the log law encounters several practical problems. First, a body of literature has reported different values of $\kappa$, the von K\'{a}rm\'{a}n constant in the log-law coefficient, spanning 0.37--0.44 across channels, pipes and ZPG TBLs \cite{Nagib2008,MN2023}, a spread far larger than the error bars of any individual study. Second, the log-law indicator function departs from a plateau by roughly 8\% at a friction Reynolds number ($Re_\tau$) of $10^4$, an excursion equivalent to $\kappa$ ranging from 0.36 to 0.42 within a single profile \cite{Luchini2017,Heinz2018,Cantwell2019,MN2023}. Third, a separated logarithmic region wider than one decade in wall units is not reached below $Re_\tau=10^5$, beyond the reach of most facilities \cite{Vallikivi2015,Monkewitz2021}. 

In response to these persistent discrepancies, a broad spectrum of theoretical interpretations and corrected formulations, tested by a series of high-Reynolds-number experiments \cite{Smits2022,Zagarola1998,Willert2017,Furuichi2018,DeGraaff2010,Vallikivi2015,Vincenti2013,Marusic2015,Carlier2005,Winkel2010,Osterlund2000,Ono2025}
and direct numerical simulations (DNSs) \cite{Bernardini2014,LeeMoser2015,Yamamoto2018,Hoyas2022,Yamamoto2026,YaoJ2023,Pirozzoli2021,Schlatter2010,Sillero2013}, have been proposed over the past decades. Proponents of universality interpret deviations in mean-velocity data from a universal log law differently. Smits et al. \cite{Smits2022,Zagarola1998,McKeon2004,Bailey2014} emphasized that measurement uncertainties significantly limit assessments of the log law and the K\'{a}rm\'{a}n constant. Marusic et al. \cite{Marusic2013Rapid} argued that departures from pure logarithmic behavior at moderate Reynolds numbers are finite-Reynolds-number effects rather than evidence against universality. Luchini \cite{Luchini2017,Luchini2018} proposed that the log law is universal across pipe, channel, and plane-Couette flows, with the reported geometric discrepancies arising from a universal higher-order correction due to the driving pressure gradient. She et al. \cite{she2017quantifying} proposed that $\kappa$ is a Lie-group invariant and independent of Reynolds number and flow geometry, with its scatter arising from arbitrary selection of overlap-region bounds. Heinz \cite{Heinz2024} argued that $\kappa$ is associated with entropy and the universality of the log law follows from physical realizability, whereas the reported non-universality of $\kappa$ is an artifact of simplified analysis that violates stress-realizability or entropy constraints, not a property of the data. 

In contrast, a body of literature holds the opposite view. In particular, the logarithmic form itself has been challenged. Based on an incomplete-similarity argument, Barenblatt et al. \cite{Barenblatt1997,Barenblatt} proposed that the overlap-region velocity obeys a Reynolds-number-dependent power law rather than a universal log law. George and coworkers \cite{GeorgeCastillo1997,George2007} argued from asymptotic analysis that, while the log law is theoretically well-founded for pipe and channel flows, a power law consistently describes TBLs. More recently, Dubrulle \cite{Dubrulle2024} noted that existing data cannot yet rule out an algebraic friction law for pipe flow, which, if confirmed, would open the possibility of dissipative singularities in pipe flows. The debate has recently extended from mean flow to second-order statistics. Chen and Sreenivasan \cite{ChenSreenivasan2021,ChenSreenivasan2022,ChenSreenivasan2023} argued that the dissipation of the streamwise velocity variance is bounded, so that the turbulence intensity approaches a finite asymptotic state via a defect power law, rather than the logarithmic dependence predicted by the Townsend--Perry attached-eddy model \cite{Townsend1976,Marusic2019}.

The second line of criticism accepts the existence of a logarithmic region but questions its universality. A substantial body of work has argued that the classical two-layer picture underlying the log law is incomplete due to an intermediate mesolayer with residual viscous effects within the conventional overlap region \cite{LongChen1981,Afzal1982,Afzal1984,SreenivasanSahay1997}. George and co-workers \cite{GeorgeCastillo1997,Wosnik2000} attributed it to incomplete separation of energy-containing and dissipative scales, rendering $\kappa$ Reynolds-number dependent and only asymptotically constant. The same layer emerges from the mean momentum balance \cite{Wei2005} and from streamwise turbulence intensity data \cite{Hultmark2012,Vallikivi2015,chen2018quantifying}, whose logarithmic variation sets in only beyond the mesolayer. The mesolayer thus delays the truly inertial logarithmic region and offers a structural explanation for the scatter in the reported $\kappa$ values. Monkewitz \cite{Monkewitz2017} reached a related conclusion from the opposite, outer side: the mean-velocity profile contains an interior logarithmic region, with which the universal $\kappa$ should be identified, followed by an exterior genuine logarithmic region whose slope is flow-dependent, so that fits straddling both yield intermediate scattered values. Moreover, the genuine overlap log law sets in only at $y^+ = O(10^3)$, requiring Reynolds numbers beyond the reach of most facilities \cite{Monkewitz2021}.

To capture deviations from a universal log law, a pragmatic branch of literature retains the logarithm but embeds it in modified or composite forms, which includes shifting the virtual origin in the logarithm \cite{Buschmann2009}, appending correction terms \cite{Afzal1976} (particularly a linear term  \cite{Luchini2017,MN2023}), employing empirical wall functions \cite{van1956turbulent,Spalding1961}, and constructing composite profiles combining an inner profile with an outer wake \cite{coles1956law,Nickels2004,MCN2007,Panton2007,Luchini2018,Heinz2018}. These formulations have been used to extract $\kappa$ from the measured profiles. Because each functional form redistributes the same data between $\kappa$ and its accompanying constants, the inferred value depends as much on the adopted formula as on the data themselves.

In general, although a large body of literature has accumulated over the years, the debate about the log law of the wall and the K\'{a}rm\'{a}n constant remains largely inconclusive. What is missing is not another fit to the empirical data, but a mean-flow closure whose inner-layer structure produces the overlap behavior in all flows at once, with parameters that do not vary with Reynolds number. This work addresses this long-standing problem following Prandtl's mixing-length approach, which represents an alternative understanding of the log law.

Prandtl derived the log law based on his mixing-length hypothesis \cite{Prandtl1932}. For parallel turbulent flows, he modeled the Reynolds shear stress with the mixing length, and the log law follows from two postulates for the overlap region: a Reynolds shear stress of unity, and a linear scaling of the mixing length. Although widely adopted in textbooks for its simplicity and intuitive physical picture, the mixing-length account of the log law has recognized limitations. In particular, the linear scaling applies to the overlap region, so its validation is as elusive as that of the velocity log law itself. The coefficient $\kappa$ in the mixing length hypothesis is sensitive to pressure gradients in TBLs, in contrast to the K\'{a}rm\'{a}n constant in the velocity log law \cite{Skare1994exp,Bi2026}. In pipes and channels, the Reynolds shear stress deviates non-negligibly from unity near the upper edge of the overlap region \cite{George2007}. Nevertheless, the mixing length concept remains a valuable diagnostic tool in turbulence research, and substantial progress has been made in recent years toward its full-profile formulation across different flow geometries.

Two full-profile mixing-length formulations are worth noting: She et al.'s Lie-group-based model \cite{she2017quantifying} and Cantwell's universal velocity profile \cite{Cantwell2019,Subrahmanyam2022}, both being used to examine the universality of the K\'{a}rm\'{a}n constant, the extent of the log-law region, and the high-Reynolds-number scaling of the mean velocity. However, She et al. reported $\kappa=0.45$, significantly higher than the widely accepted range of the K\'{a}rm\'{a}n constant \cite{MarusicPoF2010}. Cantwell postulated a linear total-shear-stress distribution, which holds exactly in pipes and channels, but is only an approximation in TBLs. In addition, neither model reproduces the undulation of the log-law indicator function in the overlap region, and the reason is structural rather than quantitative.

In this work, we adopt the mixing-length approach to re-examine the log law of the wall in canonical wall turbulence. We propose an improved full-profile mixing-length formulation that incorporates anomalous mesolayer scaling effects and pressure-gradient influences, addressing key limitations of both the She et al. model and the Cantwell model. The proposed framework reproduces the high-Reynolds-number behaviors observed in high-quality experimental and numerical datasets for canonical wall turbulence. In particular, it captures the undulation of the log-law indicator function in the overlap region, providing a mixing-length interpretation of the two-logarithmic-region observation. The study helps reconcile apparent contradictions among recent modeling results, including the elevated K\'{a}rm\'{a}n constant reported in She et al.'s theory.

The remainder of the paper is organized as follows. Section \ref{sec:Baselinemodel} presents the baseline mixing-length models, including the formulations of She et al. and Cantwell, which are the foundations of the present work. Section \ref{sec:Observ} presents quantitative observations from DNS data and from predictions of representative velocity models in the literature. Both guide the current work. Section \ref{sec:Theor} develops a new multilayer scaling formulation for the mixing-length profile in canonical wall turbulence, based on three postulates. Section \ref{sec:Valid} validates the model predictions against experimental and numerical data. Section \ref{sec:Disc} discusses the achievements and limitations of the theory and describes future work. Section \ref{sec:Concl} provides concluding remarks. The model parameter determination and sensitivity analysis are presented in the Appendix. 

\section{\label{sec:Baselinemodel}Baseline mixing-length models}
This work extends the full-profile mixing-length formulations by She et al. and Cantwell. She et al. named their theory structure ensemble dynamics (SED). The SED theory constructs smooth analytical expressions for full mixing-length profiles in canonical wall-bounded turbulent flows \cite{she2017quantifying}. For channel and pipe flows, the expression is
 \begin{equation}
  \ell_m^+=\frac{\kappa_{\rm sed} {y_s^+}^{1/2}}{y_b^+}{y^+}^{3/2}\left[1+\left(\frac{y^+}{y_s^+}\right)^4\right]^{1/8}\left[1+\left(\frac{y^+}{y_b^+}\right)^4\right]^{-1/4}\frac{1-r^m}{m(1-r)Z_c}\left[1+\left(\frac{r_c}{r}\right)^2\right]^{1/4}.
  \label{eq:SEDmodel}
\end{equation}
In Eq. (\ref{eq:SEDmodel}), $\ell_m$ is the mixing length, $y$ is the wall-normal coordinate, and the superscript plus denotes normalization in wall units (e.g., $y^+=y/l_\nu$, with viscous length $l_\nu=\nu/u_\tau$, friction velocity $u_\tau=\sqrt{\tau_w/\rho}$, fluid density $\rho$, kinematic viscosity $\nu$, and wall shear stress $\tau_w$). $y_s^+=9.7$ and $y_b^+=41$ denote the thicknesses of the viscous sublayer and buffer layer, respectively. $r\mbox{=}1-y^*$, $y^*=y/\delta$, and $\delta$ represents the pipe radius or channel half-height (in TBLs, the boundary-layer thickness $\delta_{99}$). $m=4$ for channel flows (and ZPG TBLs), and $m=5$ for pipe flows. $Z_c=(1+r_c^2)^{1/4}$, and $r_c$ is the dimensionless extent of the turbulent core: She et al. estimated that $r_c=0.27$ in channel flows, and could be greater in pipes. $\kappa_{\rm sed}$ is the K\'{a}rm\'{a}n constant in the SED. She et al. reported $\kappa_{\rm sed}=0.45$, invariant with flow geometry and Reynolds number \cite{she2017quantifying}.

Equation (\ref{eq:SEDmodel}) captures a five-layer scaling structure for $\ell_m$: in the viscous sublayer ($y^+{\rm \ll} y_s^+$), $\ell_m{\rm \propto} y^{3/2}$, satisfying the wall constraint; in the buffer layer ($y_s^+{\rm \ll} y^+{\rm \ll} y_b^+$), $\ell_m{\rm \propto} y^2$, consistent with the near-wall scaling of the van Driest damping function \cite{van1956turbulent}; in the overlap region ($y_b^+{\rm \ll} y^+{\rm \ll}\delta^+$), $\ell_m\mbox{=}\kappa_{\rm sed} y$, following Prandtl's mixing-length hypothesis; in the bulk-flow region ($y_b^+{\rm \ll} y^+<\delta^+$), $\ell_m\approx\frac{\kappa_{\rm sed}}{m} \delta$, exhibiting a plateau; near the channel/pipe centerline ($y^+\to\delta^+$), $\ell_m^+\propto r^{-1/2}$, obeying the symmetry constraint. 

Cantwell et al. \cite{Cantwell2019,Subrahmanyam2022} proposed an alternative and simplified full-profile mixing-length model, expressed as
 \begin{equation}
  \ell_m^+=k y^+\left[1-e^{-(y^+/A)^m}\right]\left[1+\left(\frac{y}{b\delta}\right)^n\right]^{-1/n},
  \label{eq:Cantwellmodel}
\end{equation}
where $k$, $A$, $m$, $b$, and $n$ are empirical parameters optimized to match velocity profiles in different flow geometries, Reynolds numbers, and pressure gradients. However, Subrahmanyam et al. \cite{Subrahmanyam2022} showed that averaging $k$, $A$, $m$, $b$, and $n$ across datasets at different Reynolds numbers can accurately predict mean velocity profiles over a wide range of Reynolds numbers. For the average values (which we use in this work) of the five parameters in pipes, channels, and ZPG TBLs, the readers are directed to Table 1 in \cite{Subrahmanyam2022}. 

Based on the mixing-length formulation, the mean velocity can be predicted as follows. The mean momentum equation of a canonical wall-bounded turbulent flow is
\begin{equation}
  \tau^+ \equiv\frac{{\rm d} u^+}{{\rm d} y^+}-\left<{u'v'}\right>^+,
  \label{eq:tau}
\end{equation}
where $\tau^+$ is the dimensionless total shear stress, $u^+$ the streamwise mean velocity, and $-\left<{u'v'}\right>^+$ the Reynolds shear stress, modeled with the mixing length as $-\left<{u'v'}\right>^+=[\ell_m^+({{\rm d} u^+}/{{\rm d} y^+})]^2$. In channel and pipe flows, $\tau^+=1-{y^+}/{\mathrm{Re}_\tau}$, where $\mathrm{Re}_\tau=\delta^+$. In ZPG TBLs, $\tau^+$ has no exact formulation, and Cantwell used the pipe- and channel-flow formulation as an approximation. Using a dimensional argument, Chen et al. \cite{ChenXi2019} proposed $\tau^+=1-\left({y^+}/{\mathrm{Re}_\tau}\right)^{3/2}$ in ZPG TBLs, which we apply here. Note that this relationship has been validated against DNS data in \cite{ChenXi2019,ZhengBi2025}. Zheng et al. \cite{ZhengBi2025} have further extended this 3/2 defect scaling to describe the total shear stress in equilibrium adverse-pressure-gradient TBLs. Substituting the Reynolds shear stress with the mixing-length closure, the mean shear can be solved as
 \begin{equation}
  \frac{{\rm d} u^+}{{\rm d} y^+}=  \frac{{ - 1 + \sqrt {1+4{\tau ^{\rm{ + }}}{{ {\ell_{m}^+}}^2}} }}{{2{{ {\ell_{m}^+}}^2}}}.
  \label{eq:dudy_model}
\end{equation}
The mean velocity profile can then be derived by integrating Eq. (\ref{eq:dudy_model}) from the wall.

\begin{table}
\caption{\label{tab:cases} Datasets of the canonical wall turbulence used in this work. In the Case column, ``Ch'' represents channel, ``P'' represents pipe, ``PSP'' represents the Princeton SuperPipe \cite{Zagarola1998}, ``HiReff'' represents the High Reynolds number actual flow facility in Japan  \cite{Furuichi2015,Furuichi2018}, ``MTLKTH'' represents the Minimum Turbulence Level wind tunnel at KTH \cite{Osterlund2000}, ``HRTF'' represents the Princeton High Reynolds number Testing Facility \cite{Vallikivi2015}, and ``ICET'' represents the International Collaboration on Experimental Turbulence experimental program \cite{Bailey2013}. In the Method column, ``LDV'' denotes laser Doppler velocimetry, and ``NSTAP'' denotes nanoscale thermal anemometry probe. The cases employed to calibrate model parameters and to assess parameter sensitivity are marked. Unmarked cases are used for independent validation of the present model.}
\begin{ruledtabular}
\begin{tabular}{lcccc}
     Case & Type  & $\mathrm{Re}_\tau$ & Method  & Reference  \\[3pt]
\hline
     Ch-1k & Channel & 1001 & DNS & Lee \& Moser \cite{LeeMoser2015} \\
     Ch-2k & Channel & 1995 & DNS & Lee \& Moser \cite{LeeMoser2015}\\
     Ch-5k & Channel & 5186 & DNS & Lee \& Moser \cite{LeeMoser2015}\\
     Ch-8k & Channel & 7987 & DNS & Yamamoto \& Tsuji \cite{Yamamoto2018}\\
     Ch-10k & Channel & 10049 & DNS & Hoyas et al. \cite{Hoyas2022}\\
     Ch-16k & Channel & 15995 & DNS & Yamamoto \& Tsuji \cite{Yamamoto2026}\\
     P-1k\footnotemark[1] & Pipe & 998 & DNS & Yao et al. \cite{YaoJ2023}\\
     P-2k\footnotemark[1] & Pipe & 2001 & DNS & Yao et al. \cite{YaoJ2023}\\
     P-5k\footnotemark[1] & Pipe & 5197 & DNS & Yao et al. \cite{YaoJ2023}\\
     PSP-$\mathrm{Re}_\tau$\footnotemark[1] & Pipe & 851-529k  & Pitot tube & McKeon et al. \cite{McKeon2004,McKeon2002,McKeon2003} \\
     HiReff-$\mathrm{Re}_\tau$  & Pipe & 1k-20k   & LDV & Ono et al. \cite{Ono2022,Ono2023} \\
     TBL-1k & TBL & 1272 & DNS & Schlatter \& {\"O}rl{\"u} \cite{Schlatter2010}\\ 
     TBL-2k\footnotemark[2] & TBL & 1989 & DNS & Sillero et al. \cite{Sillero2013} \\
     MTLKTH-$\mathrm{Re}_\tau$ & TBL & 1k-8.5k & Hot wire & {\"O}sterlund et al. \cite{Osterlund2000}\\
     ICET-$\mathrm{Re}_\tau$ & TBL & 3.5k-19.5k & Pitot tube & Bailey et al. \cite{Bailey2013} \\
     HRTF-$\mathrm{Re}_\tau$ & TBL & 2.6k-72.5k & NSTAP, Pitot tube & Vallikivi et al. \cite{Vallikivi2015} \\
\end{tabular}
\end{ruledtabular} 
\footnotetext[1]{Cases employed to calibrate model parameters $\zeta$ and $y_{\rm log-}^+$ in pipe flows and to assess sensitivity of all parameters.}
\footnotetext[2]{Case employed to calibrate parameter $b$ in ZPG TBLs.}
\end{table}

\section{\label{sec:Observ}Quantitative observations}
In this section, we investigate the mean-flow behavior of channel flows using DNS data at different Reynolds numbers. We also compare DNS data with recently developed representative velocity models. By doing so, we show fine structures and scaling behaviors exhibited by the data but missed by the previous models. The datasets used in this study were collected from the literature, and the details are shown in Table \ref{tab:cases}.

\begin{figure}
    \centering
    \includegraphics[width=0.48\linewidth]{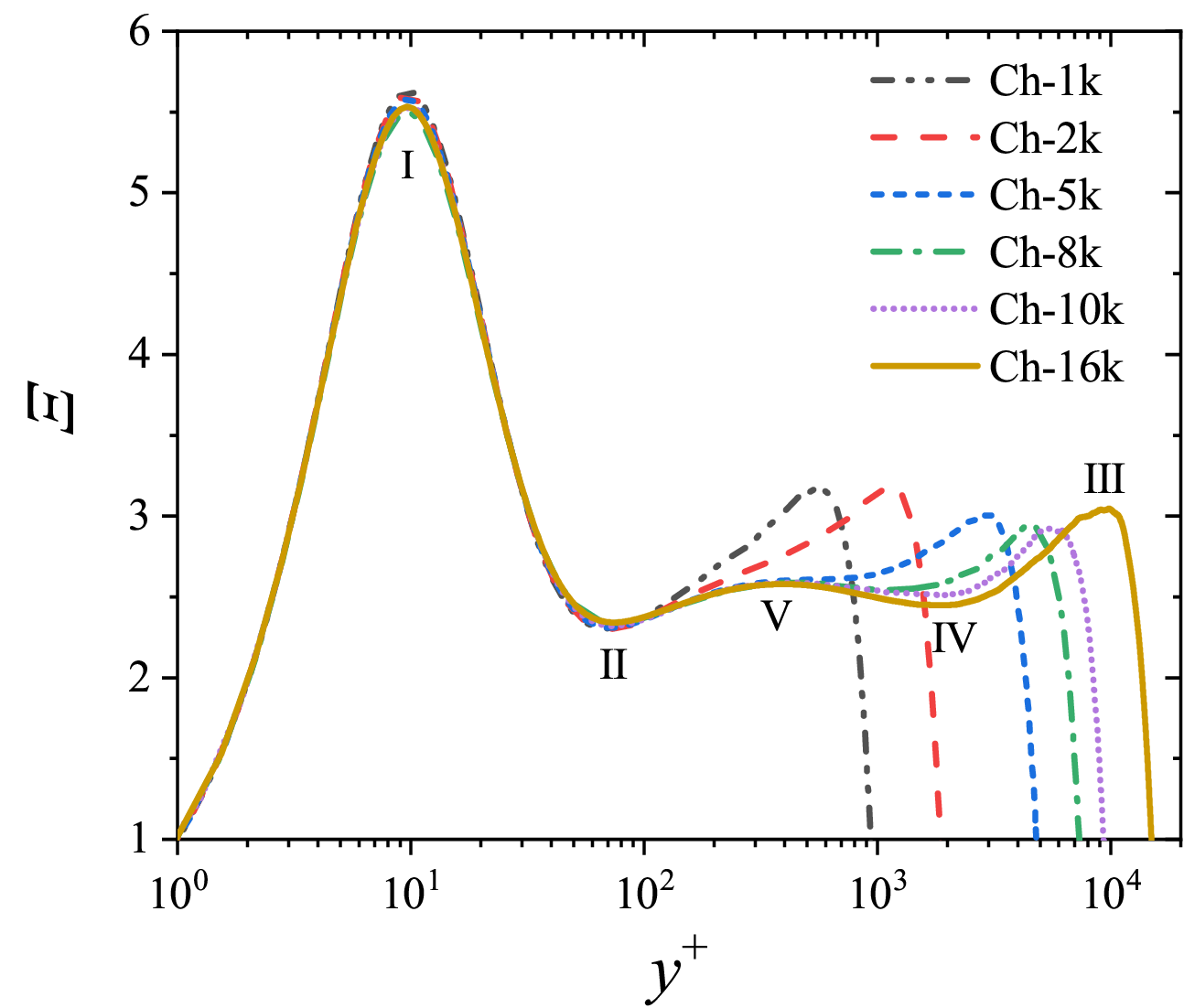}
    \includegraphics[width=0.48\linewidth]{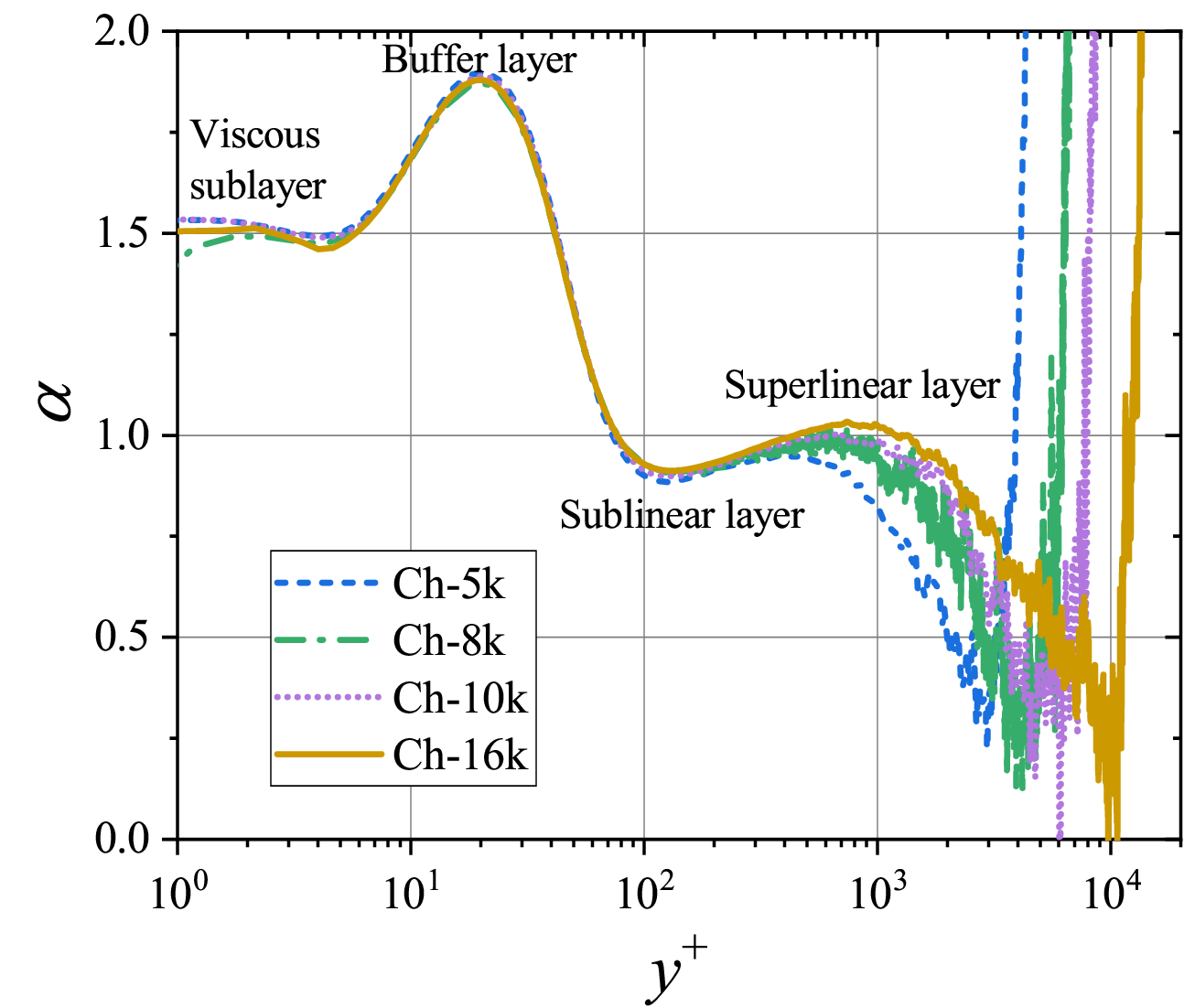}
    \\(a)\quad\quad\quad\quad\quad\quad\quad\quad\quad\quad\quad\quad\quad\quad\quad\quad\quad\quad\quad(b)\\
 \caption{Profiles of (a) the log-law indicator function $\mathit{\Xi}=y^+\frac{{\rm d}u^+}{{\rm d}y^+}$ and (b) the local scaling exponent $\alpha=\frac{{\rm dlog}(\ell_m^+)}{{\rm dlog}(y^+)}$ of the mixing length for channel flows at different Reynolds numbers. In (a), following Cantwell \cite{Cantwell2019}, I, II, III, IV, and V mark the locations with local maximum or minimum values of $\mathit{\Xi}$ for case Ch-16k.}
 \label{fig:diag_multilayer}
\end{figure}

Figure \ref{fig:diag_multilayer}(a) shows the profiles of the log-law indicator function, $\mathit{\Xi}=y^{+}{\mathrm d}u^{+}/{\mathrm d}y^{+}$, in turbulent channel flows with friction Reynolds numbers $\mathrm{Re}_{\tau}$ ranging from $10^{3}$ to $1.6\times10^{4}$ (Table~\ref{tab:cases}). Near the wall, $\mathit{\Xi}$ rises steeply across the viscous sublayer and reaches a sharp local maximum near its outer edge, then decreases rapidly through the buffer layer. A local minimum then appears at $y_{\rm II}^+\approx70$, above the buffer layer (i.e., within the mesolayer); this minimum is discernible at all Reynolds numbers considered, and its position is essentially independent of $\mathrm{Re}_{\tau}$, exhibiting inner invariance. The recovery of $\mathit{\Xi}$ above $y_{\rm II}^+$ is interrupted by a second local maximum emerging at $y_{\rm V}^+\approx400$ when $\mathrm{Re}_{\tau}$ is above $8\times10^{3}$; above $y_{\rm V}^+$, $\mathit{\Xi}$ decreases again into a second local minimum, before recovering toward the outer maximum in the wake region. Therefore, above moderate Reynolds numbers, an undulating structure with three local maxima and two local minima is developed for $\mathit{\Xi}$ in channel flows. In Fig. \ref{fig:diag_multilayer}(a), the local extrema are marked for the Ch-16k case following the convention of Cantwell \cite{Cantwell2019,Subrahmanyam2022}. The persistent excursions of $\mathit{\Xi}$ from II through V to IV indicate that the logarithmic law is not strictly satisfied in the overlap region. The plateau at $y_{\rm V}^+$ corresponds to a near-wall log-law region with a small but $\mathrm{Re}_{\tau}$-invariant $\kappa$, as identified by Monkewitz \cite{Monkewitz2017}, while the neighborhood of IV marks the second (conventional) log-law region, whose $\kappa$ decreases with increasing Reynolds number within the finite $\mathrm{Re}_{\tau}$ range shown in Fig. \ref{fig:diag_multilayer}(a).

Figure \ref{fig:diag_multilayer}(b) shows the corresponding profiles of the local scaling exponent of the mixing length, $\alpha={\rm d}\log(\ell_{m}^{+})/{\rm d}\log(y^{+})$. As the SED formulates, $\alpha$ tends to $3/2$ in the viscous sublayer and approaches $2$ in the buffer layer. Because the buffer layer has a finite extension (in the log coordinate), the asymptotic value $2$ is approached but never reached. Beyond the buffer layer, the behavior departs qualitatively from Prandtl's linear scaling formulated in the SED and Cantwell models: instead of decreasing monotonically toward unity, $\alpha$ drops slightly below unity, forming a sublinear layer with $\alpha\approx1-\gamma$ ($\gamma\sim O(0.1)$). Above the sublinear layer, the maximum value of $\alpha$ increases progressively with $\mathrm{Re}_{\tau}$: it first reaches unity, where the linear scaling is locally recovered, and then, interestingly, exceeds unity, marking the emergence of a superlinear layer. Because $\alpha$ in the Ch-16k case shows scattering only when $y^+>2000$, the observed superlinear trend for $\alpha>1$ appears real. The correspondence with Fig. \ref{fig:diag_multilayer}(a) is direct: the sublinear layer underlies the local minimum II of $\mathit{\Xi}$, whereas the superlinear layer is associated with its second peak V. Specifically, the following identity exists:
\begin{equation}
\alpha=1+\frac{1}{2}\frac{{\rm dlog}(-<u'v'>^+)}{{\rm dlog} y^+}-\frac{{\rm dlog}{\mathit{\Xi}}}{{\rm dlog} y^+}.
\end{equation}
When $Re_\tau$ is sufficiently large (as in the Ch-16k case), the Reynolds shear stress is nearly constant at $y_{\rm V}^+$ \cite{Yamamoto2026}. Therefore, a decreasing ${\mathit{\Xi}}$, which is a more robust behavior in Fig. \ref{fig:diag_multilayer}(a), indicates $\alpha>1$, and $y_{\rm V}^+$ corresponds to the thickness where $\alpha$ crosses unity. We hypothesize that the sublinear and superlinear layers together compose the mesolayer. Neither the SED theory nor the Cantwell model describes such a mesolayer scaling variation in the mixing length for channel flows.

\begin{figure}
    \centering
    \includegraphics[width=0.48\linewidth]{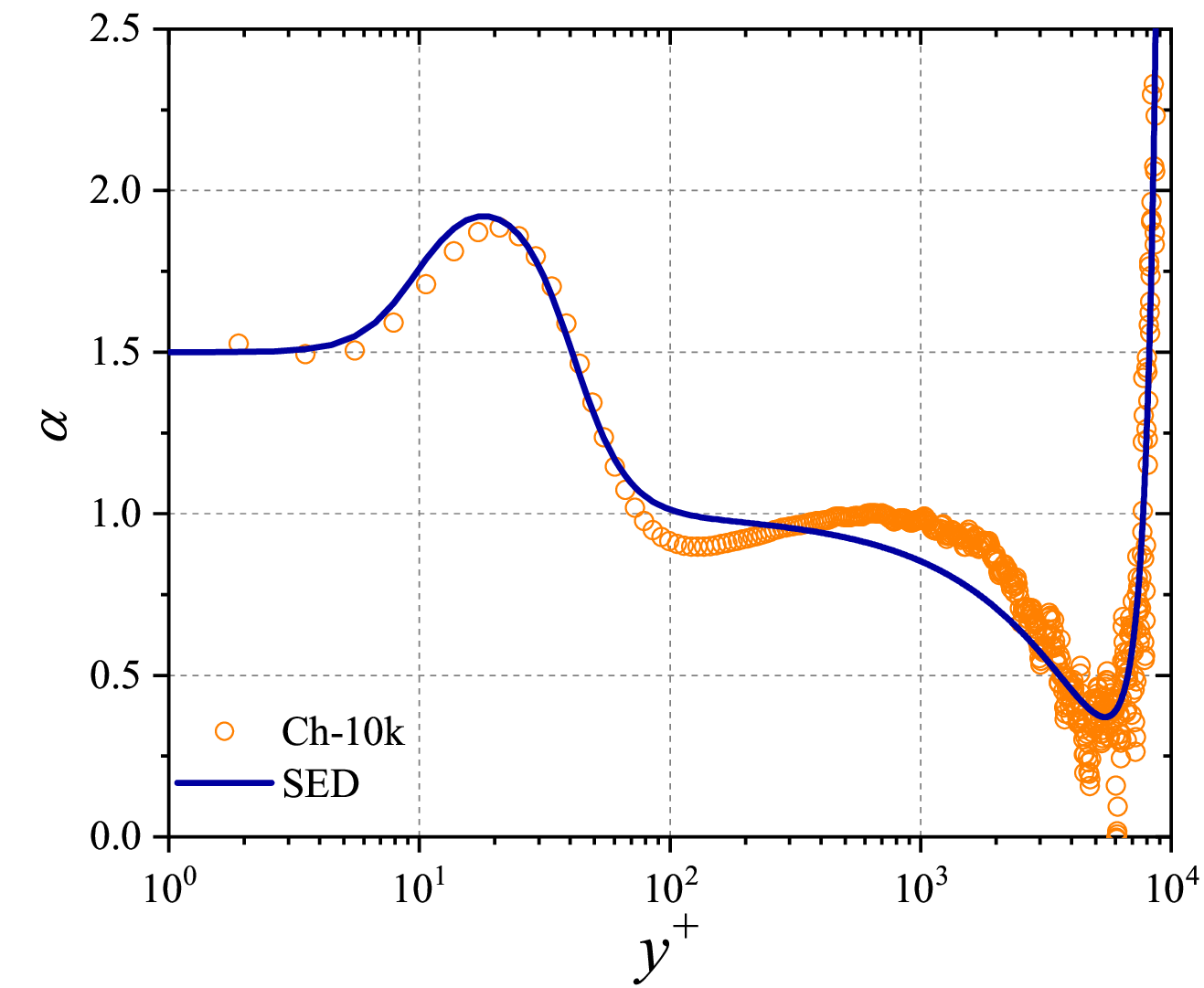}
    \includegraphics[width=0.48\linewidth]{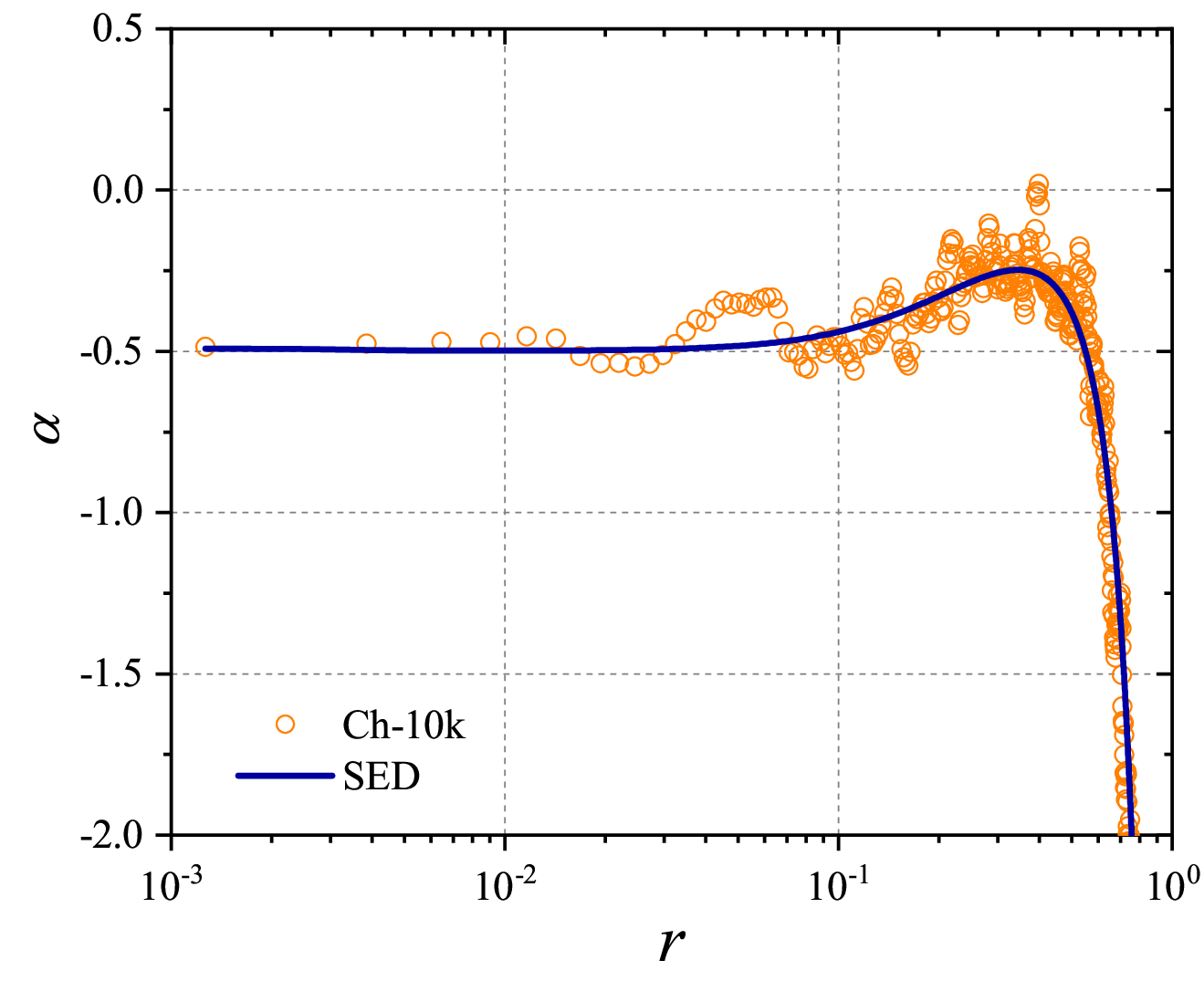}
    \\(a)\quad\quad\quad\quad\quad\quad\quad\quad\quad\quad\quad\quad\quad\quad\quad\quad\quad\quad\quad(b)\\
 \caption{Profiles of (a) $\alpha=\frac{{\rm dlog}(\ell_m^+)}{{\rm dlog}(y^+)}$ and (b) $\alpha=\frac{{\rm dlog}(\ell_m^+)}{{\rm dlog}(r)}$ in the inner coordinate $y^+$ and the outer coordinate $r$, respectively. Circles denote the DNS data for case Ch-10k, and solid lines show the SED predictions.}
 \label{fig:multilayer}
\end{figure}

To illustrate this point, Fig. \ref{fig:multilayer} compares the local scaling exponent of $\ell_{m}^{+}$ from the Ch-10k case with the SED prediction, using the inner coordinate $y^{+}$ in panel (a) and the outer coordinate $r=1-y^*$ in panel (b). The Reynolds number for this case, $\mathrm{Re}_{\tau}\approx10^{4}$, is chosen so that the thicknesses of the various scaling regions relative to the channel half-width are easy to identify. As seen in Fig. \ref{fig:multilayer}(a), the SED rather accurately captures the scaling behavior in the viscous sublayer and the buffer layer. Figure \ref{fig:multilayer}(b) further shows that the SED also reproduces the core-layer scaling near the channel centerline, where $\ell_{m}\propto r^{-1/2}$, as required by the symmetry constraint \cite{she2017quantifying}. However, the SED misses sublinear and superlinear variations across the mesolayer and underpredicts the mixing-length magnitude in the log-law and bulk regions. These observations suggest that the SED scaling laws can be retained in the viscous sublayer, the buffer layer, and the core layer, whereas they must be modified in the remaining regions.

\begin{figure}
    \centering
    \includegraphics[width=0.48\linewidth]{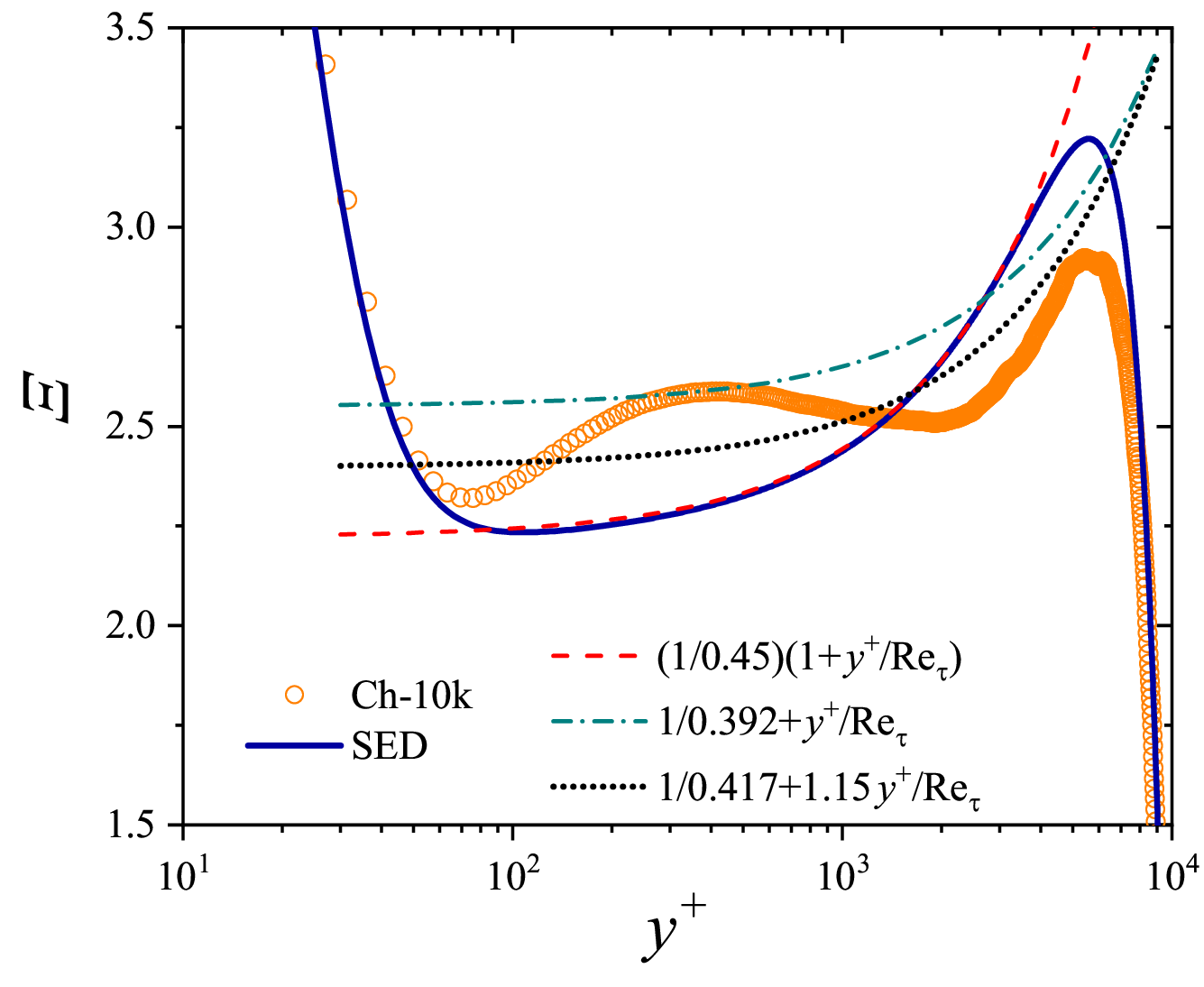}
    \includegraphics[width=0.48\linewidth]{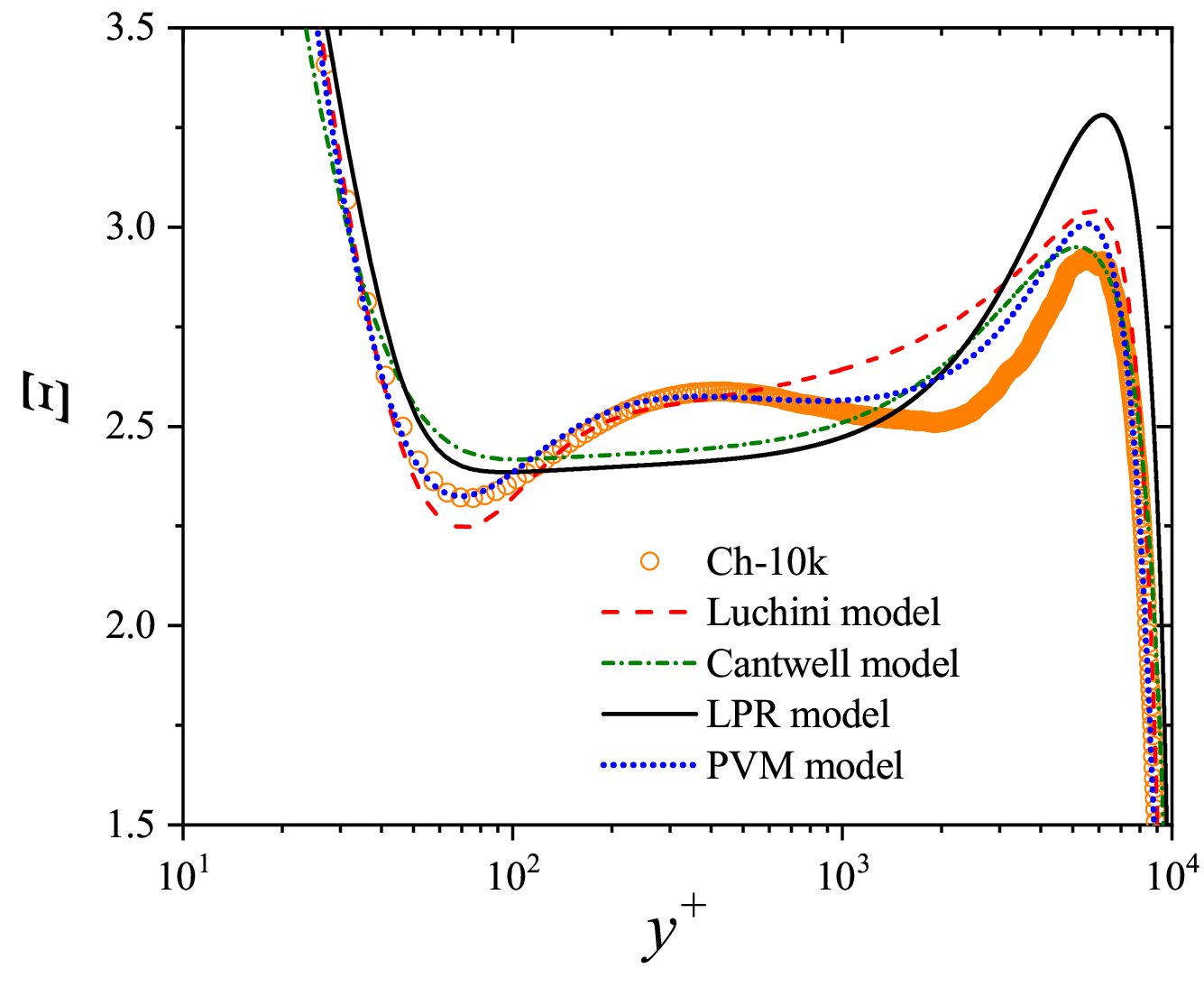}
    \\(a)\quad\quad\quad\quad\quad\quad\quad\quad\quad\quad\quad\quad\quad\quad\quad\quad\quad\quad\quad(b)\\
 \caption{The log-law indicator function $\mathit{\Xi}$ in the Ch-10k case (symbols), compared with various velocity models (lines). $\mathit{\Xi}=\frac{1}{0.392}+\frac{y^+}{{\mathrm Re}_\tau}$ is Luchini's model for channel flow \cite{Luchini2017} and $\mathit{\Xi}=\frac{1}{0.417}+1.15\frac{y^+}{{\mathrm Re}_\tau}$ comes from Monkewitz and Nagib's formulation \cite{MN2023}.}
 \label{fig:diag}
\end{figure}

Using the log-law indicator function $\mathit{\Xi}$, Fig. \ref{fig:diag} compares several representative mean-velocity models against the DNS data from case Ch-10k. Fig. \ref{fig:diag}(a) examines the SED prediction and the logarithmic-plus-linear formulations proposed by Luchini \cite{Luchini2017} and by Monkewitz and Nagib \cite{MN2023}. In the overlap region of channel flows, the SED's formulation [Eq. (\ref{eq:SEDmodel})] reverts to $\ell_m^+\approx\kappa_{\rm sed} y^+\frac{1-r^4}{4(1-r)}\approx\kappa_{\rm sed} y^+(1-\frac{3}{2}y^*)$. Because $-{\mathrm <}u'v'{\mathrm >}^+\approx1-y^*$, one derives that $\frac{{\rm d}u^+}{{\rm d}y^+}=\frac{\sqrt{-<u'v'>^+}}{\ell_m^+}\approx\frac{1+y^*}{\kappa_{\rm sed} y^+}$, which gives $u^+\approx\frac{1}{\kappa_{\rm sed}}{\rm ln} y^++\frac{1}{\kappa_{\rm sed}}\frac{y^+}{\mathrm{Re}_\tau}+B$ and $\mathit{\Xi}\approx \frac{1}{\kappa_{\rm sed}}+\frac{1}{\kappa_{\rm sed}}\frac{y^+}{\mathrm{Re}_\tau}$. Therefore, the SED predicts a linear profile for the log-law indicator function in the overlap region of channel flows, analogous to the proposals in \cite{Luchini2017} and \cite{MN2023}. However, the slope in the SED's log-law indicator function is much larger than those of the other two (Fig. \ref{fig:diag}(a)), which explains why $\kappa_{\rm sed}$ is larger than the conventional $\kappa$. 

Fig. \ref{fig:diag}(b) further examines representative full-profile models, namely the empirical velocity formulation by Luchini \cite{Luchini2018}, the mixing-length model by Cantwell \cite{Cantwell2019,Subrahmanyam2022}, the probabilistic velocity model (PVM) by Heinz \cite{Heinz2018,Heinz2019}, and the finite-Reynolds-number model by L'vov, Procaccia, and Rudenko (denoted LPR) \cite{Lvov2008}. All models take their original forms and parameter values. The results show that none of the logarithmic-plus-linear and full-profile models fully capture the fine undulating structures of $\mathit{\Xi}$ in the overlap and bulk-flow regions of the Ch-10k channel flow (the PVM model is close, and the Luchini model captures the sublinear layer). Consequently, the reliability of these models in predicting the extent of the log-law region and the value of the K\'arm\'an constant warrants caution, which motivates the multilayer formulation developed in this work.

\section{\label{sec:Theor}A multilayer scaling model for mixing length in canonical wall turbulence}
In this section, we develop a new full-profile mixing-length model based on a multilayer scaling formulation, aiming to capture the high-Reynolds-number features revealed by the channel DNS but missed by available models. The formulation is based on three postulates as discussed in Sec. \ref{subsec:modelassumptions}. The model construction then proceeds layer by layer in Sec. \ref{subsec:model}. We discuss the model parameters in Sec. \ref{subsec:modelpara}.

\subsection{\label{subsec:modelassumptions}Physical assumptions}
Our approach to the mixing-length formulation rests on three fundamental assumptions. 

A1: Mixing-length closure within Millikan's overlap framework. We adopt the mixing-length framework to predict mean velocity profiles in canonical wall-bounded turbulent flows, while adhering to Millikan's asymptotic overlap argument. In his argument, the mean velocity at extreme Reynolds numbers obeys the following inner and outer invariant forms: $u^+=f(y^+)$ for the inner flow, and $u_\delta^+-u^+=g(y^*)$ for the outer flow, where $f$ and $g$ are universal functions and $u_\delta^+$ is the velocity at $\delta$. The two asymptotic profiles are matched in the overlap region with $\mathit{\Xi}=y^+\frac{\mathrm{d}f}{\mathrm{d}y^+}=-y^*\frac{\mathrm{d}g}{\mathrm{d}y^*}=\frac{1}{\kappa}$, yielding the log law of the wall. Although Millikan's argument is about the mean velocity, it constrains the admissible form of the mixing length. In particular, an exact logarithmic velocity profile requires the mixing length to scale as $\ell_m^+=\kappa \sqrt{\tau^+}y^+$ in the log-law region to take into account the wall-normal decay of the Reynolds shear stress (driven by pressure gradient in internal flows). This stress-weighted form has been widely used in the literature to model pressure-gradient TBLs \cite{Granville1989,Bi2026} and also suggested for internal flows \cite{Pirozzoli2014,Bi2026}, yet it has not been adopted in either the SED or the Cantwell models. This assumption would be challenged if measured indicator functions deviate systematically from forming an extensive plateau at extreme Reynolds numbers. 

A2: Reynolds-number-independent parameters. We assume the model parameters are constrained by the inner and outer invariance in Millikan's argument and are independent of Reynolds number. Therefore, any finite-Reynolds-number effects in the mean-flow profiles (as shown in Fig. \ref{fig:diag_multilayer}(a)) are fully attributed to inadequate scale separation between the inner and outer layers, without the need to adjust the model parameters. This assumption excludes explicit Reynolds-number dependence, greatly simplifies the modeling work, and benefits applications. If recalibration of any parameter with $Re_\tau$ were required to fit the data, this choice would be invalidated.

A3: Crossover scaling ansatz. Conventional asymptotic expansion methods can recover the scaling laws in individual near-wall and outer regions, but they struggle to produce a smooth, uniformly valid analytical profile across all wall-normal distances. To resolve this, we employ the crossover scaling ansatz introduced in the SED, which enables a seamless transition between successive scaling regimes and yields a single closed-form expression for the full mixing-length profile. The ansatz is built on a generic crossover factor of the functional form: $h(y)=[1+(y/y_0)^\xi]^{\Delta/\xi}$, where $y_0$ marks the crossover scale, $\Delta$ quantifies the change in scaling exponent across the transition, and $\xi$, normally a positive integer, governs the crossover steepness. Specifically, as $y\ll y_0$, $h\propto y^0$; as $y\gg y_0$, $h\propto y^\Delta$ (note $y$ should be dimensionless to avoid dimension mismatch). A rather steep transition with $\xi=4$ appears to be preferred in many crossover phenomena, including turbulence \cite{she2017quantifying}. A ``coincidence'' might explain why: the ``flow equation'' for the local scaling exponent $\alpha$ reads $\frac{{\rm d}\alpha}{{\rm d ln}y}=\xi\Delta(y/y_0)^\xi/[1+(y/y_0)^\xi]^2$, which gives $\frac{{\rm d}\alpha}{{\rm d ln}y}|_{y_0}=\Delta$ as $\xi=4$. The functional form of $h$ has a long history in statistical physics and complex systems \cite{Gluzman1998}, and appears naturally in classic turbulence models such as the K\'{a}rm\'{a}n spectrum \cite{Karman1948} and the Klebanoff intermittency factor \cite{Schlichting}. Several theoretical perspectives provide mathematical and physical justifications for the ansatz: algebraic self-similar renormalization \cite{Gluzman1998}, Lie-group symmetry analysis \cite{she2017quantifying}, and Bernoulli differential equation modeling \cite{LiRong2025}. In this work, we apply the ansatz to formulate multilayer scaling of the mixing length, constrain its parameters using the flow's asymptotic conditions, and validate its performance against experimental and numerical simulation data. Therefore, the ansatz is more a mathematical convenience than a physical assumption, and its justification is \textit{a posteriori}, based on the predictive accuracy shown in Sec. \ref{sec:Valid}.

\subsection{\label{subsec:model}A multilayer scaling formulation for mixing length}
\subsubsection{\label{subsubsec:log}Mixing length with a first-order $\sqrt{\tau^+}$-weighting in the log-law region}
Here, we propose a mixing-length formulation for the log-law region in canonical wall turbulence. An exact log law requires weighting Prandtl's linear mixing-length profile in the overlap region by $\sqrt{\tau^+}$, to compensate for the decay of the Reynolds shear stress. Millikan's asymptotic overlap argument, however, guarantees the log law only to leading order: higher-order corrections are inevitable, and it is well-known that they are well described by Coles' law of the wake \cite{coles1956law},
\begin{equation}
  u^+=\frac{1}{\kappa}{\rm ln}y^++B+\frac{2{\rm \Pi}}{\kappa}{\rm sin}^2\left(\frac{\pi}{2}y^*\right),
  \label{eq:U_wake_law}
\end{equation}
where ${\rm \Pi}$ is Coles' wake parameter. The corresponding log-law indicator function in the overlap region is approximated by 
\begin{equation}
  \mathit{\Xi}=\frac{1}{\kappa}+\frac{\pi^2{\rm \Pi}}{\kappa}{y^*}^2,
  \label{eq:Xi_Coles}
\end{equation}
whose leading correction is quadratic in $y^*$, in contrast to the linear correction of the logarithmic-plus-linear models. Since the log law itself holds only to leading order, the weighting needs to be exact only to that order; the higher-order terms of the full $\sqrt{\tau^+}$ weight would be entangled with the wake correction at the same orders. We therefore weight Prandtl's linear profile with only the first-order truncation of $\sqrt{\tau^+}$, which we refer to as the first-order $\sqrt{\tau^+}$ weighting hereafter. For channel and pipe flows, where $\sqrt{\tau^+}\approx1-y^*/2$ as $y^*\ll1$, this gives
\begin{equation}
\ell_{m-{\rm log}}^+=\kappa y^+\left({1-\frac{1}{2}y^*}\right).
  \label{eq:ellm_overlap}
\end{equation}
To capture the breakdown of the log law above the log layer, $\ell_{m-{\rm log}}^+$ is modified to
\begin{equation}
\ell_{m-{\rm log}}^+=\kappa y^+\left\{{1-\frac{1}{2}y^*\left[1+\left({y^*}/{y_{\rm log+}^*}\right)^4 \right]^{-1/4}}\right\},
  \label{eq:ellm_overlap1}
\end{equation}
where $y_{\rm log+}^*$ is the upper boundary of the log-law region. Below $y_{\rm log+}^*$, $\ell_{m-{\rm log}}^+\approx\kappa y^+({1-y^*/2})$, leading to the velocity log law to the first order. Above $y_{\rm log+}^*$, the mixing length recovers the linear scaling with $\ell_m^+\approx\kappa({1-y_{\rm log+}^*/2})y^+$. This linear scaling provides the only matching condition between the inner and outer flows: normalized with the outer scale, $\ell_m^*\approx\kappa({1-y_{\rm log+}^*/2})y^*$.

\subsubsection{\label{subsubsec:overlap}Scaling crossover from the log-law region to the bulk region: The matching problem}
Now, we match the log-law region with the bulk-flow region. Since it is difficult, if not impossible, to derive the functional form of $\ell_m^+$ from first principles, a classical approach is to adopt an ansatz that satisfies the asymptotic conditions and let the data decide whether it is effective. Here, the log-layer asymptotic expression for the mixing length is $\ell_m^+=\kappa({1-y_{\rm log+}^*/2})y^+$, and the bulk-flow asymptotic condition (excluding the core layer) is $\ell_m^+=\eta\delta^+$, where $\eta$ is Prandtl's mixing-length parameter. We need to find an appropriate ansatz to match these two expressions.

Two approaches have been used to address this matching problem. In the SED, $\ell_{m}^+=\kappa_{\rm sed}y^+\frac{1-r^m}{m(1-r)}$, which gives $\eta=\kappa_{\rm sed}/m$ as $r\to 0$. In Cantwell's model, $\ell_{m}^+=k y^+ \left[1+({y^*}/{b})^n \right]^{-1/n}$, which gives $\eta=k \left[1+({1}/{b})^n \right]^{-1/n}$ at $y^*=1$, in particular, $\eta \approx b k$ when $b \ll 1$. We find that SED's matching function is inaccurate at high Reynolds numbers, and it is easy to test that revising the exponent $m$ does not work. Cantwell's matching function, $\left[1+({y^*}/{b})^n \right]^{-1/n}$, however, includes two free parameters ($b$ and $n$) that allow us to fit the data. Therefore, we use Cantwell's function as the matching ansatz in the current study. Consequently, in the bulk region of the flow,
\begin{equation}
\ell_{m-{\rm bk}}^*=\kappa\left({1-\frac{1}{2}y_{\rm log+}^*}\right)y^*\left[1+\left(\frac{y^*}{b}\right)^n \right]^{-1/n},
  \label{eq:ellm_bulk}
\end{equation}
where $b$ represents the inner-outer crossover thickness, and $n$ quantifies the inner-outer crossover steepness. Accordingly, Prandtl's mixing length parameter is predicted as
\begin{equation}
\eta=\kappa\left({1-\frac{1}{2}y_{\rm log+}^*}\right)\left[1+\left(\frac{1}{b}\right)^n \right]^{-1/n}.
  \label{eq:lambda}
\end{equation}

\subsubsection{\label{subsubsec:Inn}Inner-layer scaling with anomalous scaling modifications}
As shown in Fig. \ref{fig:multilayer}, She et al.'s formulation works well in the viscous sublayer and buffer layer, but it ignores the mesolayer's influence. Here, we introduce two anomalous scaling modifications for the mesolayer, together with the first-order $\sqrt{\tau^+}$-weighting, to their inner-layer formulation, as follows:
\begin{align}
\ell_{m-{\rm in}}^+=&\ell_0^+{y^+}^{\frac{3}{2}}\left[1+\left(\frac{y^+}{y_s^+}\right)^4\right]^{\frac{1}{8}}\left[1+\left(\frac{y^+}{y_b^+}\right)^4\right]^{-\frac{1+\gamma}{4}}\left[1+\left(\frac{y^+}{y_m^+}\right)^4\right]^{\frac{\gamma+\zeta}{4}}\left[1+\left(\frac{y^+}{y_{\rm log-}^+}\right)^4\right]^{-\frac{\zeta}{4}} \nonumber\\
&\times\left\{{1-\frac{1}{2}y^*\left[1+\left(\frac{y^*}{y_{\rm log+}^*}\right)^4 \right]^{-1/4}}\right\},
  \label{eq:ellm_inner}
\end{align}
where $\ell_0^+$ is the mixing-length coefficient and it represents the value of $\ell_m^+$ at $y^+=1$, being a constant in canonical wall turbulence. The SED has presented a rather accurate estimate for $\ell_0^+$, which is $\ell_0^+=\kappa_{\rm sed}{y_s^+}^{1/2}/y_b^+$, with $\kappa_{\rm sed}$, $y_s^+$, and $y_b^+$ taking their SED values (see Section \ref{sec:Baselinemodel}). In Eq. (\ref{eq:ellm_inner}), $y_m^+$ is the thickness of the sublinear layer, and $\gamma$ represents an anomalous scaling modification for the sublinear layer, such that within $y_b^+\ll y^+\ll y_m^+$, $\ell_m^+\propto {y^+}^{1-\gamma}$, exhibiting a sublinear scaling. Similarly, $\zeta$ represents an anomalous scaling modification for the superlinear layer, and $y_{\rm log-}^+$ denotes the lower boundary of the log-law region, also being the superlinear-layer thickness. Within $y_m^+\ll y^+\ll y_{\rm log-}^+$, $\ell_m^+\propto {y^+}^{1+\zeta}$, exhibiting a superlinear scaling. Above $y_{\rm log-}^+$, $\ell_m^+$ approaches the scaling for the velocity log law:
\begin{equation}
\ell_{m-{\rm log}}^+=\kappa_{\rm sed}\left(\frac{y_b^+}{y_m^+}\right)^\gamma \left(\frac{y_{\rm log-}^+}{y_m^+}\right)^\zeta y^+\left\{{1-\frac{1}{2}y^*\left[1+\left({y^*}/{y_{\rm log+}^*}\right)^4 \right]^{-1/4}}\right\}.
  \label{eq:ellm_log}
\end{equation}
Therefore,
\begin{equation}
\kappa=\kappa_{\rm sed}\left(\frac{y_b^+}{y_m^+}\right)^\gamma \left(\frac{y_{\rm log-}^+}{y_m^+}\right)^\zeta.
  \label{eq:ellm_log_kappa}
\end{equation}
Eq. (\ref{eq:ellm_log_kappa}) establishes the relationship between $\kappa$ and $\kappa_{\rm sed}$. Therefore, in the current framework, $\kappa_{\rm sed}$ does not represent the K\'{a}rm\'{a}n constant in the velocity log law, but denotes a constant related to the asymptotic condition of $\ell_{m}^+$ near the wall. This argument helps reconcile the apparent discrepancy between SED's proposal of $\kappa=0.45$ and the smaller $\kappa$ observed in experiments and numerical simulations. 

The superlinear layer is associated with the formation of the inner-layer second peak in the log-law indicator function in pipes and channels. The plateau around this peak, corresponding to a small $\kappa$, has been attributed to the interior log-law region by Monkewitz \cite{Monkewitz2017}. The analysis is as follows. In the region of $y_{m}^+< y^+ \ll y_{\rm log-}^+$, the mixing length in Eq. (\ref{eq:ellm_inner}) reverts to
\begin{equation}
\ell_{m-{\rm in}}^+=\kappa_{\rm sed}\left(\frac{y_b^+}{y_m^+}\right)^\gamma{y^+}\left[1+\left(\frac{y_m^+}{y^+}\right)^4\right]^{\gamma/4}
\left[1+\left(\frac{y^+}{y_{m}^+}\right)^4\right]^{\zeta/4}\left({1-\frac{1}{2}y^*}\right).
  \label{eq:ellm_superlinear}
\end{equation}
Because both $\gamma/4$ and $\zeta/4$ are considerably small, $[1+({y_m^+}/{y^+})^4]^{\gamma/4}\approx1+\frac{\gamma}{4}{\rm ln}[1+(y_m^+/y^+)^4]$ and $[1+({y^+}/{y_m^+})^4]^{\zeta/4}\approx1+\frac{\zeta}{4}{\rm ln}[1+(y^+/y_m^+)^4]$. The Reynolds shear stress is approximated by \cite{Monkewitz2024} 
\begin{equation}
-{\rm <}u'v'{\rm >^+}\approx1-y^*-\frac{1}{\kappa y^+},
  \label{eq:Shearstress}
\end{equation}
where $\kappa\approx0.4$, taking the conventional value; any deviations should be considered a second-order effect. Consequently, the log-law indicator function $\mathit{\Xi}$ within $y_{m}^+< y^+ \ll y_{\rm log-}^+$ can be approximated by 
\begin{equation}
\mathit{\Xi}\approx\frac{1-\frac{1}{2\kappa y^+}-\frac{\gamma}{4}{\rm ln}\left[1+\left({y_m^+}/{y^+}\right)^4\right]-\frac{\zeta}{4}{\rm ln}\left[1+\left({y^+}/{y_{m}^+}\right)^4\right]}{\kappa_{\rm sed}\left({y_b^+}/{y_m^+}\right)^\gamma}.
  \label{eq:Xi_yV}
\end{equation}
Crucially, with the first-order $\sqrt{\tau^+}$-weighting introduced, $\mathit{\Xi}$ does not explicitly depend on the Reynolds number, and obeys the inner-layer invariance. In the numerator in Eq. (\ref{eq:Xi_yV}), the second and third terms increase with increasing $y^+$, but the last term, with a positive $\zeta$, decreases with increasing $y^+$. These variations lead to the appearance of the near-wall second peak for $\mathit{\Xi}$ in pipes and channels when $\mathrm{Re}_\tau$ is above approximately 8000. Actually, neglecting the $-\frac{1}{2\kappa y^+}$ term in Eq. (\ref{eq:Xi_yV}), the condition of ${\rm d}\mathit{\Xi}/{\rm d}y^+=0$ at $y_{\rm V}^+$ leads to the following constraint
\begin{equation}
\frac{\zeta}{\gamma}=\left(\frac{y_m^+}{y_{\rm V}^+}\right)^4,
  \label{eq:y_V}
\end{equation}
which indicates that $0<\zeta<\gamma$ because $y_{\rm V}^+>y_m^+$. Therefore, the superlinear-layer scaling is associated with the near-wall second peak of $\mathit{\Xi}$ (otherwise, $\zeta=0$ and $y_{\rm V}^+\to\infty$, meaning no near-wall second peak). Note that $y_{\rm V}^+$ approaches a constant value as the Reynolds number increases (Fig. \ref{fig:diag_multilayer}(a)), as required by the inner-layer invariance. This invariance is obtained by introducing the first-order $\sqrt{\tau^+}$-weighting. Without this weighting, the $y^*$ term in Eq. (\ref{eq:Shearstress}) plays a role and both $y_{\rm V}^+$ and $y_m^+$ are locked to a $\sqrt{\mathrm{Re}_\tau}$ scaling as the thickness with maximum Reynolds shear stress \cite{Chin2014}, thereby changing the inner-layer mean velocity continuously as $\mathrm{Re}_\tau$ increases. Some studies link the lower boundary of the log-law region to this $\sqrt{\mathrm{Re}_\tau}$ scaling, which appears inconsistent with inner-layer invariance from the present perspective. This argument can be examined by measuring $y_{\rm V}^+$ in pipe flows with high-fidelity hot-wire or LDV experiments at $Re_\tau>10^4$.   

At sufficiently high Reynolds numbers, in between $y_{\rm V}^+$ and $y_{\rm log-}^+$, Eq. (\ref{eq:Xi_yV}) is further reduced to 
\begin{equation}
\mathit{\Xi}\approx\frac{1+\zeta{\rm ln} y_m^+-\zeta{\rm ln} y^+}{\kappa_{\rm sed}\left({y_b^+}/{y_m^+}\right)^\gamma},
  \label{eq:Xi_superlinear}
\end{equation}
indicating that $\mathit{\Xi}$ decreases linearly in the ${\rm ln} y^+$ coordinate in this region. This decrease contrasts with the logarithmic-plus-linear proposal that $\mathit{\Xi}$ increases linearly with $y^*$ in the overlap region, but is consistent with the data for the Ch-16k case (Fig. \ref{fig:diag_multilayer}(a)). Integrating Eq. (\ref{eq:Xi_superlinear}) yields a mean velocity profile that combines a log law with a $({\rm ln} y^+)^2$ correction term for the superlinear layer.  

\subsubsection{\label{subsubsec:Full}Composite mixing-length profile}
Including the core layer as formulated in the SED, the full-profile expression of the mixing length in pipe and channel flows now becomes
\begin{align}
\ell_{m}^+=&\ell_0^+{y^+}^{\frac{3}{2}}\left[1+\left(\frac{y^+}{y_s^+}\right)^4\right]^{\frac{1}{8}}\left[1+\left(\frac{y^+}{y_b^+}\right)^4\right]^{-\frac{1+\gamma}{4}}\left[1+\left(\frac{y^+}{y_m^+}\right)^4\right]^{\frac{\gamma+\zeta}{4}}\left[1+\left(\frac{y^+}{y_{\rm log-}^+}\right)^4\right]^{-\frac{\zeta}{4}}\nonumber \\
&\times\left\{{1-\frac{1}{2}y^*\left[1+\left(\frac{y^*}{y_{\rm log+}^*}\right)^4 \right]^{-1/4}}\right\}\left[1+\left(\frac{y^*}{b}\right)^n \right]^{-1/n}\frac{1}{Z_c}\left[1+\left(\frac{r_c}{r}\right)^2\right]^{1/4}.
  \label{eq:ellm_full}
\end{align}

In ZPG TBLs, the total shear stress follows a $3/2$ defect scaling law \cite{ChenXi2019}: $\tau^+=1-{y^*}^{3/2}$, which leads to the first-order truncation of $\sqrt{\tau^+}\approx1-{y^*}^{3/2}/2$ as $y^*\ll1$. Additionally, because there is no symmetry boundary condition at $\delta$, TBLs lack a core layer. Furthermore, Monkewitz argued that TBLs have only one log-law region \cite{Monkewitz2017}, indicating no superlinear layer in the overlap region of ZPG TBLs. As a result, the mixing-length profile in ZPG TBLs is written as
\begin{align}
\ell_{m}^+=&\ell_0^+{y^+}^{\frac{3}{2}}\left[1+\left(\frac{y^+}{y_s^+}\right)^4\right]^{\frac{1}{8}}\left[1+\left(\frac{y^+}{y_b^+}\right)^4\right]^{-\frac{1+\gamma}{4}}\left[1+\left(\frac{y^+}{y_m^+}\right)^4\right]^{\frac{\gamma}{4}}\nonumber\\
&\left\{{1-\frac{1}{2}{y^*}^{3/2}\left[1+\left(\frac{y^*}{y_{\rm log+}^*}\right)^4 \right]^{-3/8}}\right\}\left[1+\left(\frac{y^*}{b}\right)^n \right]^{-1/n}.
  \label{eq:ellm_TBL}
\end{align}

\begin{figure}
    \centering
    \includegraphics[width=0.48\linewidth]{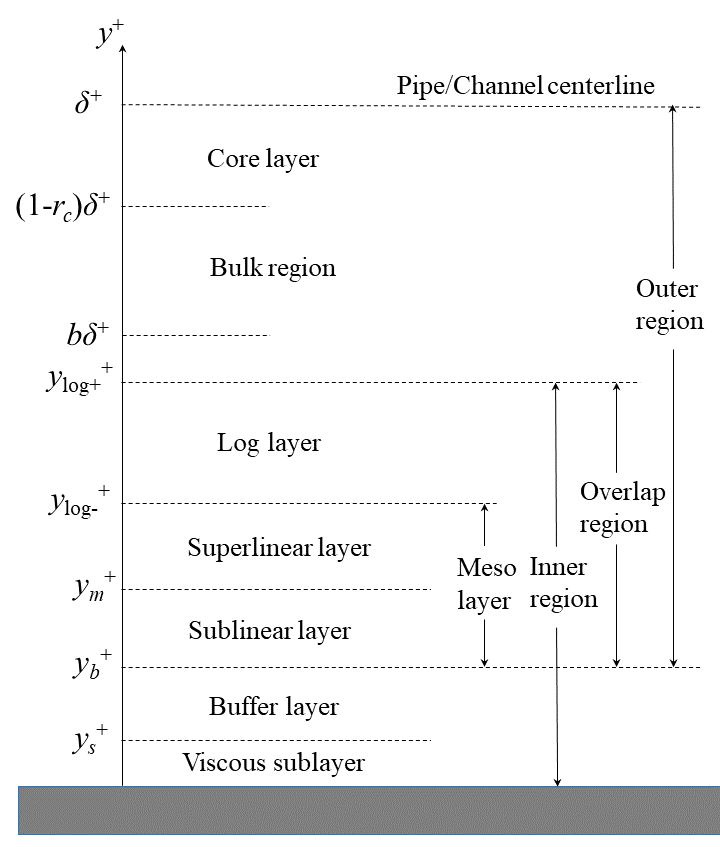}\quad
    \includegraphics[width=0.48\linewidth]{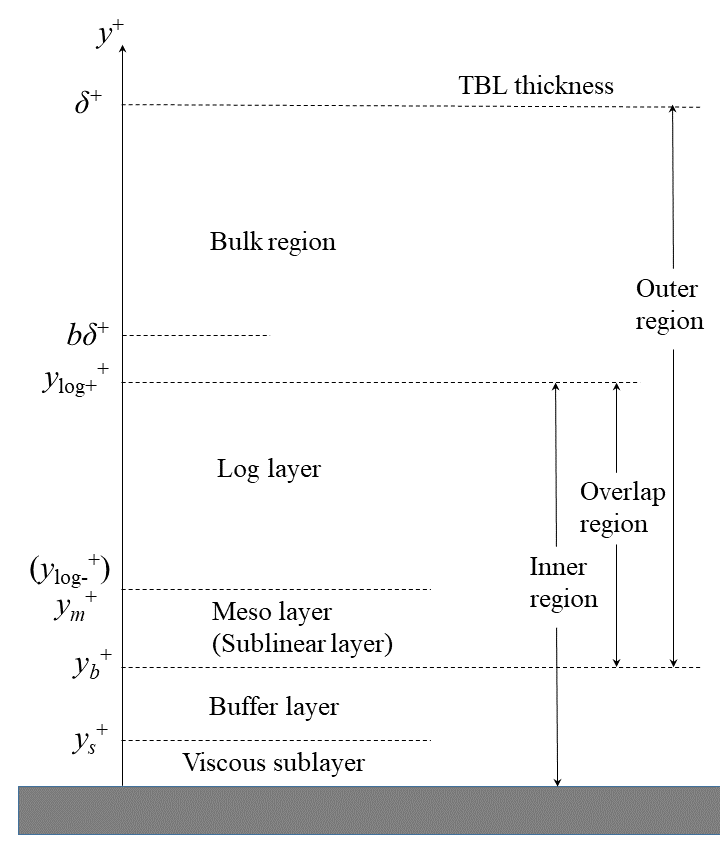}
    \\(a)\quad\quad\quad\quad\quad\quad\quad\quad\quad\quad\quad\quad\quad\quad\quad\quad\quad\quad\quad(b)\\
 \caption{Schematics showing various regions and layers of (a) pipe/channel flows and (b) ZPG TBLs.}
 \label{fig:Schematic}
\end{figure}

Table \ref{Tab:multilayer} summarizes the multilayer scaling of the mixing length formulated by Eq. (\ref{eq:ellm_full}) for pipe and channel flows. Fig. \ref{fig:Schematic} shows the wall-normal divisions in pipe/channel flows and ZPG TBLs, according to the current mixing-length perspective. The major difference from previous understanding is the further division of the mesolayer into the sublinear layer and the superlinear layer for pipe and channel flows. 

\begin{table*}
\caption{\label{Tab:multilayer}Multi-layer structure for the mixing-length function in channel and pipe flows. The first layer adjacent to the wall is the viscous sublayer ending at $y_s^{+}$, then the buffer layer ending at $y_b^{+}$, then the sublinear layer ending at $y_m^{+}$, then the superlinear layer ending at $y_{\rm log-}^{+}$, and then the log layer ending at $y_{\rm log+}^{*}$. The core layer extends from the centerline to the core-layer thickness $r_c$, and the remaining flow domain is the bulk-flow region. The right column shows the scaling
transition that connects local power laws in adjacent layers (middle column) together. The first-order $\sqrt{\tau^+}$-weighting is neglected in the layers beneath the superlinear layer.}
\begin{ruledtabular}
\begin{tabular}{l c c}
Layers & Layer scaling of $\ell_m^+$ (or $\ell_m^*$) & Scaling transition \\
\hline
Viscous sublayer & $\ell_{0}^+{y^+}^{3/2}$ & $\ell_{0}^+{y^+}^{3/2}\left[1+\left(\frac{y^+}{y_s^+}\right)^{4}\right]^{1/8}$ \\[1.2ex]
Buffer layer & $\frac{\ell_{0}^+}{{y_s^+}^{1/2}}{y^+}^2$ & $\frac{\ell_{0}^+}{{y_s^+}^{1/2}}{y^+}^2\left[1+\left(\frac{y^+}{y_b^+}\right)^{4}\right]^{-(1+\gamma)/4}$ \\[1.2ex]
Sublinear layer & $\kappa_{\rm sed}{y_b^+}^\gamma{y^+}^{1-\gamma}$ & $\kappa_{\rm sed}{y_b^+}^\gamma {y^+}^{1-\gamma}\left[1+\left(\frac{y^+}{y_m^+}\right)^{4}\right]^{(\gamma+\zeta)/4}\left({1-\frac{1}{2}y^*}\right)$ \\[1.2ex]
Superlinear layer & $\frac{\kappa}{{y_{\rm log-}^+}^\zeta}{y^+}^{1+\zeta}\left({1-\frac{1}{2}y^*}\right)$ & $ \frac{\kappa}{{y_{\rm log-}^+}^\zeta}{y^+}^{1+\zeta}\left[1+\left(\frac{y^+}{y_{\rm log-}^+}\right)^{4}\right]^{-\zeta/4}\left({1-\frac{1}{2}y^*}\right)$ \\[1.2ex]
Log layer & $\kappa y^*\left({1-\frac{1}{2}y^*}\right)$ & $\kappa y^*\left\{{1-\frac{1}{2}y^*\left[1+\left(\frac{y^*}{y_{\rm log+}^*}\right)^4 \right]^{-1/4}}\right\}$ \\[1.2ex]
Bulk region: lower boundary & $\kappa\left({1-{y_{\rm log+}^*/2}}\right)y^*$ & $\kappa\left({1-{y_{\rm log+}^*/2}}\right)y^* \left[1+\left(\frac{y^*}{b}\right)^{n}\right]^{-1/n}$ \\[1.2ex]
\textcolor{white}{Bulk region:} upper boundary & $\to\eta \quad(y^*\to1)$ & $\frac{\eta}{Z_{c}}\left[1+\left(\frac{r_{c}}{r}\right)^2\right]^{1/4}$\\[1.2ex]
Core layer & $\frac{\eta}{Z_{c}}\left(\frac{r_{c}}{r}\right)^{1/2}$ & 
\end{tabular}
\end{ruledtabular}
\end{table*}

\subsection{\label{subsec:modelpara}A brief discussion of model parameters}
The parameters in Eq. (\ref{eq:ellm_full}) include: the mixing length coefficient $\ell_0^+$, the viscous sublayer thickness $y_s^+$, the buffer layer thickness $y_b^+$, the sublinear thickness $y_m^+$, the sublinear anomalous scaling exponent $\gamma$, the superlinear anomalous scaling exponent $\zeta$, the lower boundary of the log-law region $y_{\rm log-}^+$, the upper boundary of the log-law region $y_{\rm log+}^*$, the inner-outer crossover thickness $b$, the inner-outer crossover steepness $n$, and the core-layer thickness $r_c$. Among these parameters, $\ell_0^+$, $y_s^+$, and $y_b^+$ adopt their corresponding SED values, since the SED captures the mixing-length profile in the viscous sublayer and buffer layer quite well. Therefore, we have eight free parameters to determine, and we should reduce the number significantly to avoid overfitting.

Here, we directly set three parameters ($y_{\rm log+}^*$, $r_c$, and $n$) to reduce the number of parameters. We empirically set the upper boundary of the log-law region as $y_{\rm log+}=0.1\delta$, a conventional estimate that is exactly a decade smaller than the outer scale $\delta$, consistent with the asymptotic overlap concept. We set the turbulent core radius as $r_c=0.27$, inherited from the SED. This core-layer structure modifies the mean velocity profile near the centerline. Since the mean velocity gradient is quite small there, the modification is limited, such that $r_c$ is not a sensitive parameter. If there is indeed a deviation from $r_c=0.27$, or any difference in $r_c$ between pipe and channel flows, we attribute it to a difference in $b$. 

In contrast to Cantwell's treatment of $n$ as a case-dependent empirical parameter, we restrict $n$ to a positive integer (which significantly reduces the choices) for the following reason. Gluzman and Yukalov proposed a general analytical method to describe crossover phenomena of arbitrary nature \cite{Gluzman1998}. Their method is based on an algebraic self-similar renormalization of asymptotic series, with control functions defined by crossover conditions. The formulation has a nested-roots form
\begin{equation}
 p_k^*(x)=\left[(p_{k-1}^*)^{1/n_k}+B_k x^k\right]^{n_k},\quad\quad p_0=a_0,\quad k=1,2,3,...
  \label{eq:crossover}
\end{equation}
Note that SED's crossover-scaling ansatz is a special case of Gluzman and Yukalov's formulation if $n$ is a positive integer and $B_k=0$ as $k\neq n$. Here, we take Gluzman and Yukalov's algebraic self-similar renormalization as the mathematical and physical foundation for SED's crossover-scaling ansatz. As a result, $n$ is an integer, unlike in Cantwell's model. The theory of Gluzman and Yukalov also suggests that $n$ could be identified from asymptotic constraints. In the Appendix, we derive from an asymptotic argument that $n=2$ for pipe and channel flows and $n=3$ for ZPG TBLs.

The number of the remaining parameters ($\gamma$, $y_m^+$, $\zeta$, $y_{\rm log-}^+$, and $b$) is five, which is still quite a lot. However, because we assume Reynolds-number-independence for these parameters, they can be estimated with less intercorrelation under full inner-outer scale separation. As presented in the Appendix, the remaining parameters are either calibrated with empirical data or derived from estimates established in the literature. The Appendix also contains a sensitivity analysis for all model parameters. When estimating each model parameter, we keep the number of significant figures to the minimum necessary to ensure that prediction accuracy remains comparable to the data precision. Therefore, the model parameters are not necessarily ideally optimized to be perfectly consistent with the data. Table \ref{tab:modelparameter} summarizes the parameter values. 

\begin{table}
\caption{Summary of the model parameters.}
\begin{ruledtabular}
\begin{tabular}{l>{\raggedright\arraybackslash}p{5cm}>{\raggedright\arraybackslash}p{3cm}>{\raggedright\arraybackslash}p{7cm}}
     Symbol & Physical meaning  & Value & Remarks  \\[3pt]
\hline
     $\ell_0^+$ & Mixing-length coefficient & 0.0342 & A constant inherited from SED, $\ell_0^+=\kappa_{\rm sed}\sqrt{y_s^+}/y_b^+$ with $\kappa_{\rm sed}=0.45$ \\
     $y_s^+$ & Viscous-sublayer thickness & 9.7 &  A constant inherited from SED \\
     $y_b^+$ & Buffer-layer thickness & 41 & A constant inherited from SED \\
\hline
     $y_m^+$ & Sublinear-layer thickness & 239 &  Derived from Eq. (\ref{eq:yV_append}) with $\kappa=0.384$ established in ZPG TBLs  \\
     $\gamma$ & Sublinear-layer anomalous scaling exponent & 0.09 &  Derived from Eq. (\ref{eq:dudy_gamma}) with $y_{\rm II}^+$ between 71 and 72 from DNS\\
     $y_{\rm log-}^+$ & Lower boundary of log layer & 1500\footnotemark[1] &  Derived from Eq. (\ref{eq:ylog-append}) with $\zeta=0.05$ and $\kappa=0.421$ from high-$Re_\tau$ PSP data \\
     $\zeta$ & Superlinear-layer anomalous scaling exponent & 0.05 & Estimated from the DNS and PSP datasets of pipe flows \\
\hline
     $y_{\rm log+}^*$ & Upper boundary of log layer & 0.1 &  Insensitive parameter, set according to an established result\\
     $n$ & Crossover steepness between log layer and bulk region & 2(pipe,channel) 3(ZPG TBL) &  Determined via asymptotic analysis \\
     $b$ & Crossover thickness between log layer and bulk region & 0.28(pipe) 0.35(channel) 0.22(ZPG TBL) & Flow-type-dependent, derived from Eq. (\ref{eq:Xi_iii}) with empirical $\mathit{\Xi}_{\rm III}$ (either from a previous study or from DNS) for each flow type \\
     $r_c$ & Radius of turbulent core & 0.27 & Insensitive parameter inherited from SED\\
\end{tabular}
\end{ruledtabular}
\footnotetext[1]{To ensure model self-consistency, the model imposes $y_{\rm log-}^+=y_{\rm log+}^+$ in the range $2390\le \mathrm{Re}_\tau<15000$, while for $\mathrm{Re}_\tau<2390$, both bounds collapse to $y_m^+$ (i.e., $y_{\rm log-}^+=y_{\rm log+}^+=y_m^+$). Consequently, the ordering $y_m^+\le y_{\rm log-}^+\le y_{\rm log+}^+$ holds for all finite Reynolds numbers.}
\label{tab:modelparameter}
\end{table}

\section{\label{sec:Valid}Validation}
In this section, we validate the proposed multilayer mixing-length model using the experimental and numerical datasets summarized in Table \ref{tab:cases}. We follow an order of increasing structural complexity, beginning with ZPG TBLs, where the model takes its simplest form, then moving to pipe flows and channel flows. We conclude with an analysis of the high-Reynolds-number asymptotic behaviors for pipe and TBLs.
 
\subsection{\label{subsec:Valid_TBL}ZPG TBLs}
\begin{figure}
    \centering
    \includegraphics[width=0.475\linewidth]{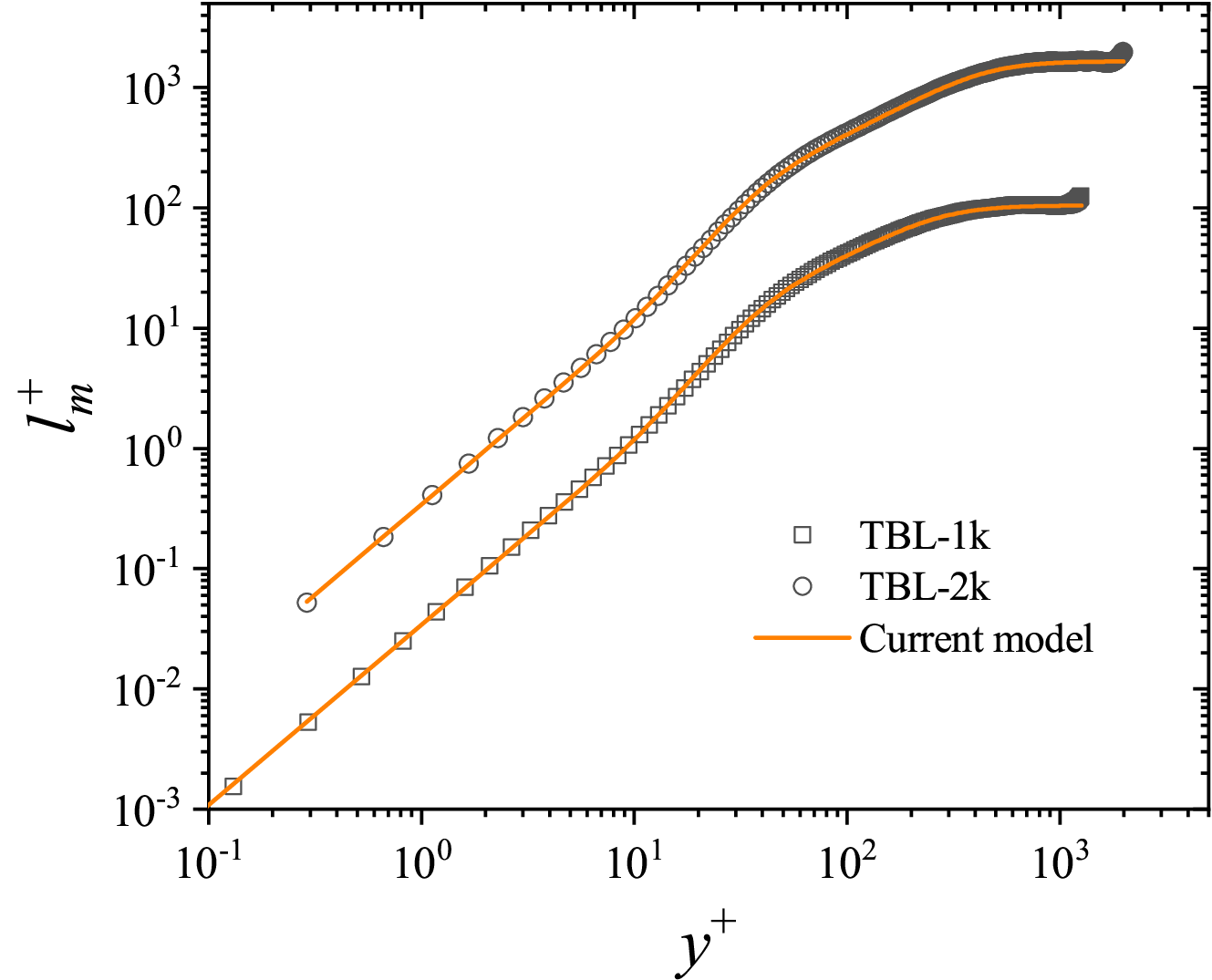}
    \includegraphics[width=0.485\linewidth]{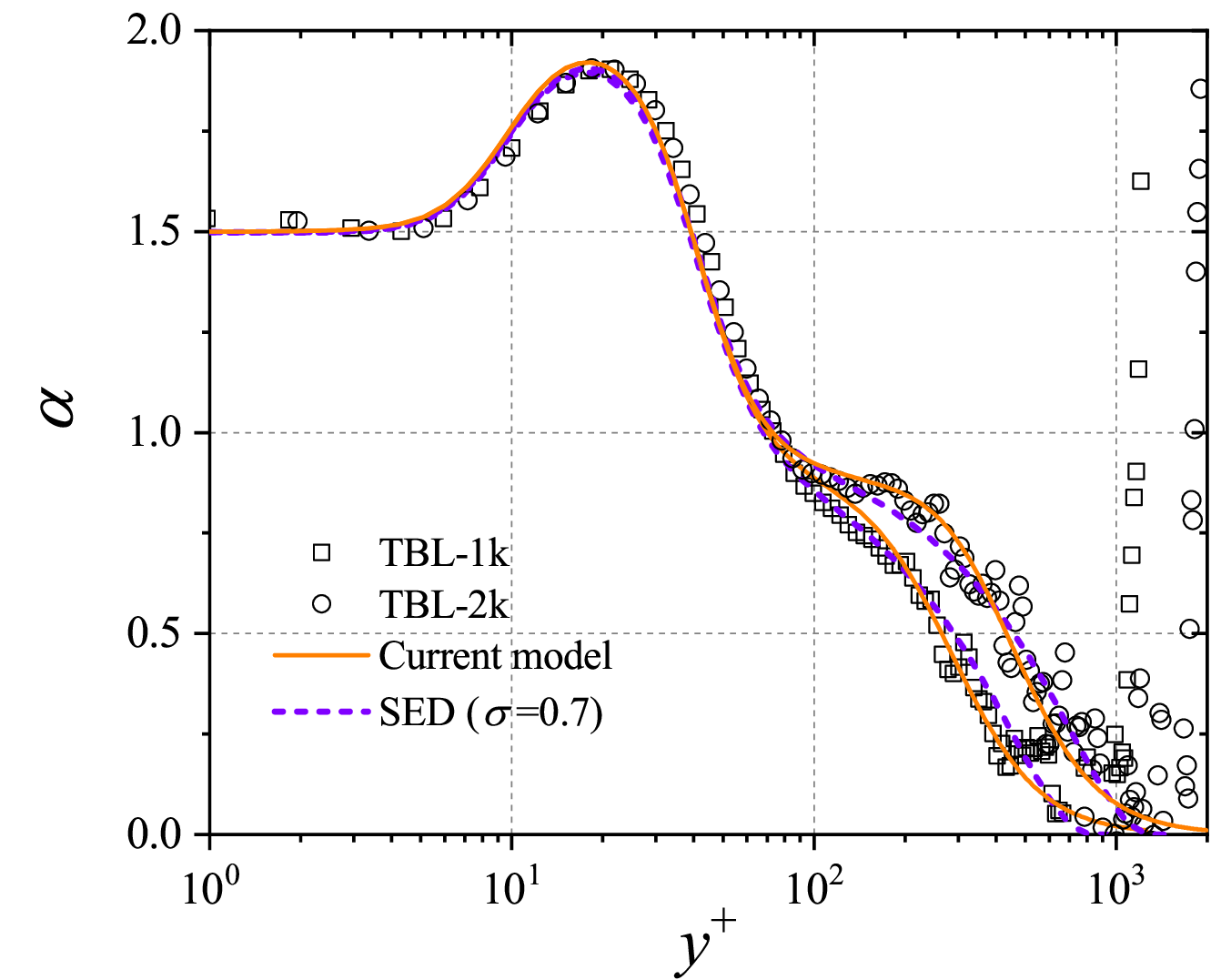}
    \\(a)\quad\quad\quad\quad\quad\quad\quad\quad\quad\quad\quad\quad\quad\quad\quad\quad\quad\quad\quad(b)\\
 \caption{(a) Mixing-length $\ell_m^+$ and (b) its local scaling exponent $\alpha$ acquired from DNS cases TBL-1k and TBL-2k, compared with predictions of the current model. In (a), the curves are shifted by 10 for clarity. In (b), the SED predictions are also displayed.}
 \label{fig:TBL2k}
\end{figure}

Measuring the near-wall Reynolds-shear-stress profiles in ZPG TBL experiments is extremely difficult. Therefore, we can only assess the proposed mixing-length model against DNS data. Fig. \ref{fig:TBL2k}(a) compares the predicted $\ell_m^+$ profiles with the DNS data from cases TBL-1k and TBL-2k. The model predictions agree well with the DNS data across the full wall-normal range. Fig. \ref{fig:TBL2k}(b) further examines the local scaling exponent $\alpha$, which is much more sensitive. As in channel flows, the model captures the scalings of the viscous sublayer and the buffer layer well. As wall distance increases, $\alpha$ decreases monotonically toward zero at these limited Reynolds numbers, without forming a well-defined linear-scaling plateau because scale separation between the inner and outer flows is inadequate. Nevertheless, the present mixing-length model captures this decrease with $Re_\tau$-independent parameters. SED's TBL formulation introduces an \textit{ad hoc} parameter $\sigma = 0.7$ to improve agreement with experimental and numerical data (otherwise the boundary-layer-edge velocity is significantly underestimated at high Reynolds numbers) \cite{she2017quantifying}. This parameter redefines the effective outer coordinate as $r = 1 - \sigma y^*$, effectively placing the nominal outer edge of the boundary layer at $\sigma \delta$.

\begin{figure}
    \centering
    \includegraphics[width=0.48\linewidth]{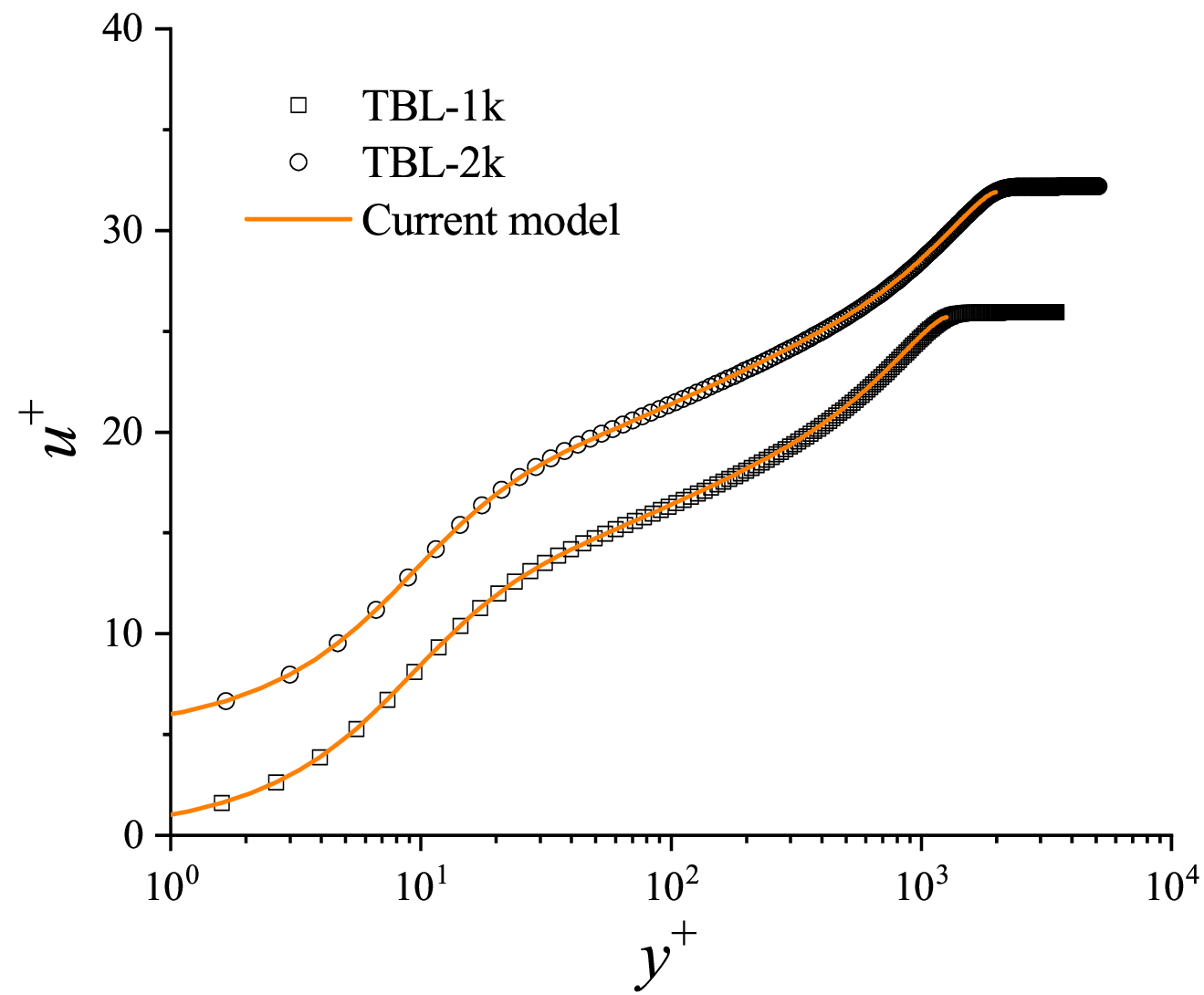}
    \includegraphics[width=0.48\linewidth]{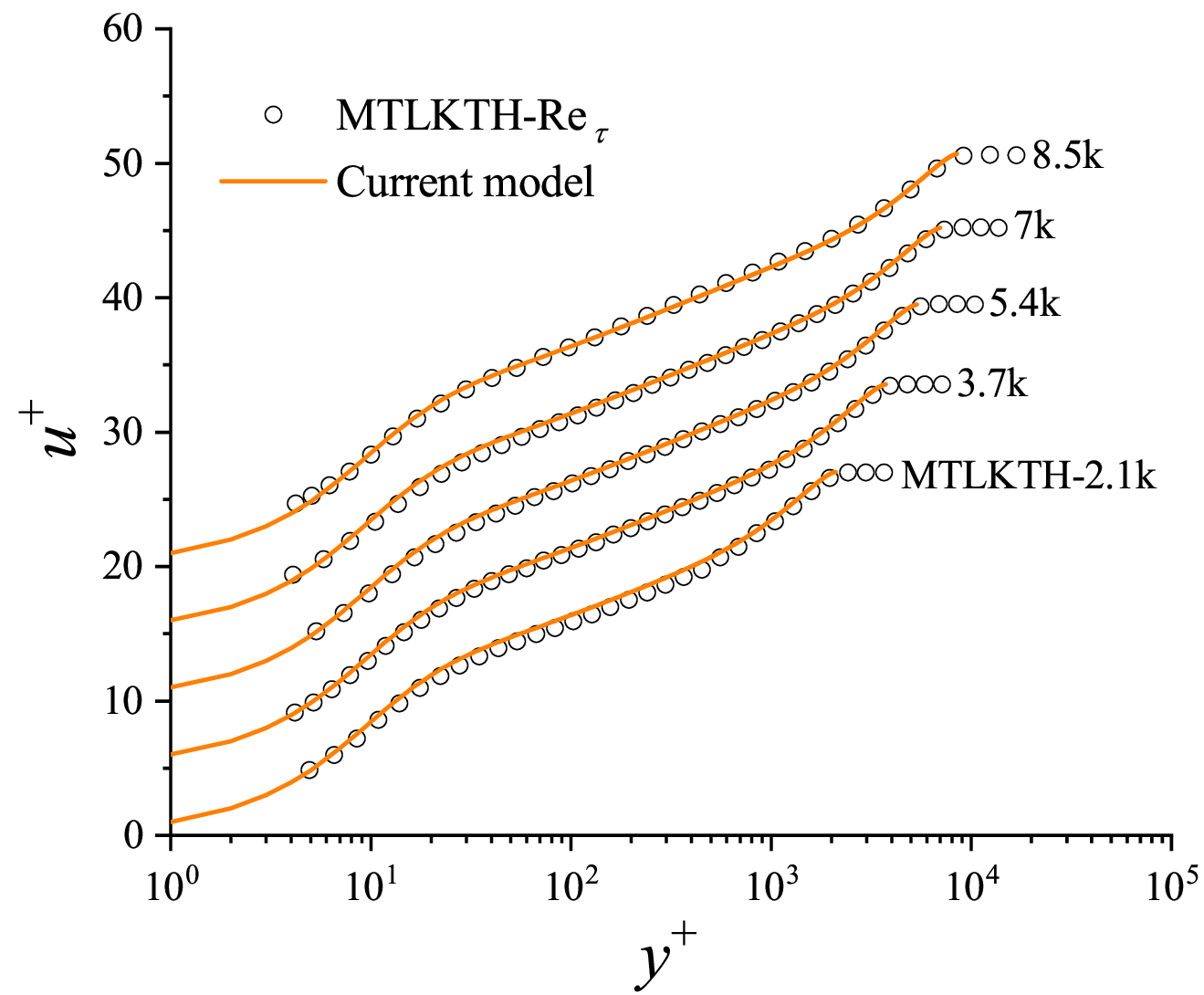}
    \\(a)\quad\quad\quad\quad\quad\quad\quad\quad\quad\quad\quad\quad\quad\quad\quad\quad\quad\quad\quad(b)\\
    \includegraphics[width=0.48\linewidth]{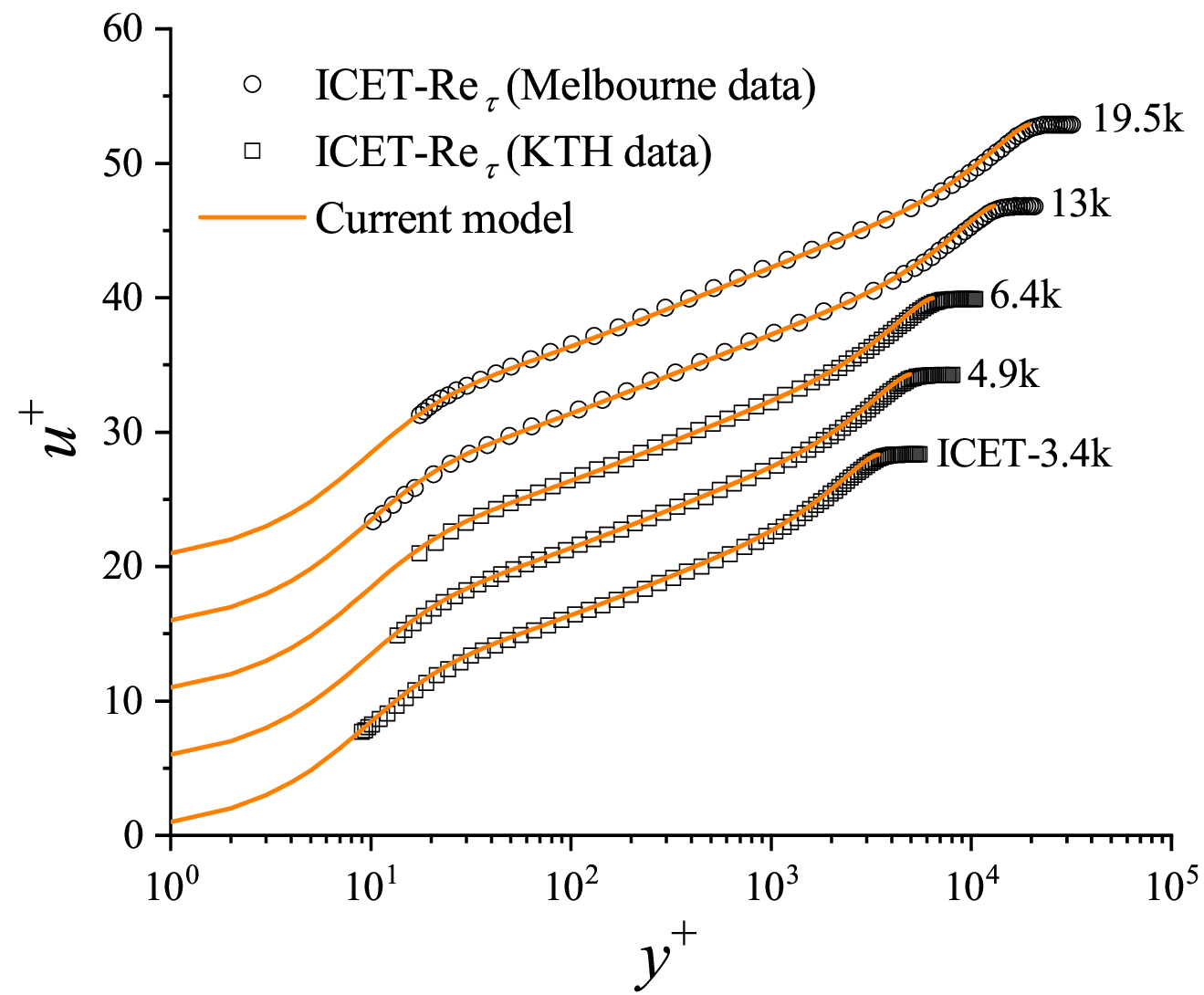}
    \includegraphics[width=0.48\linewidth]{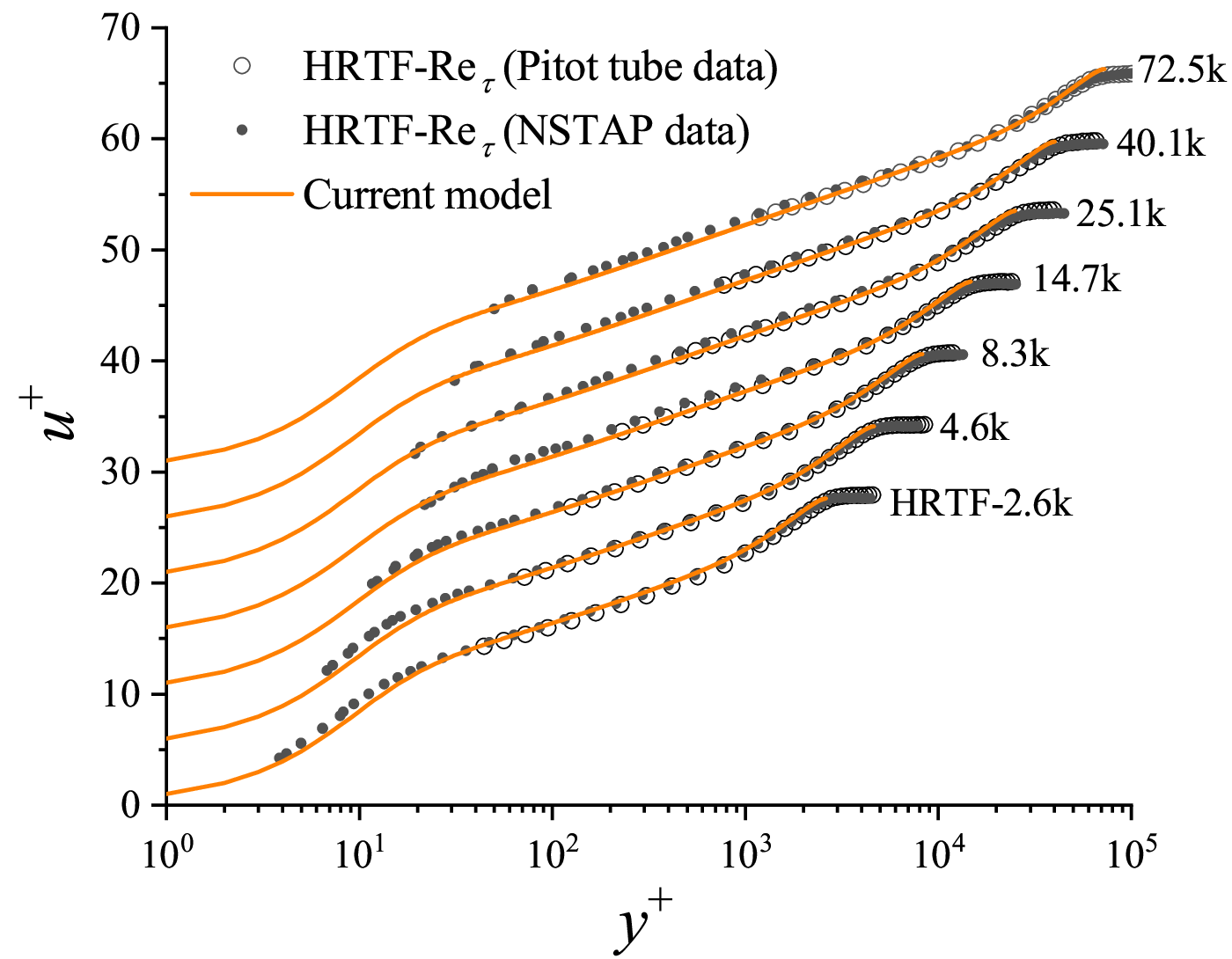}
    \\(c)\quad\quad\quad\quad\quad\quad\quad\quad\quad\quad\quad\quad\quad\quad\quad\quad\quad\quad\quad(d)\\
 \caption{Mean velocity profiles measured in different TBL cases (symbols), compared with the current model predictions (lines). (a): The DNS cases TBL-1k and TBL-2k. (b): The experiments at the MTL wind tunnel at KTH. The data correspond to the measurement position x = 5.5 m \cite{Osterlund2000}. (c): The ICET experiments. The data correspond to the 0.3 mm Pitot tube \cite{Bailey2013}. (d): The HRTF experiments \cite{Vallikivi2015}. The curves are shifted by 5 for clarity.}
 \label{fig:TBL_u}
\end{figure}

Figure \ref{fig:TBL_u} compares the predicted mean-velocity profiles against an extensive set of DNS and experimental data for ZPG TBLs, spanning friction Reynolds numbers from approximately 1000 to 72500. Overall, the model agrees well with the data, with a maximum deviation of roughly 1\% for the experimental datasets, comparable to the typical measurement uncertainty of well-characterized boundary-layer experiments. Experimental accuracy depends strongly on the facility and, critically, on the method used to determine friction velocity. In panel (b), the MTLKTH hot-wire measurements employ oil-film interferometry for direct wall-shear-stress determination, a widely accepted high-accuracy reference method. The ICET Pitot-tube data in panel (c) also derive $u_\tau$ from collocated oil-film interferometry, with comparable uncertainty. The present model accurately reproduces both datasets across the full wall-normal range. In panel (d), the model agrees well with the HRTF Pitot-tube measurements, whereas the nanoscale thermal anemometry probe (NSTAP) data lie noticeably above the predictions in and below the log layer. The reason for this discrepancy is unknown and may be due to experimental uncertainties and details of the friction velocity determination.

\begin{figure}
    \centering
    \includegraphics[width=0.48\linewidth]{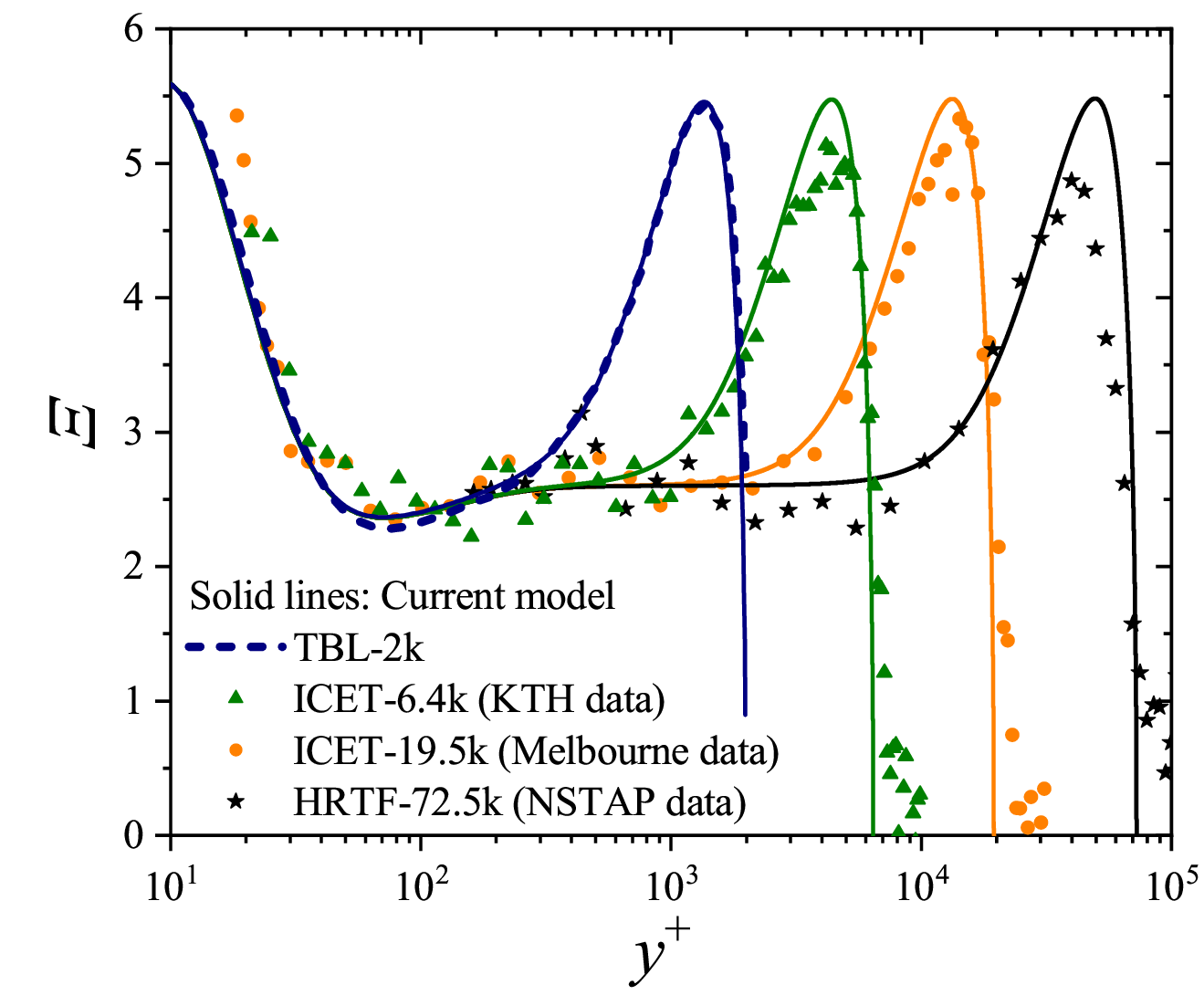}
    \includegraphics[width=0.48\linewidth]{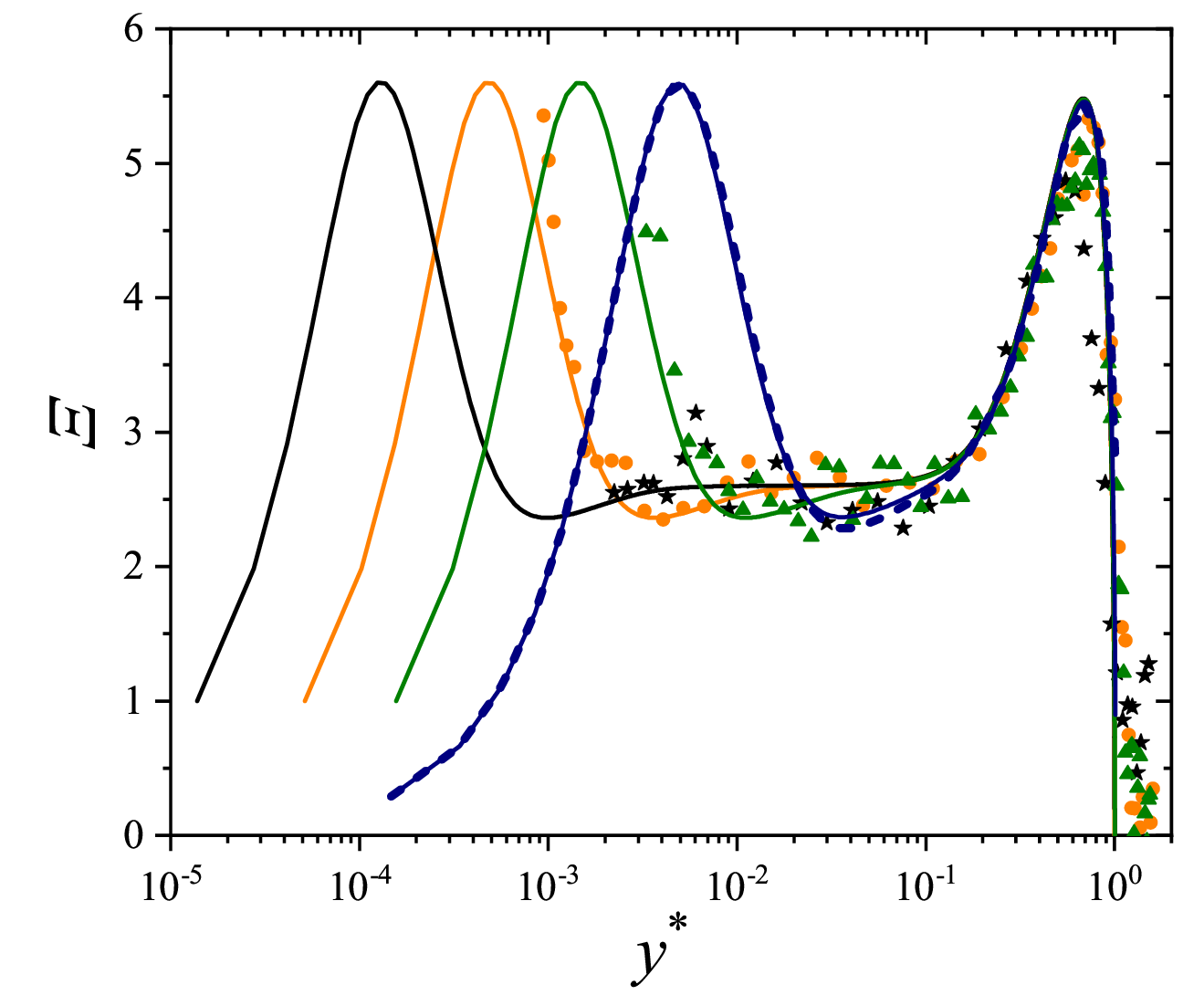}
    \\(a)\quad\quad\quad\quad\quad\quad\quad\quad\quad\quad\quad\quad\quad\quad\quad\quad\quad\quad\quad(b)\\
 \caption{Log-law indicator function $\mathit{\Xi}$ for different TBL cases, compared with predictions of the current model, in (a) the inner and (b) the outer coordinates.}
 \label{fig:TBL_diag}
\end{figure}

Figure \ref{fig:TBL_diag} compares predicted profiles of the log-law indicator function against DNS and experimental data for ZPG TBLs spanning a wide range of friction Reynolds numbers. The data are displayed in the inner and outer coordinates, respectively, demonstrating inner- and outer-invariance in $\mathit{\Xi}$. The model consistently reproduces the key wall-normal features of $\mathit{\Xi}$ across all cases: the sharp near-wall peak, the subsequent dip associated with the sublinear layer, and the gradual rise into the outer wake region. The progressive expansion of the plateau in the overlap region with increasing $Re_\tau$ is well captured with a single set of $Re_\tau$-independent parameters. Because of inherent scatter in experimental data, the measurements cannot unambiguously discern whether a near-wall second peak in $\mathit{\Xi}$ and its subsequent decline---both attributed to the superlinear layer---exist in high-Reynolds-number ZPG TBLs. By contrast, this superlinear signature is clearly resolved in channel flow at $Re_\tau = 16\,000$.

\begin{figure}
    \centering
    \includegraphics[width=0.48\linewidth]{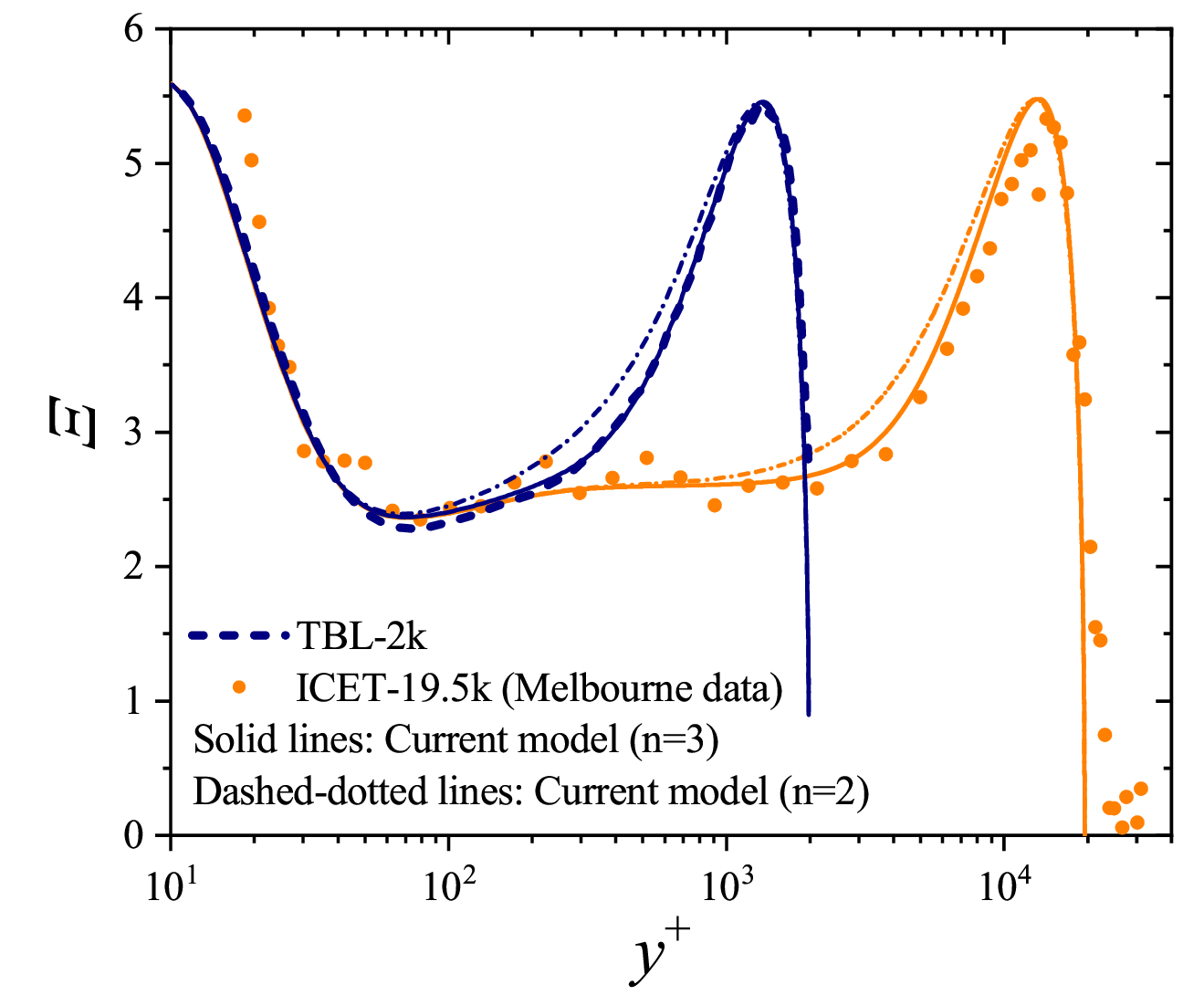}
 \caption{Log-law indicator function $\mathit{\Xi}$ for different TBL cases, compared with predictions of the current model with $n=2$ and $n=3$, respectively.}
 \label{fig:TBL_n}
\end{figure}

Figure \ref{fig:TBL_n} validates the proposal $n=3$ for ZPG TBLs in the present mixing-length model (Appendix \ref{Append:n}). As shown in Fig. \ref{fig:TBL_n}, setting $n=2$ as in pipe and channel flows leads to an earlier deviation from the log law that is significantly different from the DNS and experimental data, whereas $n=3$ agrees very well with the data. 

\begin{figure}
    \centering
    \includegraphics[width=0.475\linewidth]{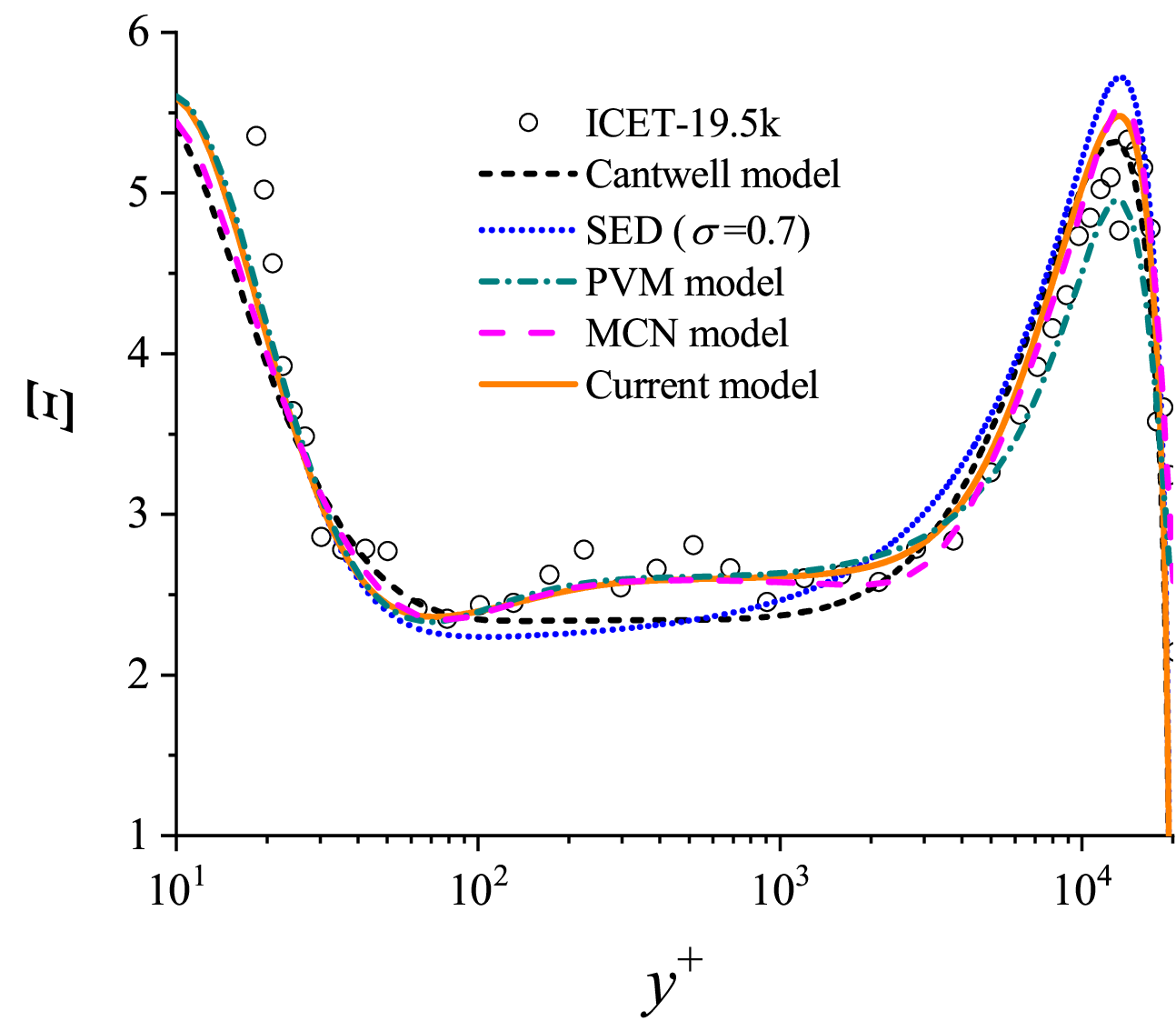}
    \includegraphics[width=0.485\linewidth]{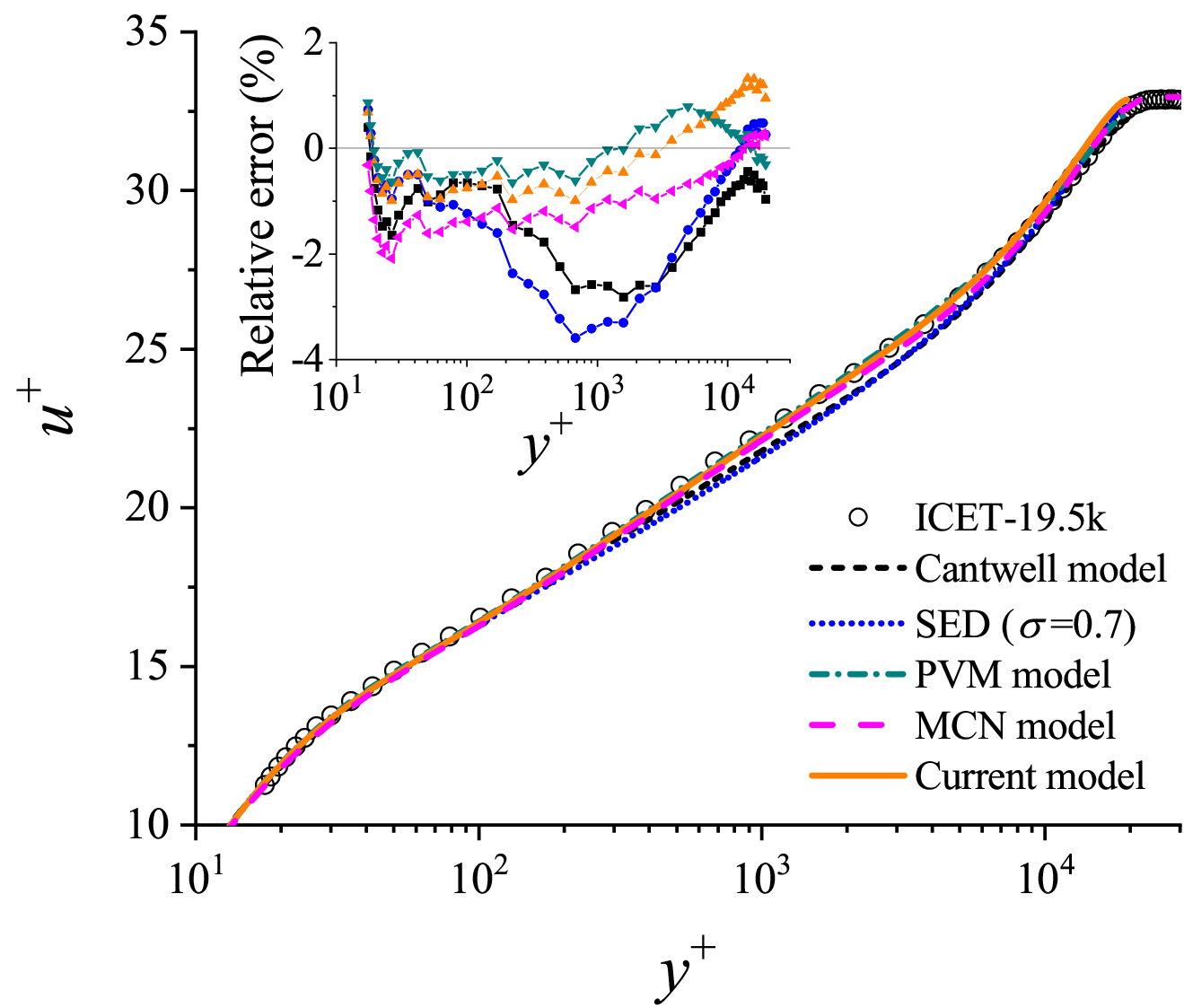}
    \\(a)\quad\quad\quad\quad\quad\quad\quad\quad\quad\quad\quad\quad\quad\quad\quad\quad\quad\quad\quad(b)\\
 \caption{Profiles of (a) the log-law indicator function and (b) the mean velocity for the TBL case ICET-19.5k, compared with predictions of various models. The inset in (b) shows the relative errors of the model predictions.}
 \label{fig:TBL_models}
\end{figure}

Figure \ref{fig:TBL_models} benchmarks the present mixing-length model against four established full-profile formulations, namely the SED model \cite{she2017quantifying}, the Cantwell model \cite{Cantwell2019,Subrahmanyam2022}, the PVM model \cite{Heinz2018}, and the Monkewitz-Chauhan-Nagib model (denoted MCN) \cite{MCN2007}, using the ICET-19.5k ZPG TBL dataset. Fig. \ref{fig:TBL_models}(a) compares profiles of the log-law indicator function. The MCN and PVM models and the present model agree well with the experimental data and differ only slightly. They all capture the $\mathit{\Xi}$ dip across the sublinear layer and its subsequent recovery to an elevated plateau corresponding to a smaller K\'{a}rm\'{a}n constant. In contrast, the SED and Cantwell models do not capture this transitional structure. They underpredict the $\mathit{\Xi}$ plateau level in the overlap region, and the SED additionally notably overpredicts the outer peak in the wake region. Fig. \ref{fig:TBL_models}(b) presents the corresponding mean velocity profiles, with an inset showing relative prediction errors. The SED and Cantwell models produce an apparently shallower slope in the log layer, corresponding to an overestimated K\'{a}rm\'{a}n constant and yielding relative errors of approximately 3\%. In comparison, the MCN, PVM, and the present model achieve relative errors of around 1\%, on par with the experimental uncertainty. In this case, the present model's error is only marginally larger than that of the PVM model. 

\begin{figure}
    \centering
    \includegraphics[width=0.48\linewidth]{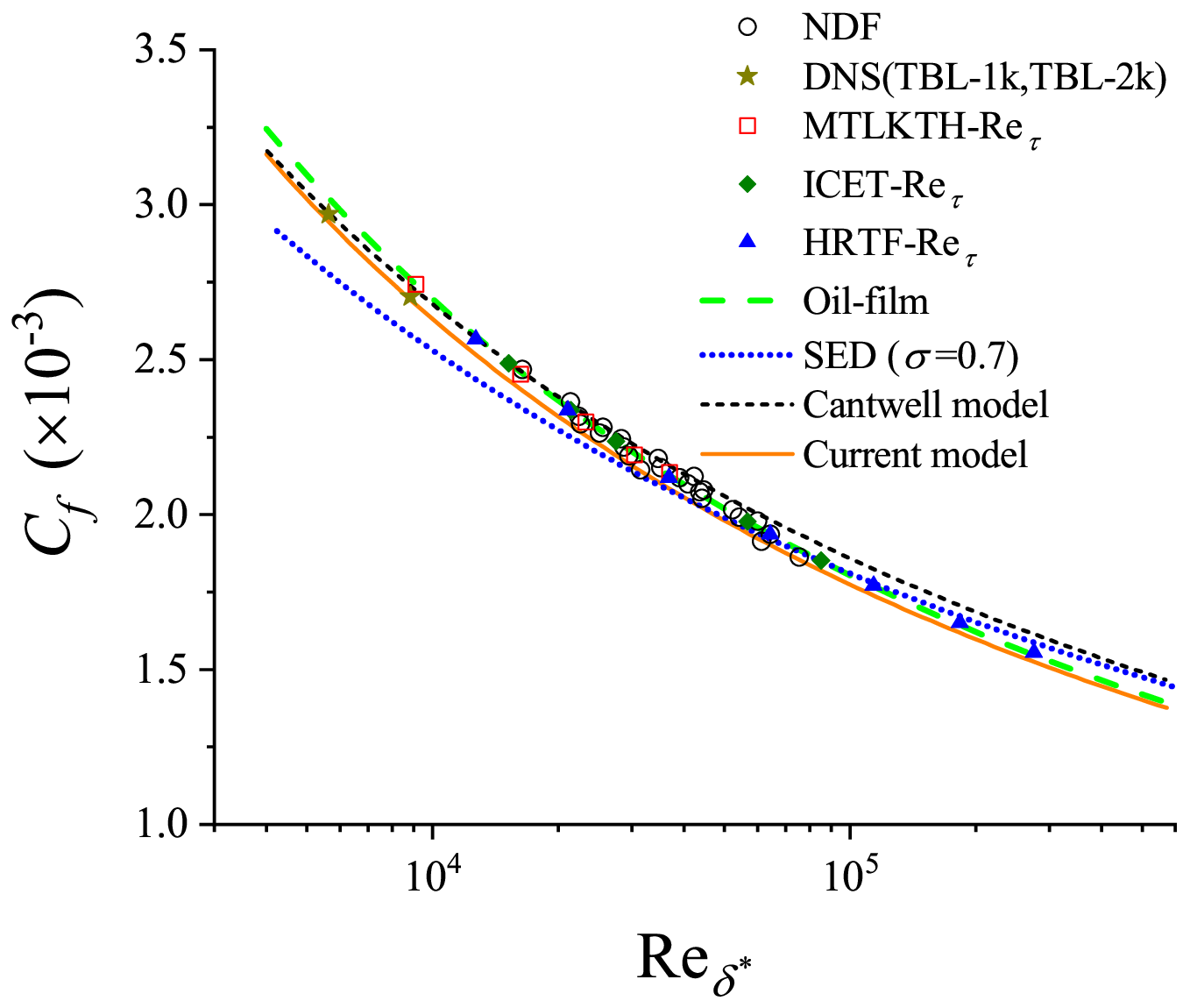}
    \includegraphics[width=0.48\linewidth]{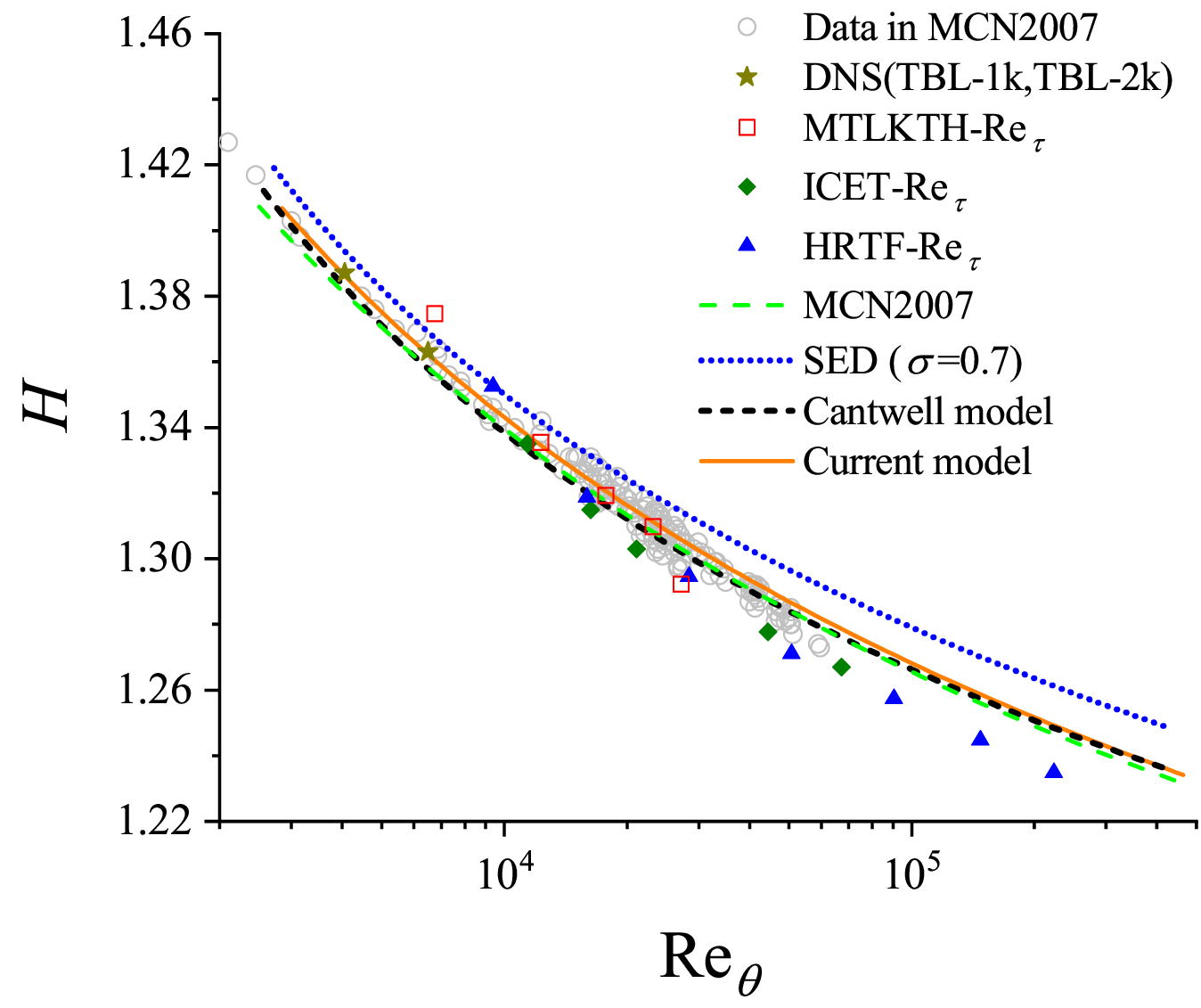}
    \\(a)\quad\quad\quad\quad\quad\quad\quad\quad\quad\quad\quad\quad\quad\quad\quad\quad\quad\quad\quad(b)\\
 \caption{(a) Skin friction coefficient $C_f$ and (b) shape factor $H$ measured in different ZPG-TBL cases, compared to predictions of various models. In (a), NDF denotes the experiments of Nagib et al. \cite{Nagib2004} in the National Diagnostic Facility (NDF) at Illinois Institute of Technology, Chicago, and Oil-film denotes the empirical relation $\sqrt{2/C_f}=\frac{1}{0.38}{\rm ln Re}_\tau+3$ established in \cite{Bailey2013} through Oil film interferometry. In (b), MCN2007 denotes the study by Monkewitz, Chauhan, and Nagib in 2007 \cite{MCN2007}. }
 \label{fig:TBL_CfH}
\end{figure}

Figure \ref{fig:TBL_CfH} compares the Reynolds-number dependence of the skin-friction coefficient $C_f$ and shape factor $H$ for ZPG TBLs predicted by various theories and models against experimental and DNS data. The present model agrees well with the experimental and numerical data for $C_f$, as well as the empirical correlation of Bailey et al. established from oil-film interferometry measurements \cite{Bailey2013}. Because $C_f$ is highly sensitive to $\kappa$, the SED and Cantwell models show noticeable discrepancies. The shape factor is highly sensitive to the velocity profile shape, and the corresponding experimental data show considerable scatter. The present model agrees closely with the MCN \cite{MCN2007} and Cantwell models across the entire investigated Reynolds-number range, and also aligns well with experimental and DNS data. Deviations from the HRTF cases arise at high Reynolds numbers, and their underlying cause warrants further investigation. The SED model moderately overpredicts the shape factor across the Reynolds number range.

\subsection{\label{subsec:Valid_Pipe}Pipe flows}
\begin{figure}
    \centering
    \includegraphics[width=0.475\linewidth]{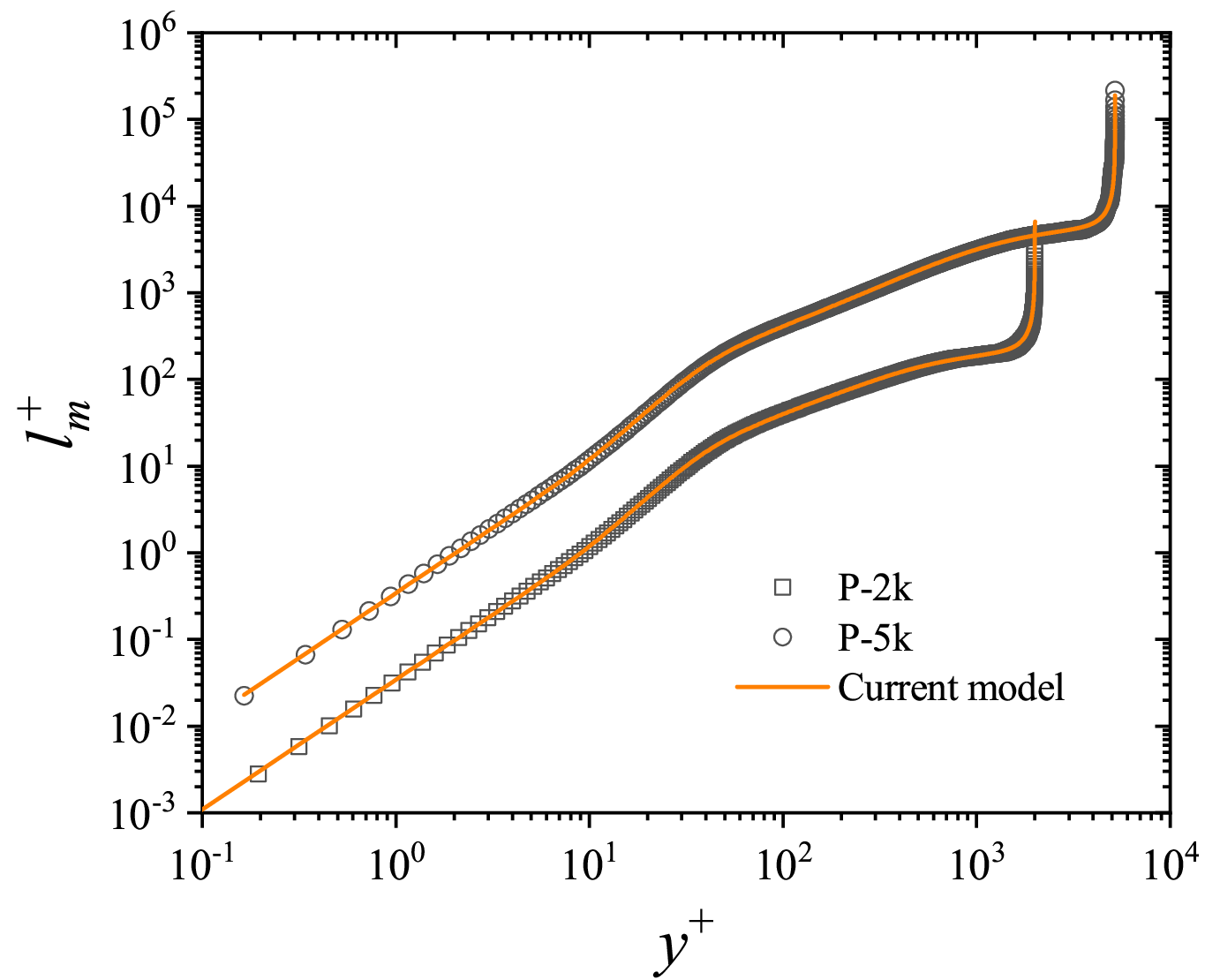}
    \includegraphics[width=0.485\linewidth]{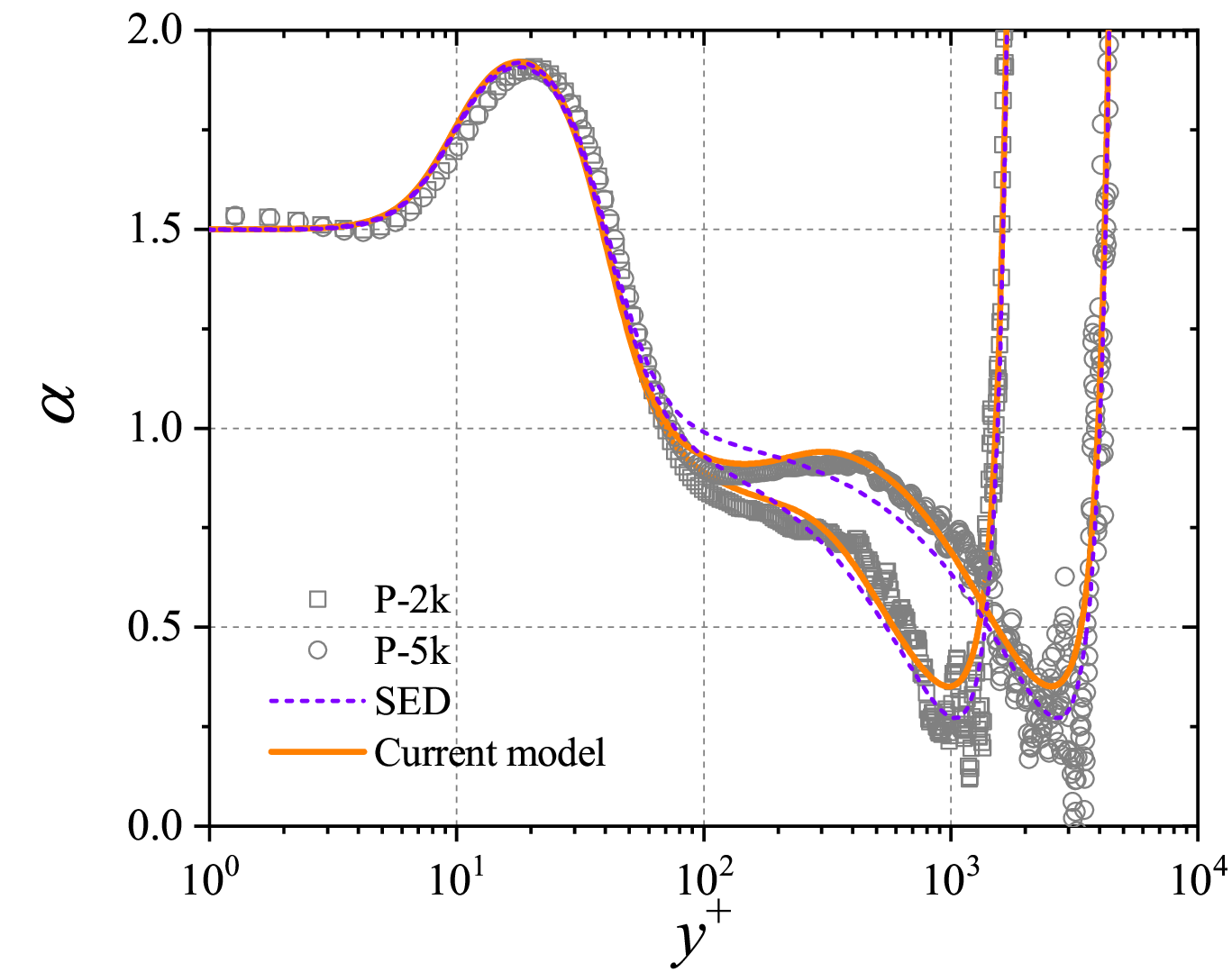}
    \\(a)\quad\quad\quad\quad\quad\quad\quad\quad\quad\quad\quad\quad\quad\quad\quad\quad\quad\quad\quad(b)\\
    \includegraphics[width=0.47\linewidth]{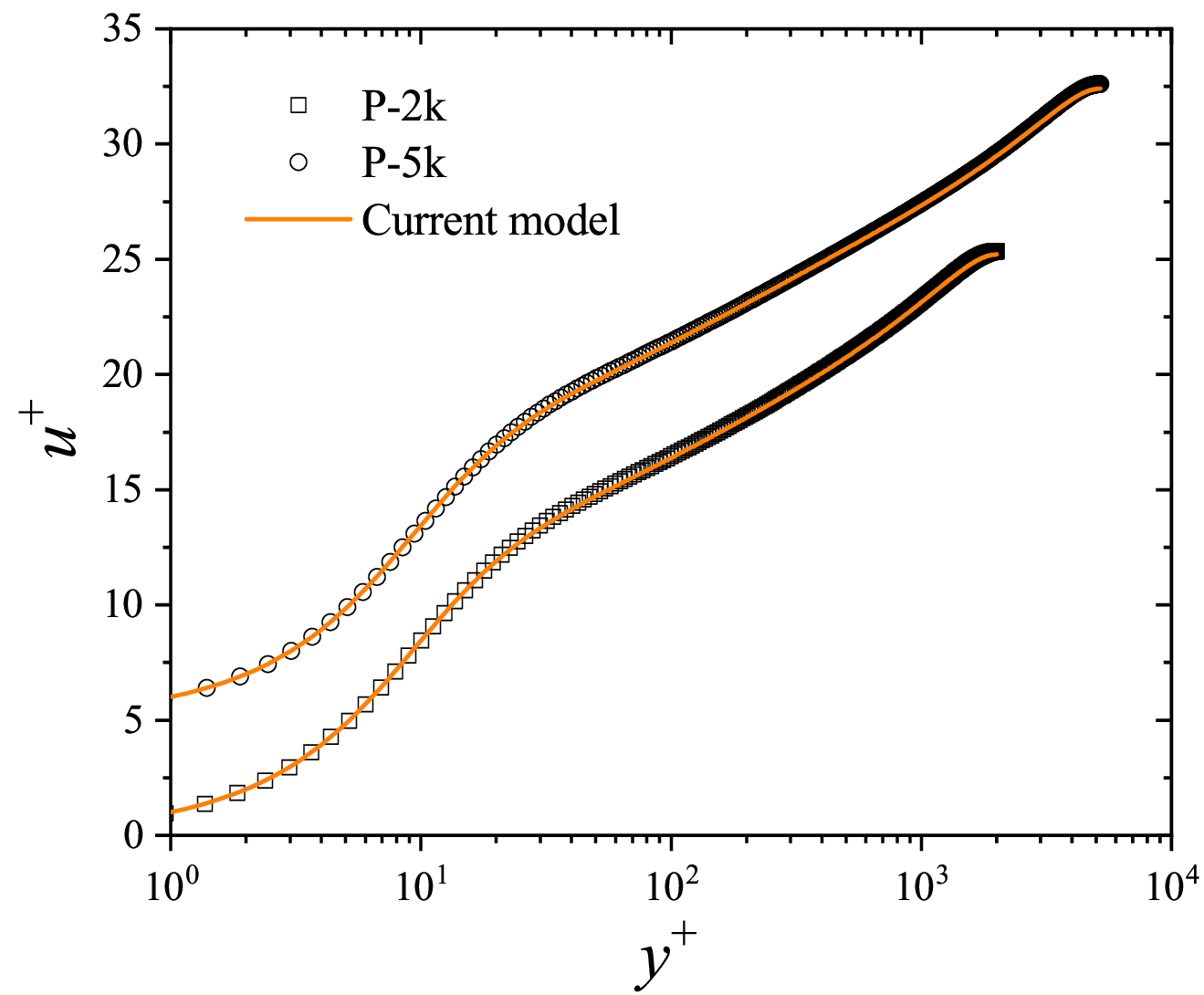}
    \includegraphics[width=0.47\linewidth]{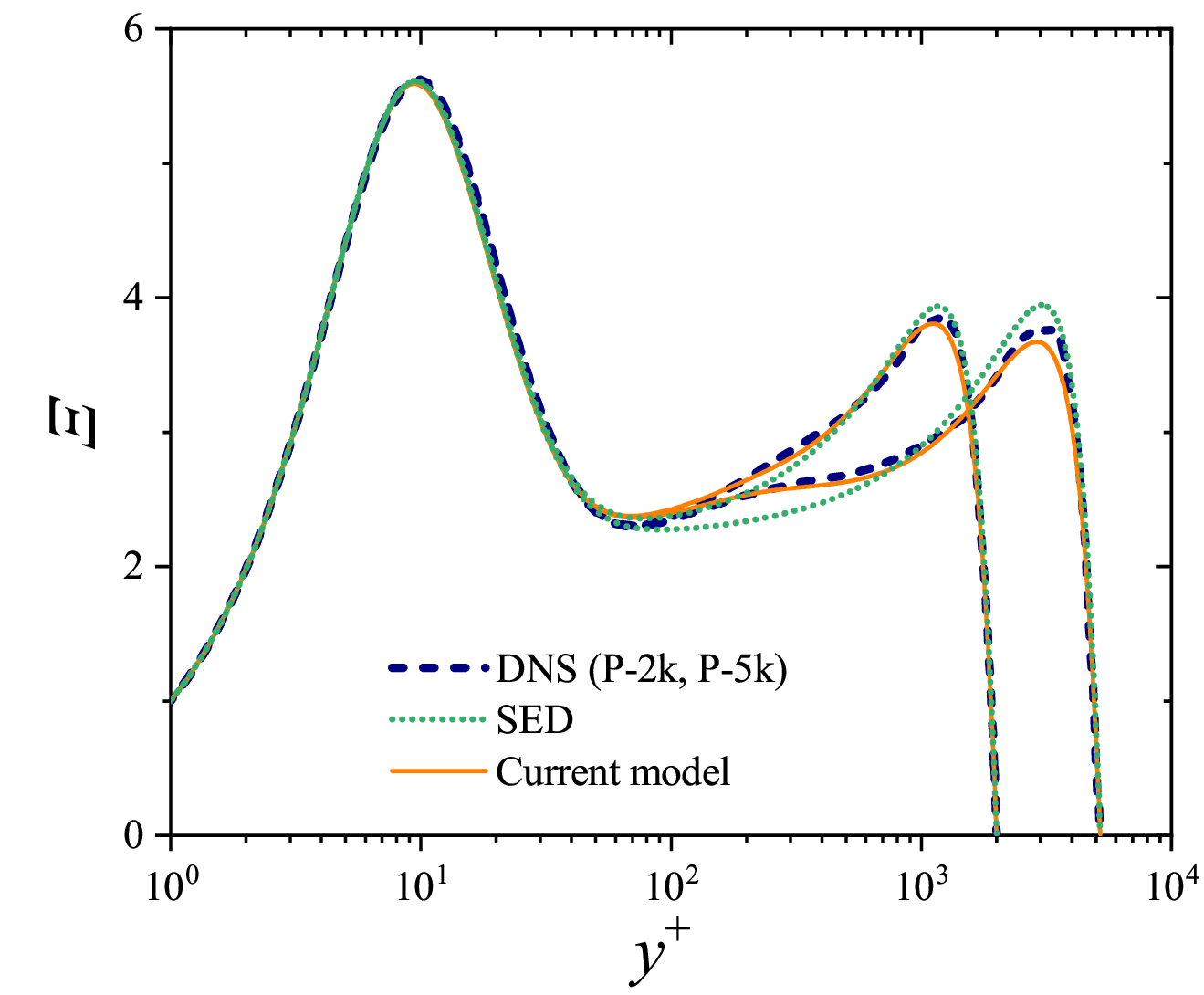}
    \\(c)\quad\quad\quad\quad\quad\quad\quad\quad\quad\quad\quad\quad\quad\quad\quad\quad\quad\quad\quad(d)\\
 \caption{Profiles of (a) the mixing-length $\ell_m^+$, (b) the local scaling exponent $\alpha$, (c) the mean velocity $u^+$, and (d) the log-law indicator function $\mathit{\Xi}$ acquired from DNS cases P-2k and P-5k, compared with predictions of the current model. In (b) and (d), the corresponding SED predictions are also presented. For clarity, the curves are shifted by 10 in (a) and 5 in (c).}
 \label{fig:P2k5k}
\end{figure}

Figure \ref{fig:P2k5k} validates the present model against the DNS cases P-2k and P-5k for turbulent pipe flows. Panels (a) and (c) compare the predicted mixing length and mean velocity with the DNS data over the entire wall-normal range, whereas panels (b) and (d) examine the local scaling exponent of the mixing length and the log-law indicator function, which are far more sensitive quantities. The present model agrees closely with the DNS data throughout the profile and, in particular, captures the undulation of both $\alpha$ and $\mathit{\Xi}$ across the overlap region. The SED model, by contrast, incorporates
neither a description of the mesolayer nor the first-order $\sqrt{\tau^+}$ weighting, and therefore fails to reproduce this undulation in the overlap region, in close analogy with the channel-flow results presented in Figs. \ref{fig:multilayer} and \ref{fig:diag}.

\begin{figure}
    \centering
    \includegraphics[width=0.48\linewidth]{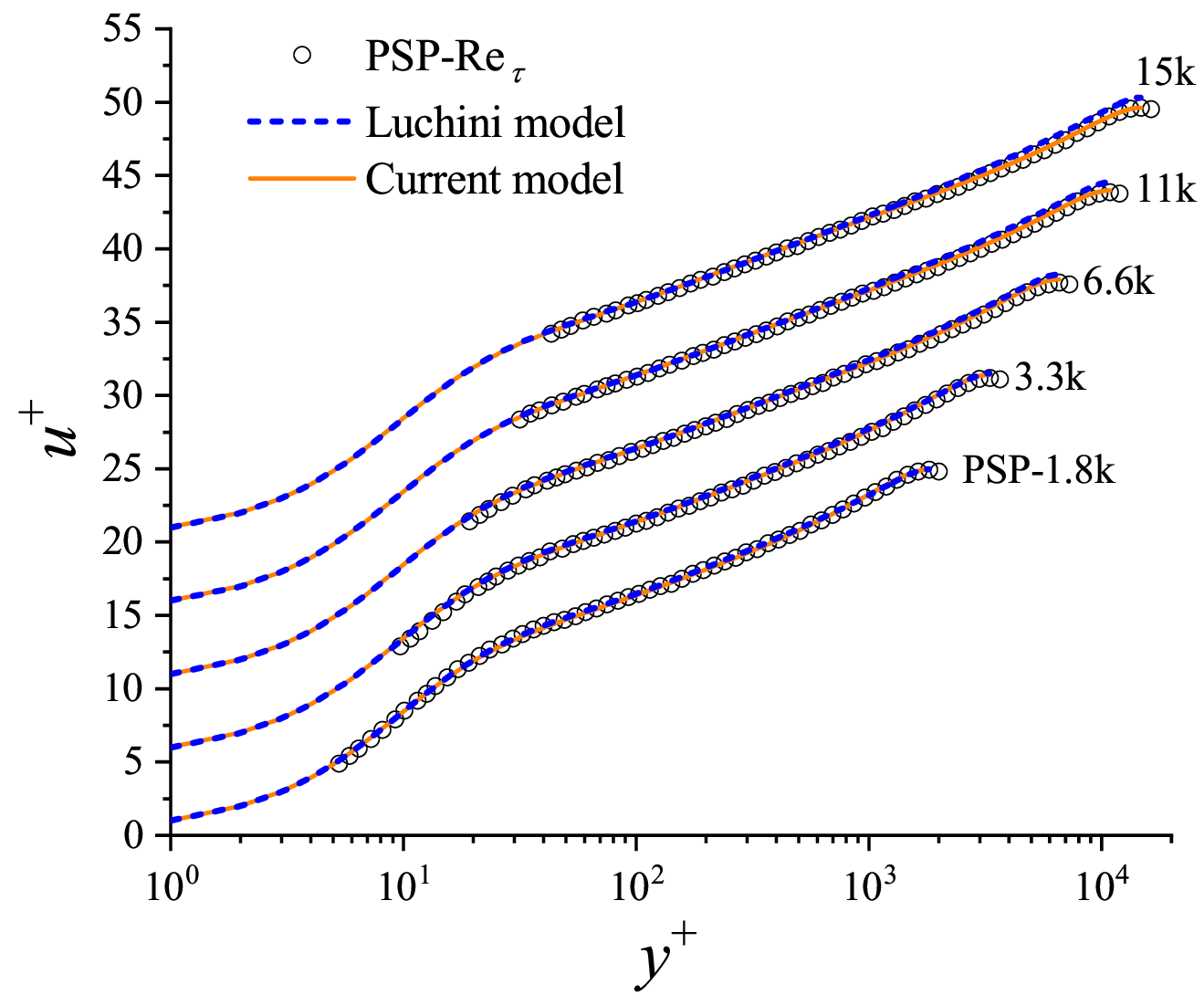}
    \includegraphics[width=0.48\linewidth]{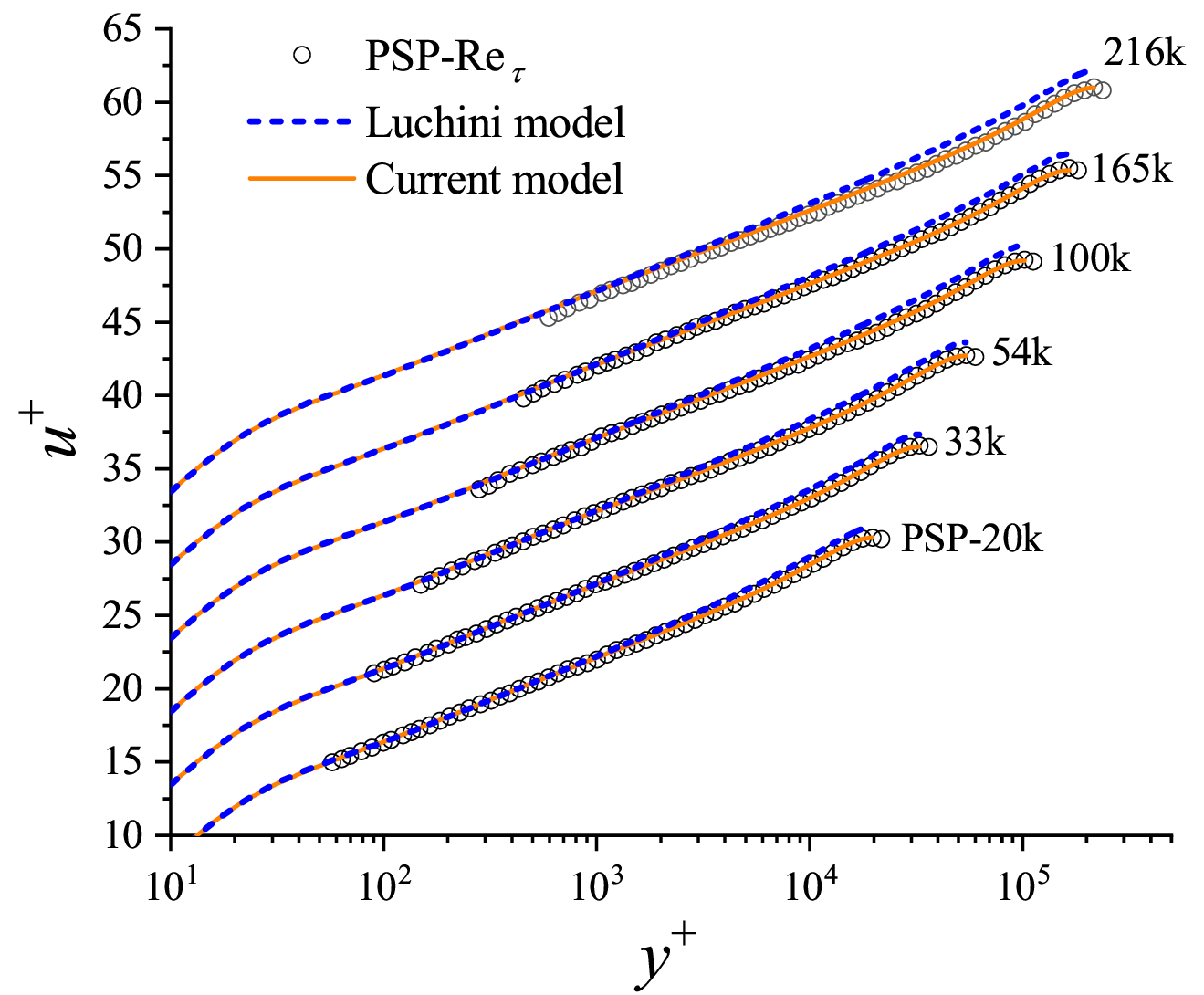}
 \caption{Profiles of mean velocity $u^+$ from the PSP cases, compared with predictions of the Luchini model and the current model. The curves are shifted by 5 for clarity.}
 \label{fig:HR_PSP_u}
\end{figure}

Figure \ref{fig:HR_PSP_u} compares the mean-velocity profiles predicted by the present model and the Luchini model \cite{Luchini2018} with the data of the Princeton SuperPipe experiments (i.e., the PSP cases) \cite{McKeon2004}. For $Re_\tau<10^4$, both models agree excellently with the measurements. For $Re_\tau>10^4$, however, the Luchini model progressively overestimates $u^+$ in the log-law and outer regions as the Reynolds number increases. In contrast, the present model accurately reproduces the Reynolds-number dependence of the measured velocity profiles. This behavior follows from the prediction of the present model that the log-law region emerges and thickens gradually once $Re_\tau$ is about $O(10^4)$, with a K\'{a}rm\'{a}n constant $\kappa=0.421$ that is substantially larger than the value $0.392$ embedded in the Luchini model. The correspondingly smaller log-law slope $1/\kappa$ is consistent with the characteristics of the data. For the highest-Reynolds-number case PSP-216k, the measured profile falls distinctly below the predictions of both the Luchini model and the present model. This deviation may be attributed to wall-roughness effects, as suggested by McKeon et al. \cite{McKeon2004}, although experimental uncertainties cannot be ruled out. We note that the DNS and PSP datasets were used to calibrate the parameters $\zeta$ and $y^{+}_{\log^{-}}$, so that Figs. \ref{fig:P2k5k} and \ref{fig:HR_PSP_u} serve as a self-consistency check of the present model.

\begin{figure}
    \centering
    \includegraphics[width=0.48\linewidth]{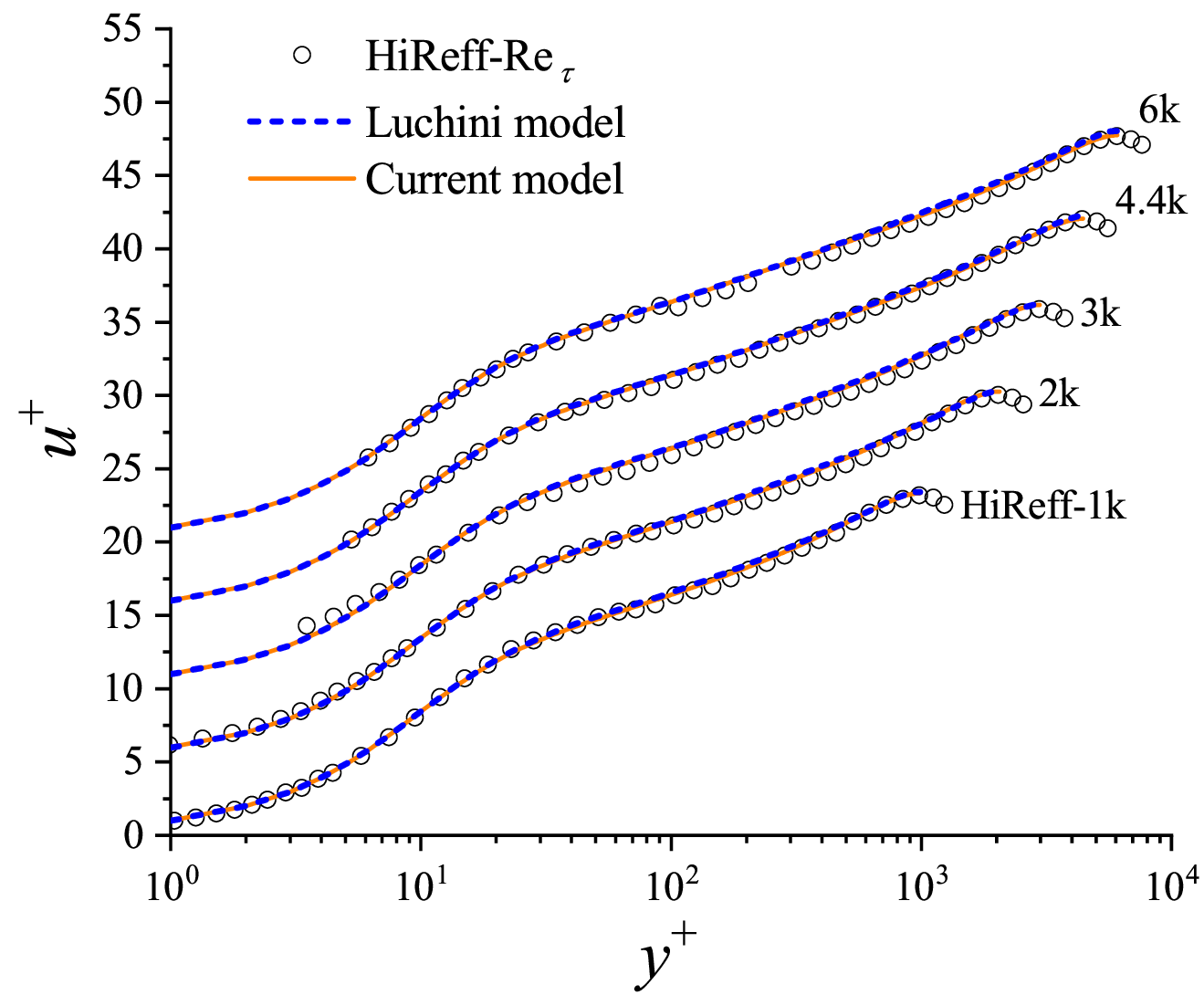}
    \includegraphics[width=0.48\linewidth]{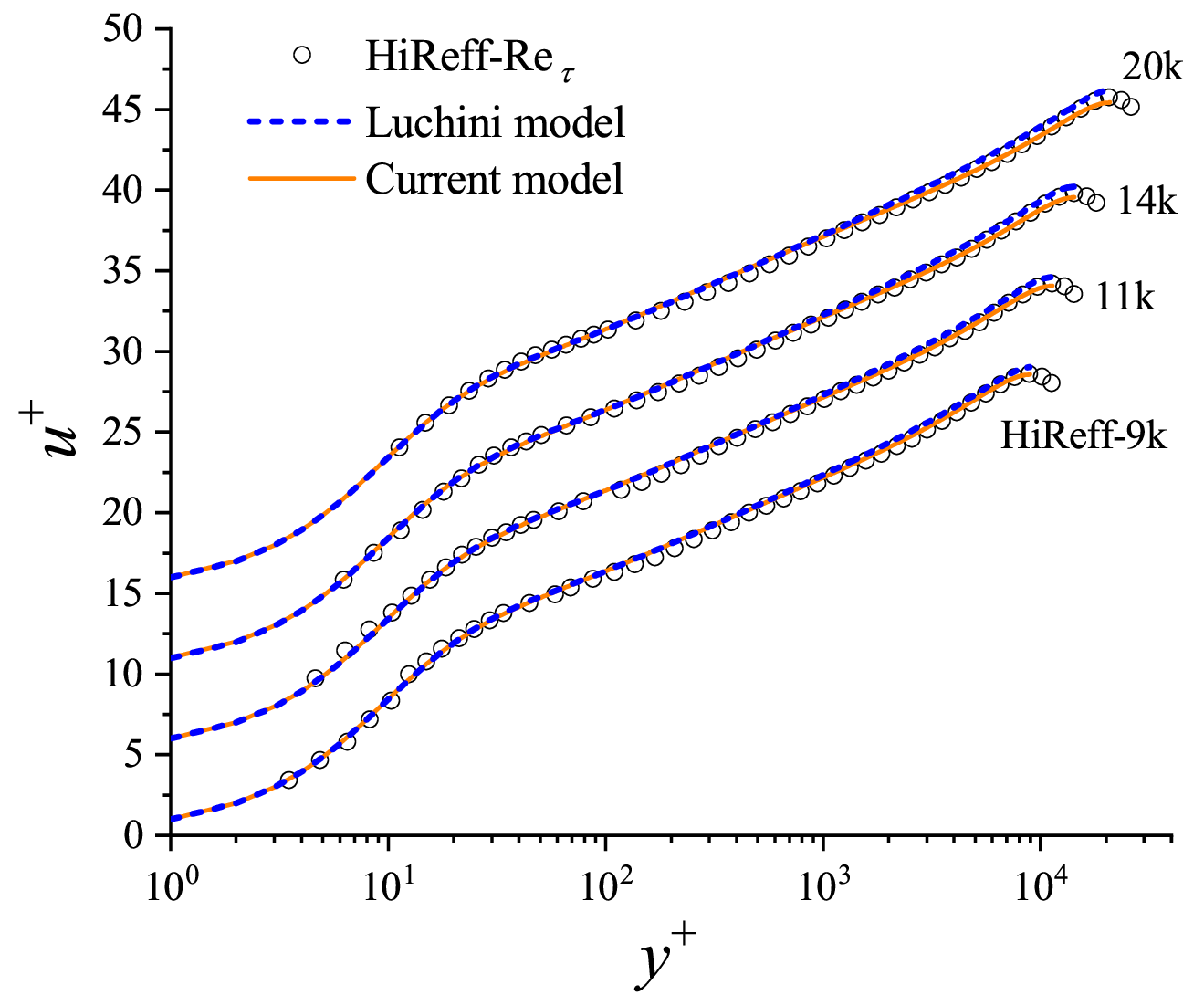}
 \caption{Profiles of mean velocity $u^+$ from the HiReff cases, compared with predictions of the Luchini model and the current model. The curves are shifted by 5 for clarity.}
 \label{fig:HR_HiReff_u}
\end{figure}

Figure \ref{fig:HR_HiReff_u} validates the present model against the HiReff dataset \cite{Ono2022}, which is independent of the data employed to calibrate the model parameters. Unlike the PSP experiments, the HiReff measurements were performed in a water pipe using laser Doppler velocimetry (LDV). Different from earlier measurements carried out in the same facility \cite{Furuichi2015,Furuichi2018}, these data have higher spatial resolution and have been corrected to minimize optical effects \cite{Ono2022,Ono2023}. Overall, the present model agrees well with the experimental data over the full profile across the wide Reynolds-number range covered ($Re_\tau \simeq 10^3-2\times 10^4$). The data likewise reveal the formation of a log law with a lower slope once $Re_\tau > 10^4$, consistent with the PSP datasets.

\begin{figure}
    \centering
    \includegraphics[width=0.45\linewidth]{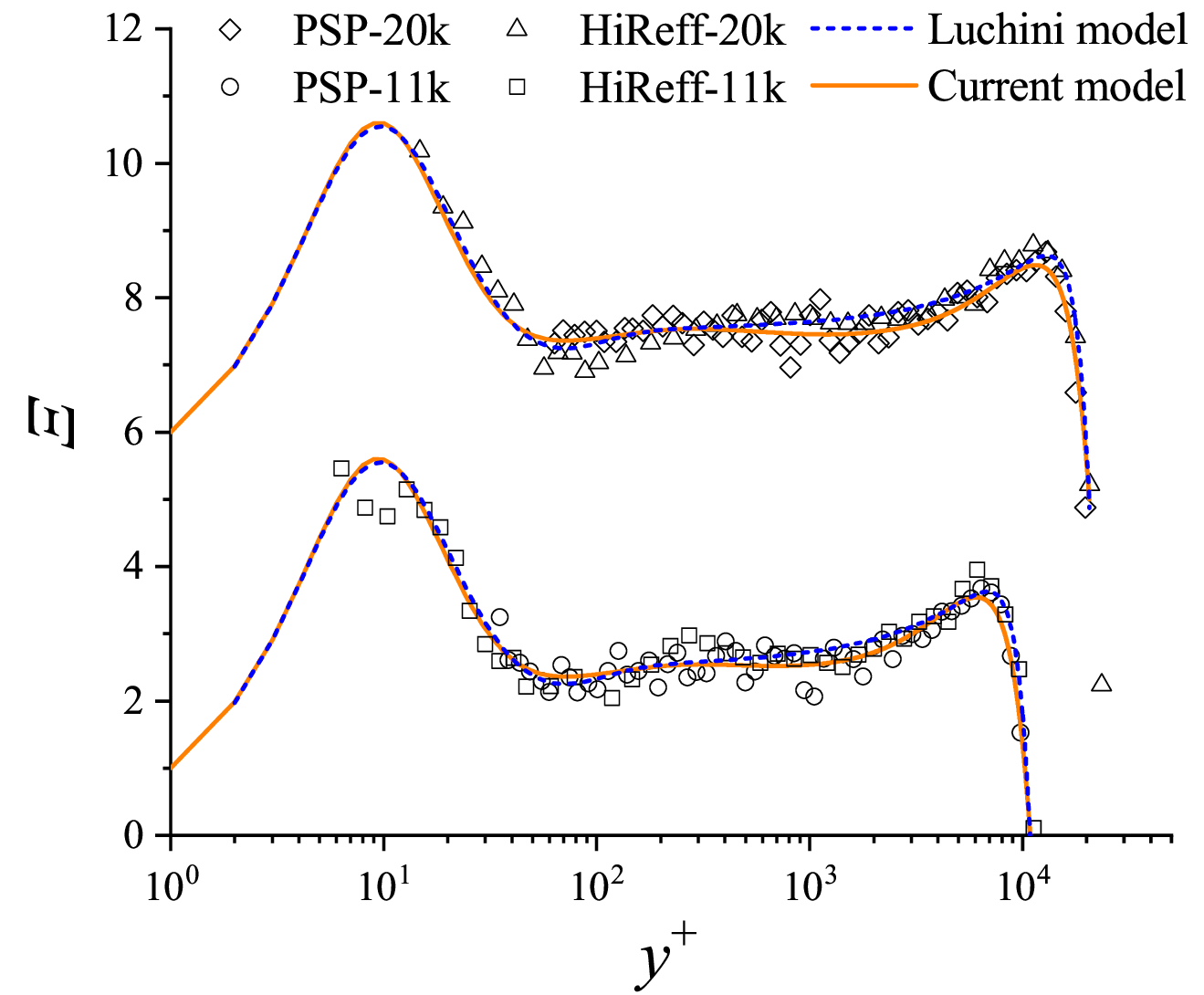}
 \caption{Log-law indicator function $\mathit{\Xi}$ of pipe-flow cases, compared with predictions of the current model and the Luchini model. The curves are shifted by 5 for clarity.}
 \label{fig:MR_pipe_diag}
\end{figure}

Fig. \ref{fig:MR_pipe_diag} presents the log-law indicator function $\Xi$ acquired from the two experimental datasets, compared with predictions of the Luchini model and the present model. Overall, the $\Xi$ profiles predicted by both models agree reasonably well with the data. Due to the scatter present in the experimental data, the $\Xi$ profiles do not permit the two models to be distinguished.

\begin{figure}
    \centering
    \includegraphics[width=0.45\linewidth]{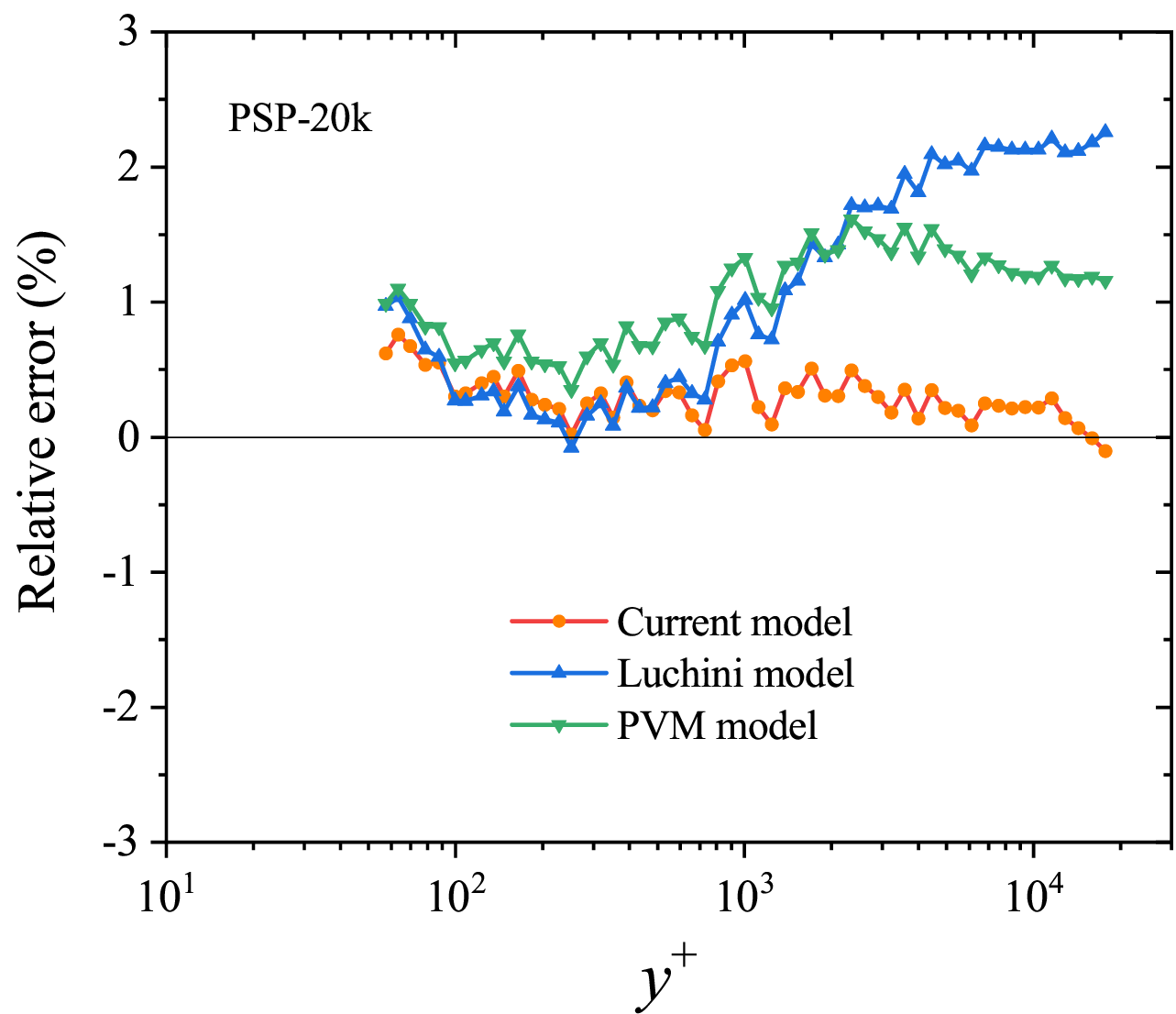}
    \includegraphics[width=0.45\linewidth]{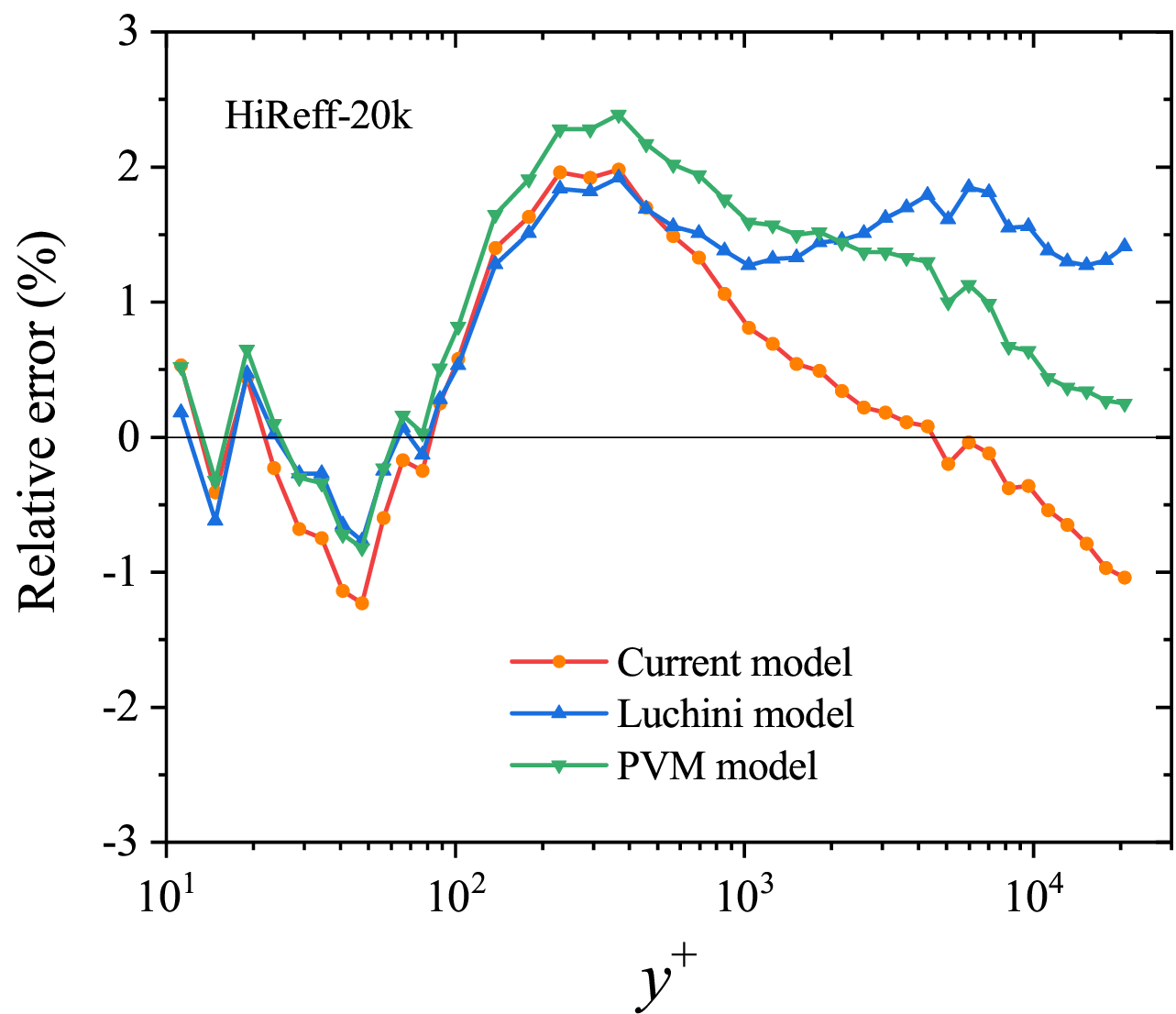}
    \\(a)\quad\quad\quad\quad\quad\quad\quad\quad\quad\quad\quad\quad\quad\quad\quad\quad\quad\quad\quad(b)\\
 \caption{Relative errors of various models in predicting the mean velocity profiles of cases (a) PSP-20k and (b) HiReff-20k.}
 \label{fig:HiReff_20k_error}
\end{figure}

Fig. \ref{fig:HiReff_20k_error} therefore compares the relative errors of the mean-velocity predictions of the Luchini model, the PVM model, and the present
model. All three models take into account the mesolayer effects, and both the PVM and the present model also describe the dual log-law structure. In panel (a), the present model yields prediction errors below $1\%$. This is partly because the present model calibrates its parameters with McKeon's data, whose $\kappa = 0.421$ is substantially larger than the $0.4$ adopted in the PVM and the $0.392$ adopted in the Luchini model. Panel (b) presents the relative errors of the three models for case HiReff-20k. All three models exhibit a maximum positive error of about $2\%$ near $y^+ \approx 300$, i.e.,
near $y^{+}_{\rm V}$, whose origin may need to be sought on the experimental side. Over the full profile, the present model performs slightly better than the other two models for this case.

\begin{figure}
    \centering
    \includegraphics[width=0.48\linewidth]{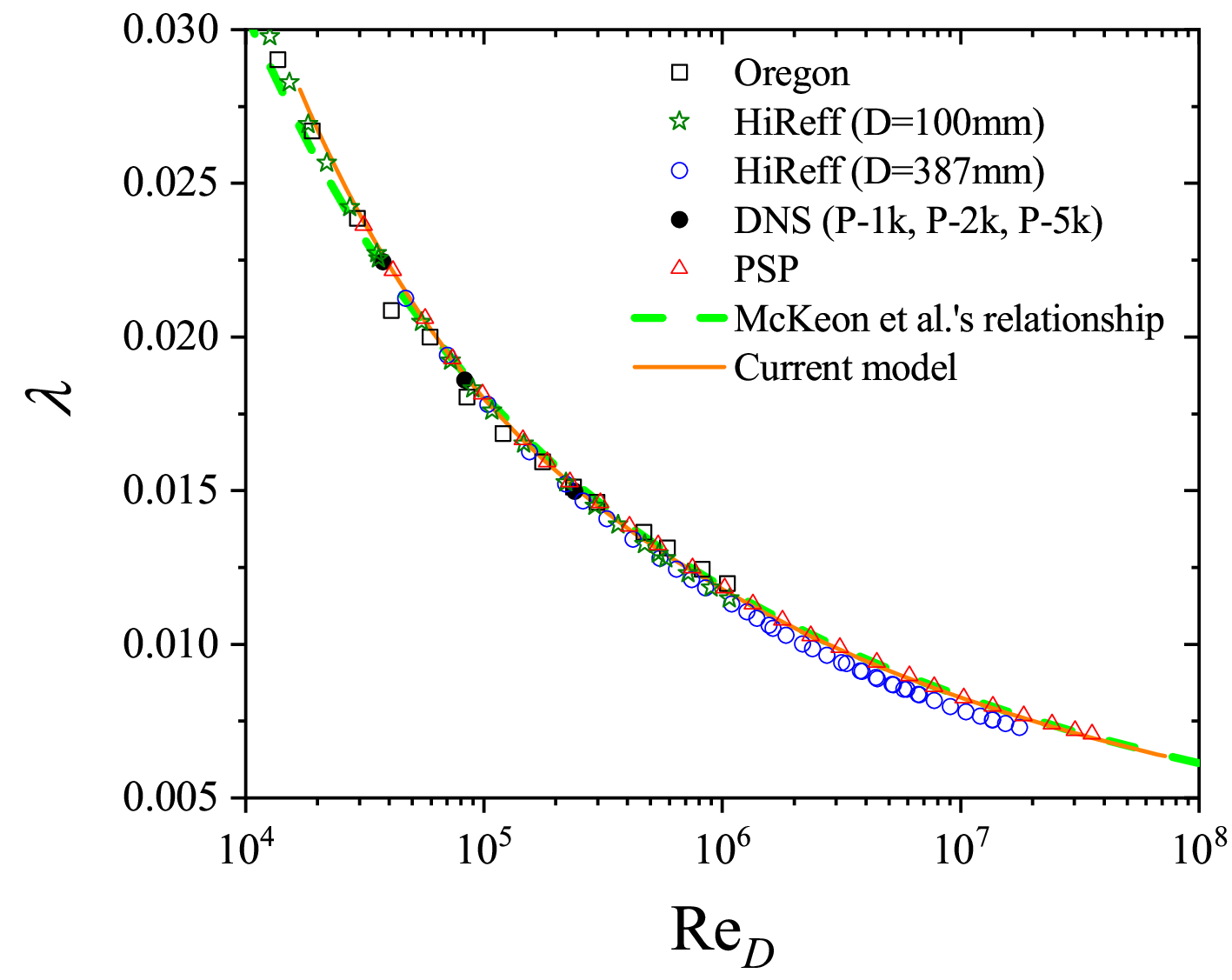}
    \includegraphics[width=0.46\linewidth]{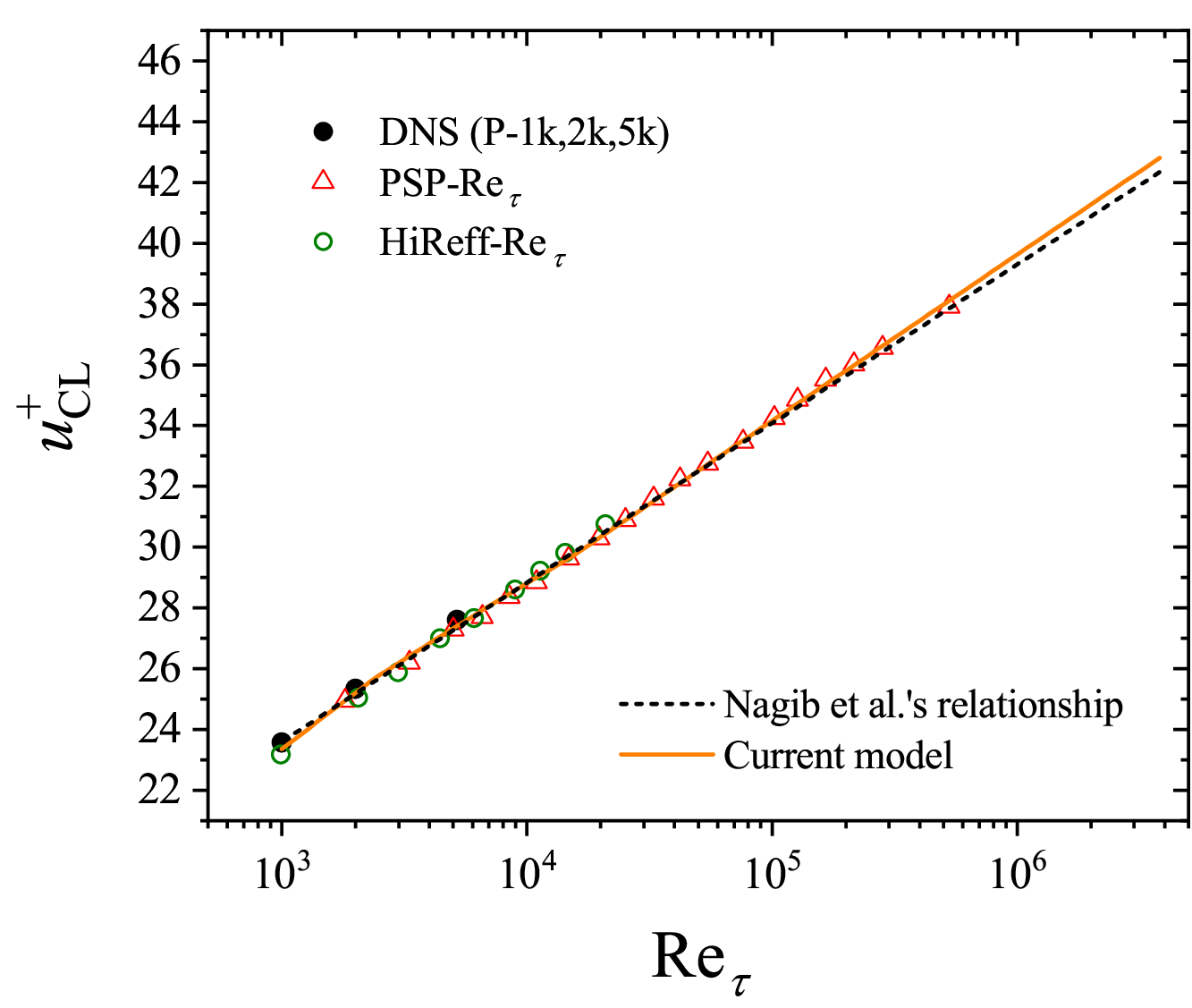}
    \\(a)\quad\quad\quad\quad\quad\quad\quad\quad\quad\quad\quad\quad\quad\quad\quad\quad\quad\quad\quad(b)\\
 \caption{(a) Friction factor $\lambda$ versus bulk Reynolds number $\mathrm{Re}_D$. (b) Centerline mean velocity $u_{\rm CL}^+$ versus friction Reynolds number $\mathrm{Re}_\tau$.}
 \label{fig:lambda}
\end{figure}

Fig. \ref{fig:lambda}(a) shows the Reynolds-number dependence of the skin-friction factor $\lambda$. The Oregon friction data are taken from Ref. \cite{Swanson2002}, the HiReff data from Ref. \cite{Furuichi2015}, and the PSP data from Refs. \cite{McKeon2004a,McKeon2005}. The present model agrees well with the empirical correlation developed by McKeon et al. \cite{McKeon2004a}, ${1}/{\sqrt{\lambda}} = 1.93\,\log_{10}\!(Re_D\sqrt{\lambda}) - 0.537$, where $Re_D$ is the bulk Reynolds number. Since the present model calibrates its parameters with McKeon et al.'s experimental data, this agreement attests to the model's self-consistency. The high-Reynolds-number results of HiReff are distinctly smaller than the PSP results, which is a discrepancy that needs to be elucidated \cite{Ono2025}. Panel (b) shows the variation of the centerline velocity $u^{+}_{\mathrm{CL}}$ with the Reynolds number. Over a wide Reynolds-number range, the model agrees well with both the experimental data and Nagib et al.'s latest empirical correlation \cite{Nagib2026}, which is $u^{+}_{\mathrm{CL}}=1/0.44\,\ln\!Re_\tau+7.9$. Note that Nagib et al.'s correlation is based on recent results from the Long Pipe facility at CICLOPE (Center for International Cooperation in Long Pipe Experiments) of the University of Bologna \cite{Willert2017} and is independent of the PSP and HiReff experiments. Also note that $\kappa=0.44$ in Nagib et al.'s correlation is significantly larger than the present 0.421, but only leads to discrepancies in $u^{+}_{\mathrm{CL}}$ of about 0.2\%--1.7\% within $10^3<Re_\tau<10^6$.

\subsection{\label{subsec:Valid_Channel}Channel flows}
We next assess the model for channel flows. Because high-Reynolds-number experimental data for channel flows are unavailable, we assume that channel and pipe flows share the same superlinear-layer parameters $\zeta$ and $y^{+}_{\rm log-}$. This assumption implies identical K\'{a}rm\'{a}n constants for channel and pipe flows, and its confirmation awaits future high-Reynolds-number experiments, which are, however, extremely difficult to perform. Nevertheless, assuming the model parameters are independent of the Reynolds number, the finite-Reynolds-number DNS results allow us to assess whether these two parameters are reasonable for channel flows. 

\begin{figure}
    \centering
    \includegraphics[width=0.48\linewidth]{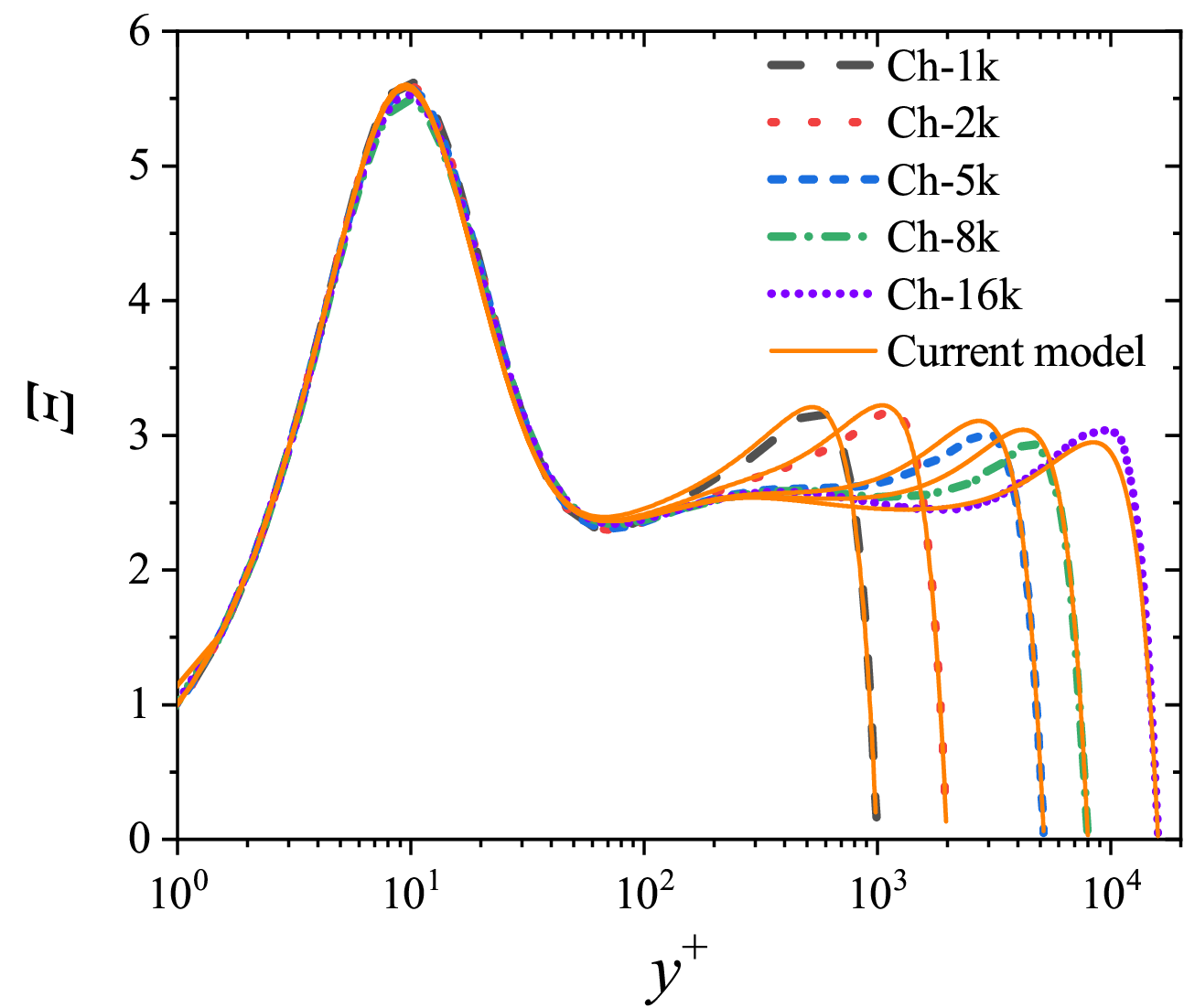}
 \caption{Log-law indicator function $\mathit{\Xi}$ from the channel-flow DNS cases in Table \ref{tab:cases}, compared with predictions of the current model.}
 \label{fig:diag_channel_newsed}
\end{figure}

Fig. \ref{fig:diag_channel_newsed} compares the log-law indicator functions $\mathit{\Xi}$ obtained from the channel-flow DNS cases with the predictions of the present model, thereby complementing Fig. \ref{fig:diag_multilayer}(a). The present model captures the Reynolds-number evolution of the $\mathit{\Xi}$ profile in channel flows, a behavior already described in detail in Sec. \ref{sec:Observ}. This is achieved mainly through the anomalous scaling laws the model assigns to the mixing length in the sublinear and superlinear layers, along with modulation by the first-order $\sqrt{\tau^{+}}$ weighting.

\begin{figure}
    \centering
    \includegraphics[width=0.47\linewidth]{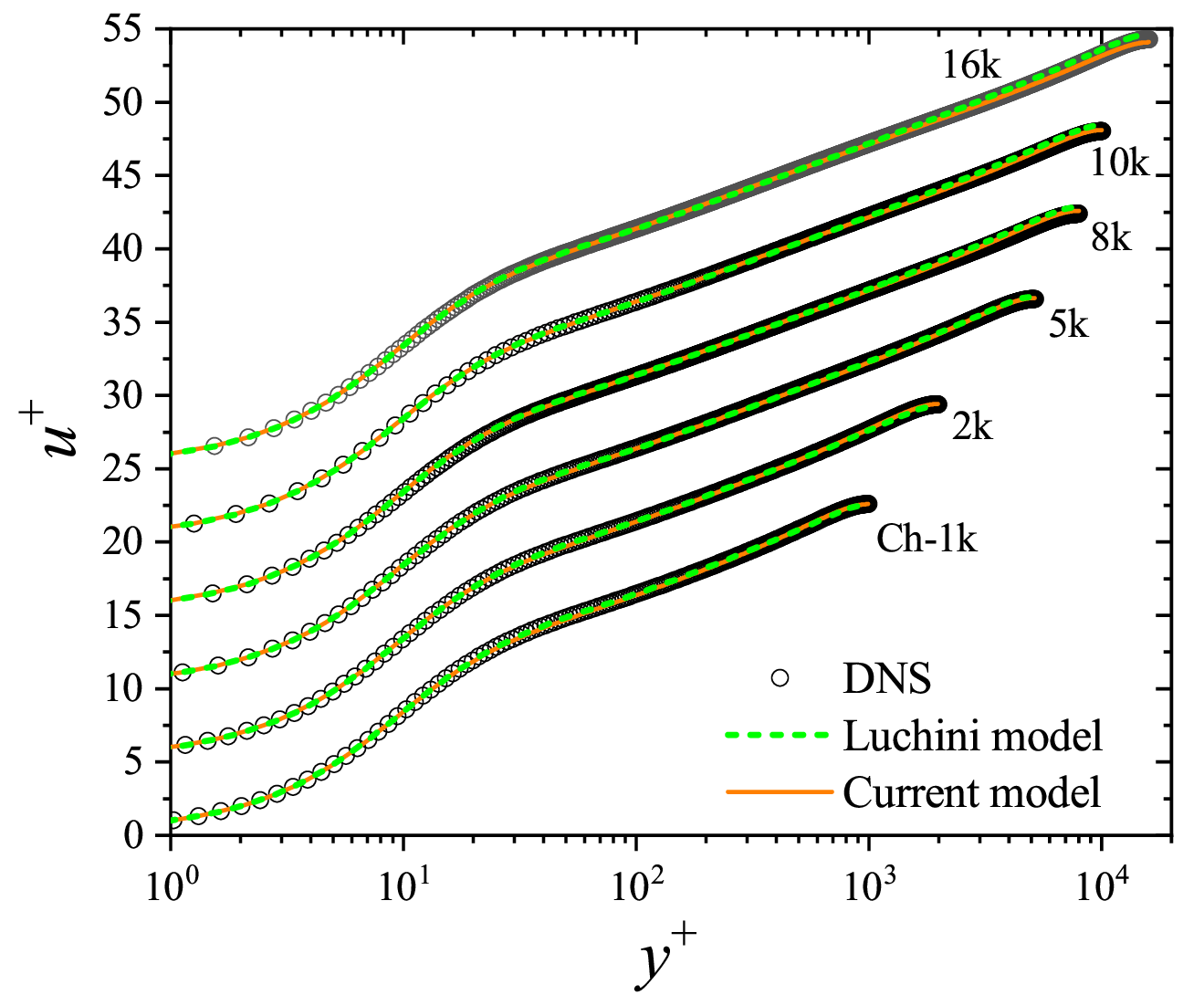}
    \includegraphics[width=0.475\linewidth]{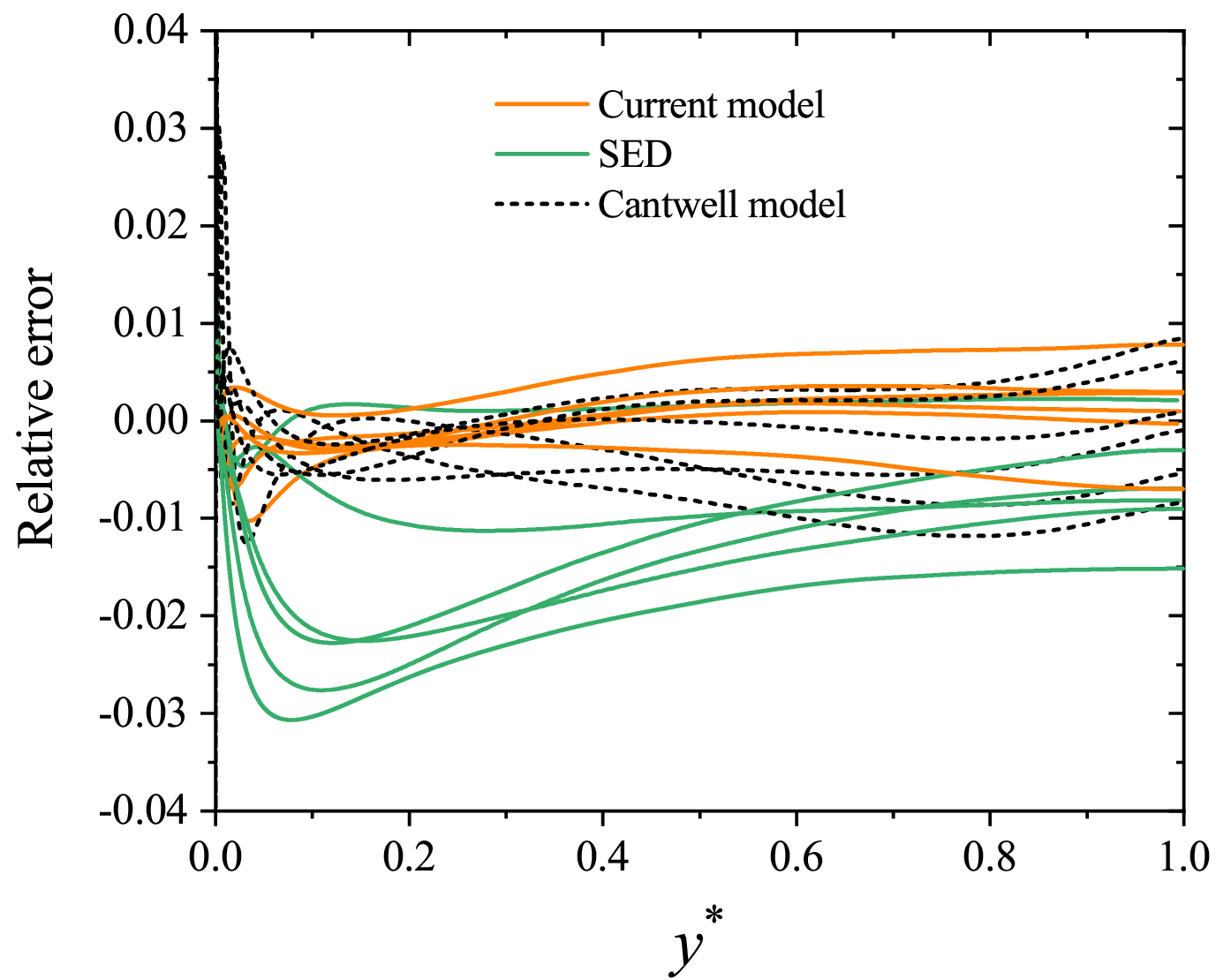}
    \\(a)\quad\quad\quad\quad\quad\quad\quad\quad\quad\quad\quad\quad\quad\quad\quad\quad\quad\quad\quad(b)\\ 
\caption{(a) Mean velocity profiles from the channel-flow DNS cases in Table \ref{tab:cases}, compared with predictions of the current model and the Luchini model. (b) Relative prediction errors of the SED model, the Cantwell model, and the current model for the six channel-flow DNS cases.}
 \label{fig:u_channel_newsed}
\end{figure}

Figure \ref{fig:u_channel_newsed}(a) compares the DNS mean-velocity profiles with the predictions of the present model and the Luchini model. Over the Reynolds-number range covered by the DNS cases, both models describe the DNS profiles well. Fig. \ref{fig:u_channel_newsed}(b) compares the relative prediction errors of the present model, the SED model, and the Cantwell model for the six channel-flow cases. The Cantwell model deviates by about
3\% within a thin layer adjacent to the wall, stemming from its van Driest damping model setting, while elsewhere its deviation from the DNS data remains within 1\%, consistent with the accuracy reported in the original paper. By contrast, the SED model deviates by as much as 3\% in the log-law region, owing to its lack of a description of the mesolayer effect and to its K\'{a}rm\'{a}n constant of 0.45. The present model keeps the error within 1\% over the full profile at every Reynolds number considered. Therefore, the present model better represents mean velocity than the SED and Cantwell mixing-length models.

Note that the deviations of the SED model become pronounced only at moderate and high Reynolds numbers. This partly explains why the original SED paper \cite{she2017quantifying} reported prediction errors within 1\% for channel flows: at that time, only channel-flow DNS data at $Re_\tau \lesssim 1000$ were analyzed. For channel-flow experimental data at $Re_\tau \approx 4000$, a closer fit to the measurements was obtained by adjusting the two parameters $y^{+}_{b}$ and $r_{c}$. A similar adjustment was made in the analysis of the Princeton SuperPipe data \cite{she2017quantifying}. We argue, however, that modifying $y^{+}_{b}$ can cause a pronounced departure in the velocity profile in the buffer layer and the adjacent region above it, which would violate inner-layer invariance. This violation may have gone unnoticed because the experimental data lacked near-wall measurements.

\subsection{\label{subsec:Valid_Asymp}Model asymptotics and extrapolations}
\begin{figure}
    \centering
    \includegraphics[width=0.47\linewidth]{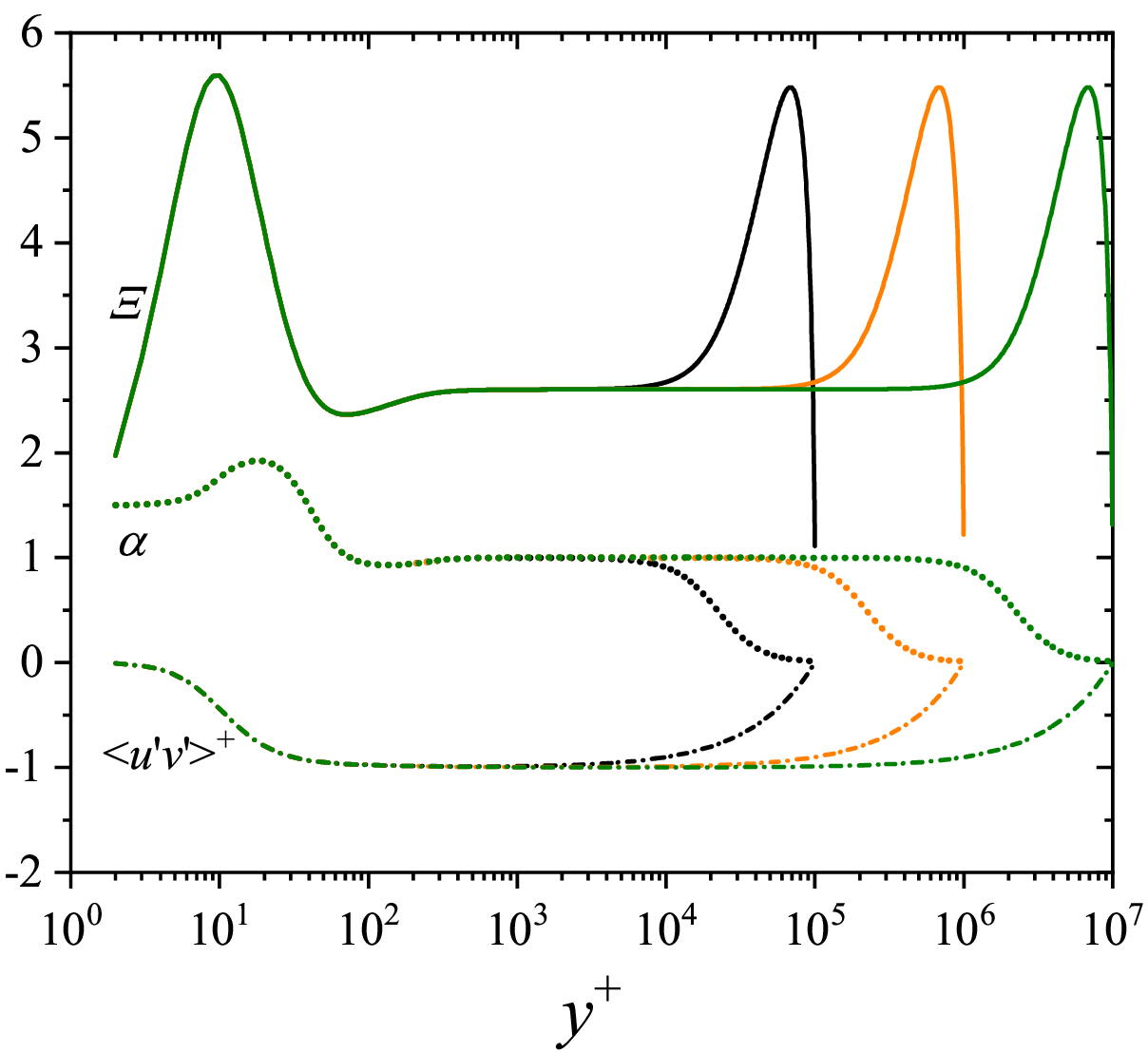}
    \includegraphics[width=0.47\linewidth]{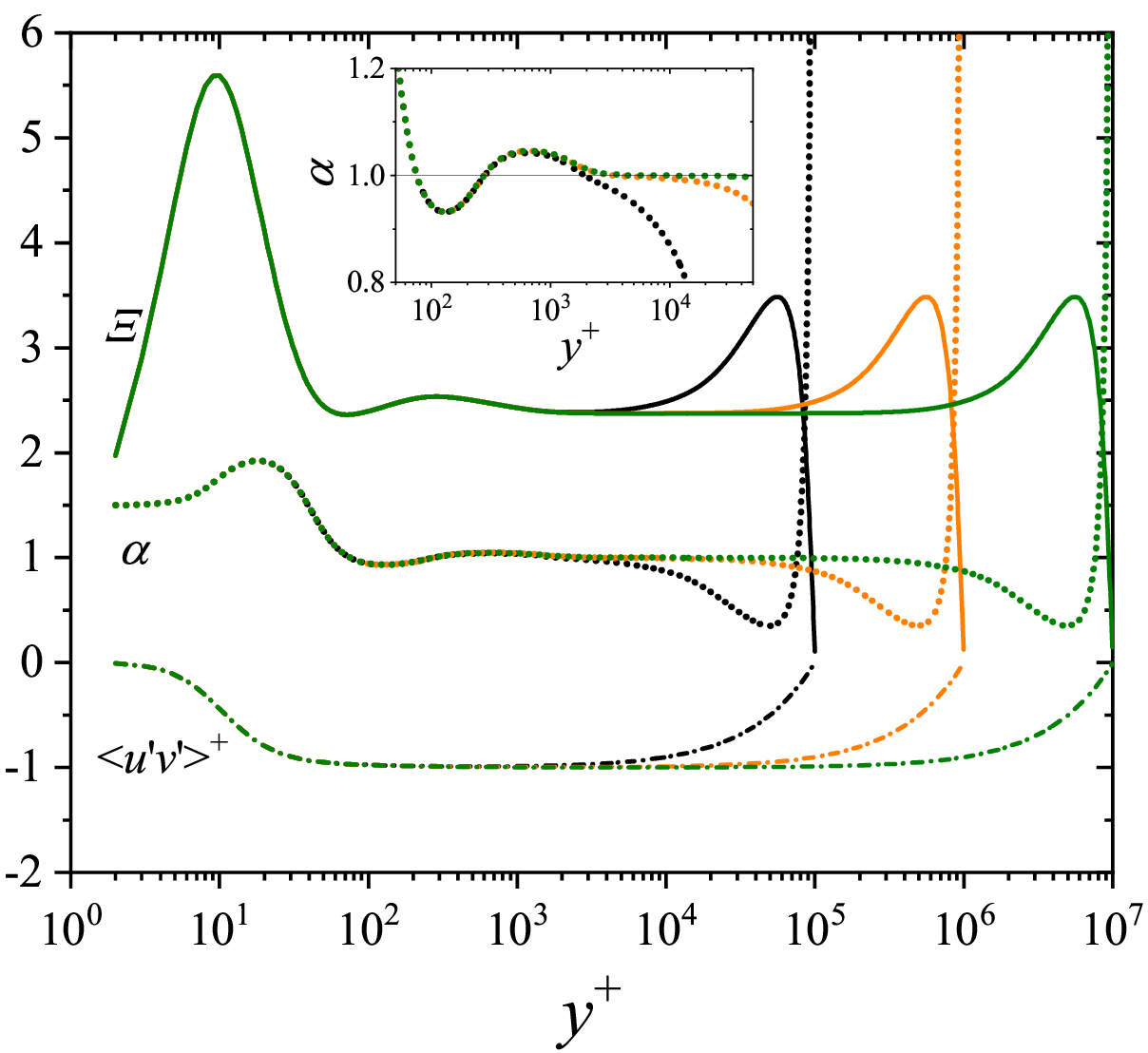}
    \\(a)\quad\quad\quad\quad\quad\quad\quad\quad\quad\quad\quad\quad\quad\quad\quad\quad\quad\quad\quad(b)\\ 
\caption{Profiles of the log-law indicator function $\mathit{\Xi}$, local scaling exponent $\alpha$ of the mixing length, and Reynolds shear stress $<u'v'>^+$ at different Reynolds numbers predicted by the current model for (a) ZPG TBLs, and (b) pipe flows. The inset in (b) zooms in on $\alpha$ in the mesolayer.}
 \label{fig:asymptotic}
\end{figure}

Figure \ref{fig:asymptotic} presents the evolution of the log-law indicator function $\mathit{\Xi}$, the local scaling exponent $\alpha$ of the mixing length, and the Reynolds shear stress $\langle u'v'\rangle^{+}$ for ZPG TBLs and pipe flows as the Reynolds number increases from $10^{5}$ to $10^{7}$. In terms of $\mathit{\Xi}$, the Reynolds-number dependence of the profile shape manifests itself mainly in a continuous expansion of the log-law region in inner scaling as the Reynolds number increases, while inner- and outer-layer invariance is preserved. This conforms to Millikan's physical picture, which
the present multilayer mixing-length model realizes. The main difference between the ZPG TBLs and the pipe flows lies in the mesolayer: in the boundary-layer mixing length, only the sublinear layer exists, whereas in the pipe-flow mixing length, both the sublinear and the superlinear layers are present (inset of Fig. \ref{fig:asymptotic}(b)). While the sublinear layer produces the near-wall dip of $\mathit{\Xi}$, the superlinear layer produces the inner-layer second peak of $\mathit{\Xi}$ and the subsequent decrease in $\mathit{\Xi}$. This decrease leads to an overlying log-law region with a larger K\'{a}rm\'{a}n constant in pipe and channel flows than in TBLs.

In the limit of infinite Reynolds number, the viscous sublayer, buffer layer, and mesolayer all become negligibly thin, because their thicknesses remain finite in wall units. In contrast, the log-law region extends up to about $0.1\delta$. Since the log-law profile becomes increasingly flat in this limit, the flow resembles a plug flow. This picture has been discussed extensively by Cantwell \cite{Cantwell2019} and others, and the present model is consistent with it.

Table \ref{tab:output} lists key flow parameters at extreme Reynolds numbers. In particular, the mean-velocity log law predicted by the present model is $u^{+}=(1/0.421)\ln y^{+}+5.71$ for pipe flow and $u^{+}=(1/0.384)\ln y^{+}+4.25$ for ZPG TBLs. It should be emphasized that the K\'{a}rm\'{a}n ``constant'', the key quantity of the log law, is not an output of the present model: for pipe flows it is from McKeon et al.'s estimate of their experimental data ($\kappa = 0.421$) \cite{McKeon2004}, and for ZPG TBLs it is from a classical value ($\kappa = 0.384$) \cite{Nagib2008}. In this sense, neither value constitutes a model prediction. The additive intercept $B$ is predicted, and $B=5.71$ is quite close to 5.6 estimated by McKeon et al. for pipe flows \cite{McKeon2004}, and $B=4.25$ is quite close to 4.17 estimated by Nagib and Chauhan \cite{Nagib2008} and 4.22 by Monkewitz \cite{Monkewitz2017} for ZPG TBLs. Accurate prediction of $B$ indicates that the current model correctly produces the mean velocity in the mesolayer and the layers beneath it.  

\begin{table}
\caption{\label{tab:output} Mean-flow properties in canonical wall turbulence at extreme Reynolds numbers.}
\begin{ruledtabular}
\begin{tabular}{llll>{\raggedright\arraybackslash}p{8cm}}
     Parameter & Pipe  & Channel & ZPG TBL & Physical meaning\\[3pt]
\hline
     $y_{\rm V}^+$ & 286 & 286 & - & Thickness with maximum $\mathit{\Xi}$ in the mesolayer \\
     $\kappa_{\rm V}$ & 0.395 & 0.395 & - & $\kappa$ corresponding to $\mathit{\Xi}_{\rm V}$ \\
     $\kappa$\footnotemark[1] & 0.421 & 0.421 & 0.384  & $\kappa$ in the velocity log law \\
     $B$ & 5.71 & 5.71 & 4.25  & The log-law intercept \\
     $\eta$ & 0.108 & 0.132 & 0.083 & Mixing-length parameter in the bulk region \\
\end{tabular}
\end{ruledtabular}
\footnotetext[1]{$\kappa$ of pipe flow comes from McKeon et al.'s estimate with their PSP datasets \cite{McKeon2004}, and $\kappa$ of ZPG TBL comes from the estimate by Nagib and Chauhan \cite{Nagib2008}. Channel flows are temporarily assumed to have the same overlap behavior as pipe flows.}
\end{table}

Evaluating the integrated mean-velocity profile at $y^{+}=\mathrm{Re}_\tau$ gives the centerline velocity of pipe flow
\begin{equation}
u_{\rm CL}^{+} \;=\; \frac{1}{\kappa}\ln\mathrm{Re}_\tau + B + \Delta u_{\mathrm{wake}}^{+} + \Delta u_{\mathrm{core}}^{+}
\;=\; \frac{1}{0.421}\ln\mathrm{Re}_\tau + 6.80 ,
\label{eq:ucl_predicted}
\end{equation}
where the wake contribution from the log-layer--bulk matching is $\Delta u_{\mathrm{wake}}^{+}=1.56$, and the core-layer flattening near the centerline is  $\Delta u_{\mathrm{core}}^{+}=-0.47$. Eq. (\ref{eq:ucl_predicted}) is rather close to the relationship proposed by Monkewitz \cite{Monkewitz2017}: $u_{\rm CL}^{+}=\frac{1}{0.42}\ln\mathrm{Re}_\tau + 6.84$.

Area-averaging the predicted mean-velocity profile gives the bulk velocity in pipe flows: $U_D^{+}=({1}/{0.421})\ln\mathrm{Re}_\tau + 2.63$. The Darcy friction factor $\lambda$ then follows as
\begin{equation}
\lambda \;=\; \frac{8}{U_D^{+2}}\;=\; \frac{8}{\left[\frac{1}{0.421}\ln\mathrm{Re}_\tau + 2.63\right]^{2}}
\;\sim\; \frac{1.418}{\ln^{2}\mathrm{Re}_\tau}\;\longrightarrow\; 0.
\label{eq:lambda_predicted}
\end{equation}
Using $\mathrm{Re}_D = 2\mathrm{Re}_\tau U_D^{+}$, Eq. (\ref{eq:lambda_predicted}) takes the classical Prandtl--K\'arm\'an implicit form
\begin{equation}
\frac{1}{\sqrt{\lambda}} \;=\; \frac{\ln 10}{2\sqrt{2}\,\kappa}\log_{10}\!\left(\mathrm{Re}_D\sqrt{\lambda}\right) - 0.53
\;=\; 1.934\log_{10}\!\left(\mathrm{Re}_D\sqrt{\lambda}\right) - 0.53 .
\label{eq:lambda_implicit}
\end{equation}
which is quite close to McKeon et al.'s relationship \cite{McKeon2005} of $\frac{1}{\sqrt{\lambda}}=1.93\log_{10}\!\left(\mathrm{Re}_D\sqrt{\lambda}\right) - 0.537$.

\section{\label{sec:Disc}Discussion}
The central outcome of this work is not an independent determination of the K\'arm\'an constant, but a mixing-length interpretation of the multilayer structure underlying the approach to an asymptotic log law. The proposed formulation combines a first-order $\sqrt{\tau^+}$-weighting, two anomalous mesolayer scalings, and crossover functions connecting the inner, overlap, bulk, and core regions. It captures the dip and recovery of the log-law indicator function, particularly the second near-wall peak in internal flows, without recalibrating the asymptotic coefficients at each Reynolds number. The achievements and limitations of this work are discussed below.

\subsection{Mesolayer structure and the undulation of $\mathit{\Xi}$}
The principal finding is the proposal of a sublinear layer and an overlying superlinear layer within the mesolayer through the mixing-length scaling. The sublinear layer underlies the near-wall dip of the log-law indicator function $\mathit{\Xi}$, and the superlinear layer provides a mixing-length interpretation of the near-wall second peak and the subsequent decrease of $\mathit{\Xi}$ in DNS of channel flows. Above these transitional layers, the mixing length approaches a stress-weighted linear scaling, corresponding to the velocity log law. This picture is qualitatively consistent with Monkewitz's distinction between an interior ``universal'' logarithmic region and an exterior genuine logarithmic region \cite{Monkewitz2017,Monkewitz2021}, and provides a possible mixing-length interpretation of that observation. 

The model provides a possible quantitative account of why an extensive log layer is not expected in most existing datasets. With the adopted parameters, a separated log layer begins to emerge only at friction Reynolds numbers of order $10^4$, and approaches a decade in wall-unit width only above roughly $10^5$, consistent with recent studies \cite{Monkewitz2021,Nagib2026,Yamamoto2026}. These are model-based order-of-magnitude estimates rather than sharp universal thresholds, because the layer transitions are smooth.

The formulation further reinterprets the relatively large SED coefficient $\kappa_{\mathrm{sed}}=0.45$ \cite{she2017quantifying}. Here, $\kappa_{\mathrm{sed}}$ characterizes the near-wall mixing-length asymptote, whereas the velocity-log-law constant (i.e., $\kappa$) is obtained only after including the cumulative effects of the mesolayer transitions. This argument helps reconcile the meanings of the coefficients within the present framework, but does not independently validate either numerical value.

The sublinear layer can naturally be associated with the conventional mesolayer and its residual viscous effects \cite{LongChen1981,Afzal1982,Afzal1984,SreenivasanSahay1997,Wosnik2000,Wei2005}, although the mean-flow closure alone cannot establish viscosity as its unique cause. The origin of the superlinear layer is more speculative. Its possible connection with flow confinement, outer-layer organization, or large-scale turbulent motions could lead to different mesolayer structures in internal and external flows. If confirmed, this might provide a mechanism for flow-dependent asymptotic logarithmic slopes. The present results do not, however, demonstrate non-universality because $\kappa$ is a model input. Joint studies of the mixing-length structure, dynamics of coherent structures \cite{Jimenez2013,Marusic2019}, balance mechanisms of transport equations \cite{Wei2005}, and mesolayer scaling of velocity fluctuations \cite{Hultmark2012,Vallikivi2015,chen2018quantifying}, particularly the streamwise turbulence intensity, offer a promising test of this interpretation.

\subsection{Scope and implications of the modeling assumptions}
Recall the three modeling assumptions proposed in Section \ref{subsec:modelassumptions}. First, the formulation adopts Millikan's asymptotic overlap framework \cite{Millikan1938}. Therefore, both the existence of the terminal log law and the numerical value of $\kappa$ are inputs, not independent predictions. The model instead predicts the multilayer organization of the mixing length and the finite-Reynolds-number evolution of the velocity profile. Conditional on these inputs, it also yields intercepts and integrated mean-flow quantities. As a result of this assumption, the first-order $\sqrt{\tau^+}$-scaling in the mixing length preserves the log law and inner invariance for the mean velocity. Therefore, this assumption can be directly validated by measuring $y_{\rm V}^+$ using DNS or high-fidelity hot-wire/LDV experiments.

Second, we assume the asymptotic multilayer structure is independent of Reynolds number. In Table \ref{tab:modelparameter}, adjusting $y_{\log-}^+$ for $Re_\tau<15000$ preserves the layer order and should not be interpreted as a physical Reynolds-number dependence. Finite-Reynolds-number profile changes are consequently attributed to insufficient inner--outer scale separation rather than varying asymptotic coefficients. The validation shows that, with the constant model parameters, the current model reproduces the mean-flow variations at finite Reynolds numbers. This picture shows why a single logarithm-plus-linear correction, although useful over restricted ranges, cannot describe the full non-monotonic undulation in internal flows on its own.

Third, the crossover functions are mathematical devices for connecting asymptotic scalings, not uniquely determined physical laws. Different admissible functions may produce different quantitative details within the transitions. The PVM model, for example, prescribes the mean-shear form and adopts a universal $\kappa=0.40$, while also capturing important undulations of $\mathit{\Xi}$ \cite{Heinz2018,Heinz2019}. The present model instead describes these transitions through the mixing length and permits flow-dependent asymptotic values of $\kappa$. Similar velocity predictions therefore need not imply identical physical interpretations. In this work, identifying fine mesolayer structures is a major outcome of the present approach. Because integration smooths local discrepancies, $\mathit{\Xi}$ and $\alpha$, particularly at high Reynolds numbers, provide more stringent tests than agreement with $u^+$ alone. 

\subsection{Validation, limitations, and open questions}
The evidentiary weight of the comparisons differs among flow configurations. For pipe flow, the DNS and PSP datasets contribute to parameter calibration and primarily demonstrate self-consistency. The independent HiReff comparisons do not extend beyond the Reynolds-number range already covered by the PSP data. For ZPG TBLs, only the crossover thickness is calibrated using TBL-2k, while the remaining datasets provide out-of-sample tests at substantially higher
Reynolds numbers. However, a conventional value of $0.384$ is used as an input for $\kappa$, and experimental scatter still prevents an unambiguous assessment of a possible superlinear layer. For channel flow, the superlinear-layer parameters are temporarily transferred from pipe flow, and high-Reynolds-number experiments are unavailable. The extreme-Reynolds-number results should therefore be regarded as conditional extrapolations rather than direct experimental confirmations.

Additional uncertainty arises because the mixing length at high Reynolds numbers is inferred through the adopted closure rather than measured independently. Stronger tests require joint measurements of the mean velocity and Reynolds shear stress, together with reliable evaluations of $\mathit{\Xi}$ and $\alpha$. 

With these limitations, three key questions remain unresolved. First, do ZPG TBLs possess only a sublinear anomalous mesolayer, or does a weak superlinear layer remain unresolved by current experiments? Second, do channel and pipe flows share the same asymptotic log law? In the present model, their equal value of $\kappa$ follows from transferred superlinear-layer parameters and constitutes an assumption, not an independent prediction. Third, what asymptotic value of $\kappa$ should be assigned to pipe flow? The adopted value of $0.421$ yields self-consistent predictions, but independent experiments with explicit uncertainty analysis are required to settle its value.

The central contribution is therefore a falsifiable structural picture: anomalous mesolayer scalings affect the overlap mean-velocity profile, while increasing inner--outer scale separation allows the asymptotic log layer to emerge gradually.

\section{\label{sec:Concl}Conclusion}
This study has revisited Prandtl's mixing-length hypothesis within Millikan's asymptotic overlap framework and developed a full-profile, multilayer-scaling formulation for canonical wall-bounded turbulence, refining the SED and Cantwell models. By incorporating a first-order stress weighting, two anomalous mesolayer scalings, and crossover functions between successive scaling regimes, the model describes the mean-velocity profiles and log-law indicator functions of channel flows, pipe flows, and ZPG TBLs using a set of asymptotic parameters. In particular, it reproduces the non-monotonic undulation of the log-law indicator function in internal flows, which baseline mixing-length models miss and which a single logarithm-plus-linear correction cannot represent.

A central physical result is a mesolayer interpretation of the approach to the logarithmic law. The sublinear layer is associated with the near-wall dip of the log-law indicator function, while the superlinear layer provides a mixing-length interpretation of its second near-wall peak and subsequent decrease in internal flows. Beyond these transitional layers, the mixing length approaches a stress-weighted linear scaling, and a distinct logarithmic region emerges progressively as inner–outer scale separation increases. This picture offers a possible mixing-length interpretation of previously identified interior and exterior genuine logarithmic regions, and distinguishes the baseline coefficient $\kappa_{\rm sed}$ in the SED theory from the K\'{a}rm\'{a}n constant $\kappa$ of the asymptotic velocity log law.

The present work does not independently determine $\kappa$ or establish its universality. Its main contribution is a falsifiable structural description of how anomalous mesolayer scalings affect the overlap mean-flow behavior while the asymptotic log layer develops with increasing scale separation. The predicted extreme-Reynolds-number behavior and the proposed differences between internal and external flows remain to be tested by independent high-Reynolds-number measurements.

\appendix
\section{\label{Append:gamma}Sublinear-layer anomalous scaling exponent $\gamma$}
In the sublinear layer, the mixing length is reduced to
\begin{equation}
\ell_{m}^+=\frac{\kappa_{\rm sed}}{y_b^+}{y^+}^2\left[1+\left(\frac{y^+}{y_b^+}\right)^4\right]^{-(1+\gamma)/4}.
  \label{eq:ellm_meso}
\end{equation}
Since $\tau^+\approx1$, the mean shear in Eq. (\ref{eq:dudy_model}) is approximated by
\begin{equation}
  \frac{{\rm d} u^+}{{\rm d} y^+}=\frac{1}{\ell_{m}^+}\left(1-\frac{1}{2\ell_{m}^+}\right).
  \label{eq:dudy_meso}
\end{equation}
Consequently, the log-law indicator function $\mathit{\Xi}$ can be computed based on Eqs. (\ref{eq:ellm_meso}) and (\ref{eq:dudy_meso}) for the sublinear layer. The anomalous scaling exponent $\gamma$ can be computed through the following equation
\begin{equation}
  \frac{{\rm d} \mathit{\Xi}}{{\rm d} y^+}|_{y_{\rm II}^+}=0,
  \label{eq:dudy_gamma}
\end{equation}
where $y_{\rm II}^+$ is the thickness at which $\mathit{\Xi}$ has a minimum value in the sublinear layer. Table \ref{tab:gamma} shows how $\gamma$ varies, computed from Eq. (\ref{eq:dudy_gamma}) as $y_{\rm II}^+$ takes different values. Here, we take $\gamma\approx0.09$ by incorporating the DNS data. 

\begin{table}
\caption{\label{tab:gamma} Relation between $\gamma$ and $y_{\rm II}^+$ from Eq. (\ref{eq:dudy_gamma}).}
\begin{ruledtabular}
\begin{tabular}{lcccccccc}
     $y_{\rm II}^+$  & 68 & 69 & 70 & 71 & 72 & 73 & 74 & 75   \\
     $\gamma$     & 0.111 & 0.104 & 0.0977 & 0.0917 & 0.0861 & 0.0809 & 0.0760 & 0.0715   \\
\end{tabular}
\end{ruledtabular}
\end{table}

\section{\label{Append:ym}Sublinear-layer thickness $y_m^+$, superlinear-layer anomalous scaling exponent $\zeta$, and log-layer lower boundary $y_{\rm log-}^+$}
The sublinear-layer thickness $y_m^+$ is located between $y_{\rm II}^+$ and $y_{\rm V}^+$. Since $y_m^+$ is relatively small, inner-layer invariance requires that $y_m^+$ is independent of both flow type and Reynolds number. Meanwhile, $\zeta$, as a scaling exponent, characterizes a particular mesolayer turbulent effect that may be induced by flow geometry, and thus should be considered independent of Reynolds number but may depend on flow type (internal versus external flows). Consequently, the variations of $\mathit{\Xi}$ and $\alpha$ with finite Reynolds numbers in the superlinear layer, as shown in Fig. \ref{fig:diag_multilayer}, should be attributed to inadequate scale separation between inner and outer flows at finite Reynolds numbers, rather than a varying $\zeta$. 

Here, we estimate $y_m^+$ and $\zeta$ based on the above arguments. Substituting Eq. (\ref{eq:y_V}) into Eq. (\ref{eq:Xi_yV}) and neglecting the term $1/(2\kappa y^+)$ lead to the following equation
\begin{equation}
\mathit{\Xi}_{\rm V}=\frac{1-\frac{\gamma}{4}{\rm ln}\left(1+\zeta/\gamma\right)-\frac{\zeta}{4}{\rm ln}\left(1+\gamma/\zeta\right)}{\kappa_{\rm sed}\left({y_b^+}/{y_m^+}\right)^\gamma},
  \label{eq:Xi_yV_append}
\end{equation}
where $\mathit{\Xi}_{\rm V}=\mathit{\Xi}|_{y_{\rm V}^+}$. Since $\frac{\gamma}{4}{\rm ln}\left(1+\zeta/\gamma\right)+\frac{\zeta}{4}{\rm ln}\left(1+\gamma/\zeta\right)$ increases only slightly from 0 to 0.031 as $\zeta$ increases from 0 to 0.09, Eq. (\ref{eq:Xi_yV_append}) predicts that $\mathit{\Xi}_{\rm V}$ changes only slightly among pipes, channels, and ZPG TBLs. This prediction is consistent with the observations that the K\'{a}rm\'{a}n constant in the near-wall log-law region in channels and pipes is close to that in ZPG TBLs \cite{Monkewitz2017}. We adopt the reference value $\kappa=0.384$ for ZPG TBLs \cite{Nagib2008}. Therefore, for ZPG TBLs where $\zeta=0$, Eq. (\ref{eq:Xi_yV_append}) reverts to
\begin{equation}
\kappa_{\rm sed}\left(\frac{y_b^+}{y_m^+}\right)^\gamma=0.384,
  \label{eq:yV_append}
\end{equation}
which predicts that $y_m^+\approx239$.  

As we argue, $\zeta$ may depend on flow type. Eq. (\ref{eq:y_V}) establishes the relationship between $\zeta$ and $y_{\rm V}^+$. Nevertheless, it is inappropriate to compute $\zeta$ from Eq. (\ref{eq:y_V}) because the high-Reynolds-number asymptote of $y_{\rm V}^+$ is unknown ($y_{\rm V}^+$ is too close to the wall to be measured at high Reynolds numbers with normal techniques) and the exponent 4 makes the prediction quite sensitive to $y_{\rm V}^+$. 

Here, we can establish a constraint relationship between $\zeta$ and $y_{\rm log-}^+$ based on $\kappa$ estimated from high-Reynolds-number experimental data. Within the log-law region ($y_{\rm log-}^+<y^+<y_{\rm log+}^+$), Eq. (\ref{eq:ellm_log_kappa}) becomes
\begin{equation}
\kappa=0.384\left(\frac{y_{\rm log-}^+}{y_m^+}\right)^\zeta.
  \label{eq:ylog-append}
\end{equation} 
To apply Eq. (\ref{eq:ylog-append}), an accurate estimate of $\kappa$ at extreme Reynolds numbers is necessary. Here, recognizing the potential debate regarding the exact value of $\kappa$ \cite{Smits2022}, we apply McKeon et al.'s estimate of $\kappa=0.421$ for pipe flows, and use their datasets to examine the current framework.

\begin{figure}
    \centering
    \includegraphics[width=0.35\linewidth]{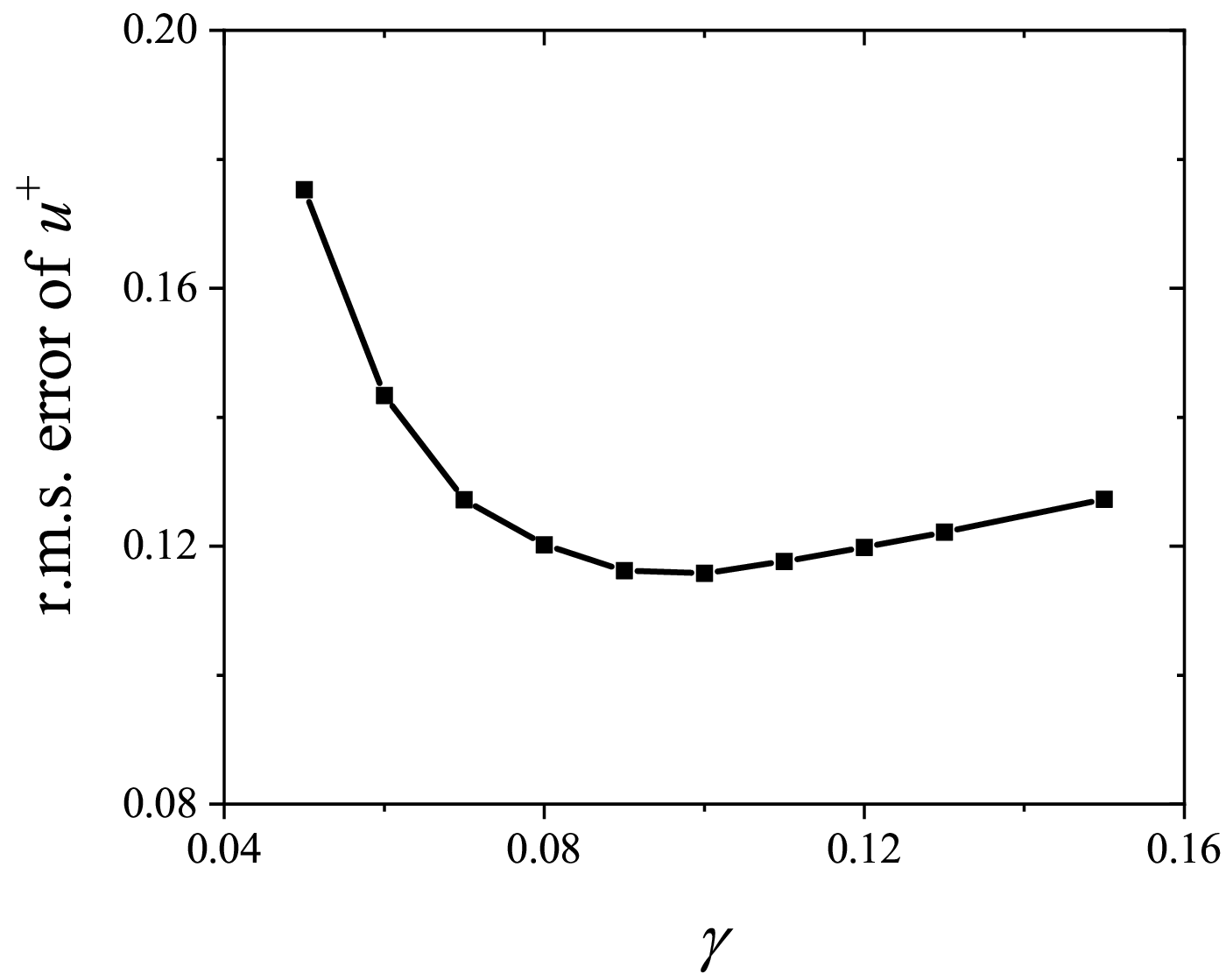}
    \includegraphics[width=0.35\linewidth]{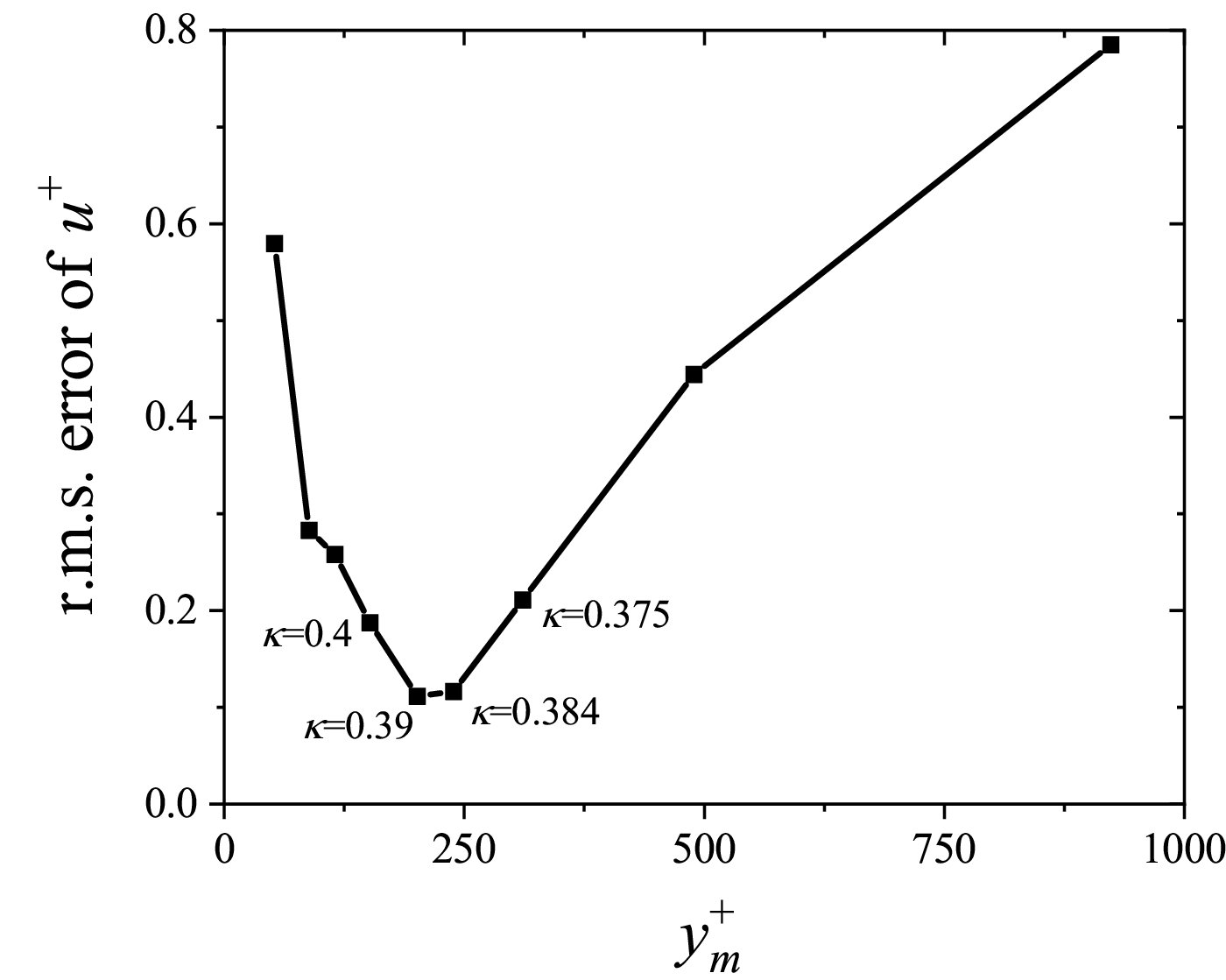}
    \\(a)\quad\quad\quad\quad\quad\quad\quad\quad\quad\quad\quad\quad\quad\quad\quad\quad\quad\quad\quad(b)\\
    \includegraphics[width=0.35\linewidth]{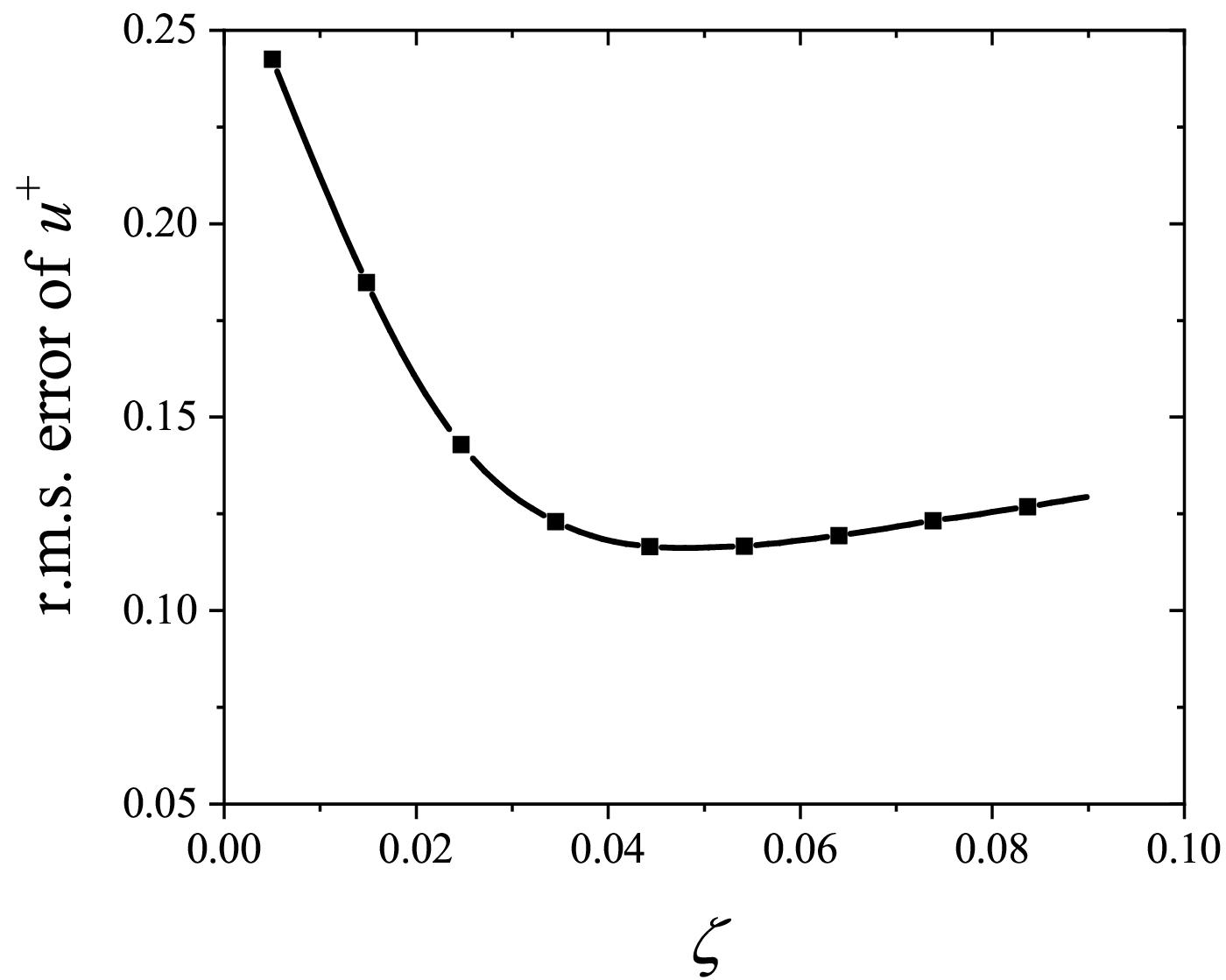}
    \includegraphics[width=0.35\linewidth]{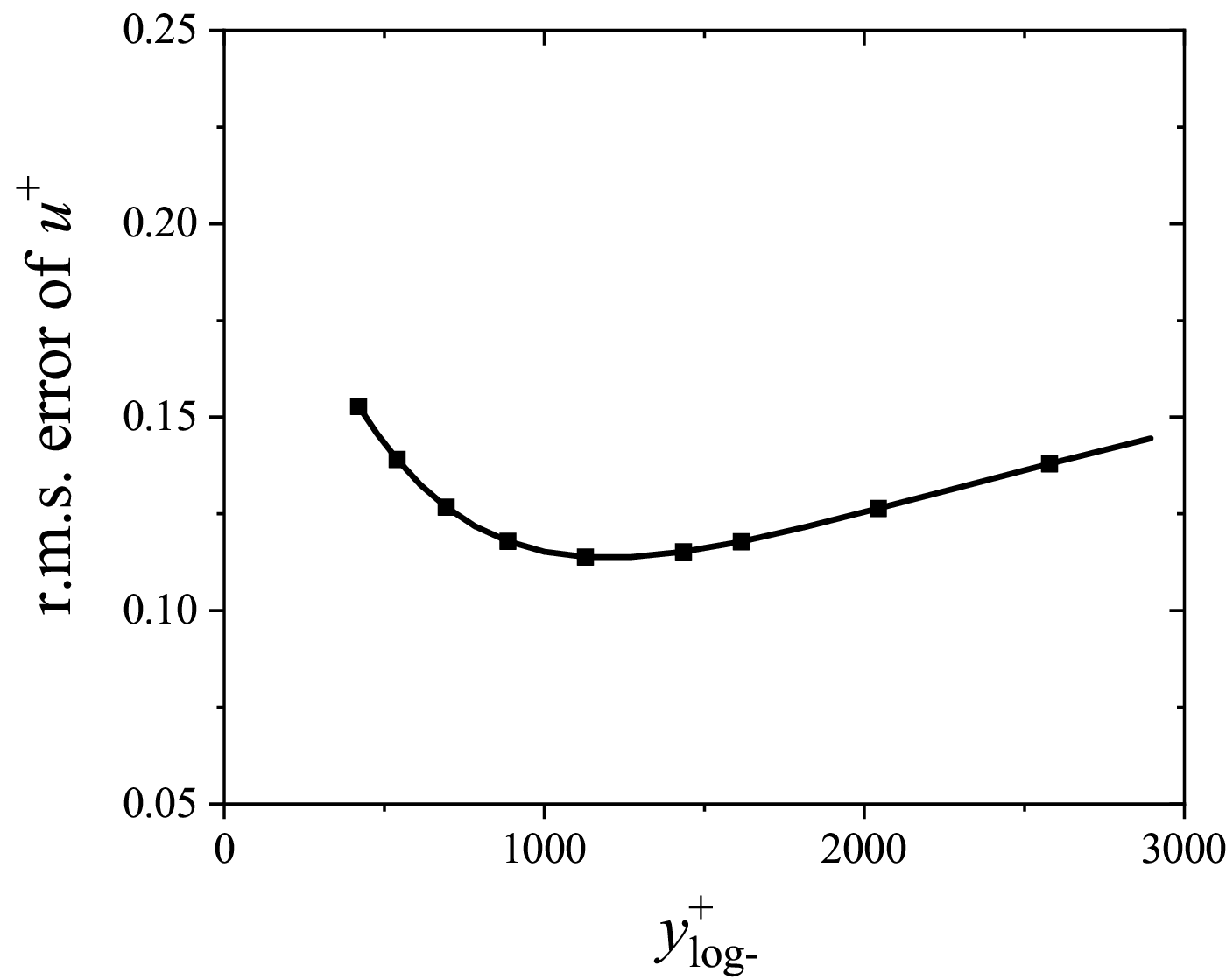}
    \\(c)\quad\quad\quad\quad\quad\quad\quad\quad\quad\quad\quad\quad\quad\quad\quad\quad\quad\quad\quad(d)\\
    \includegraphics[width=0.35\linewidth]{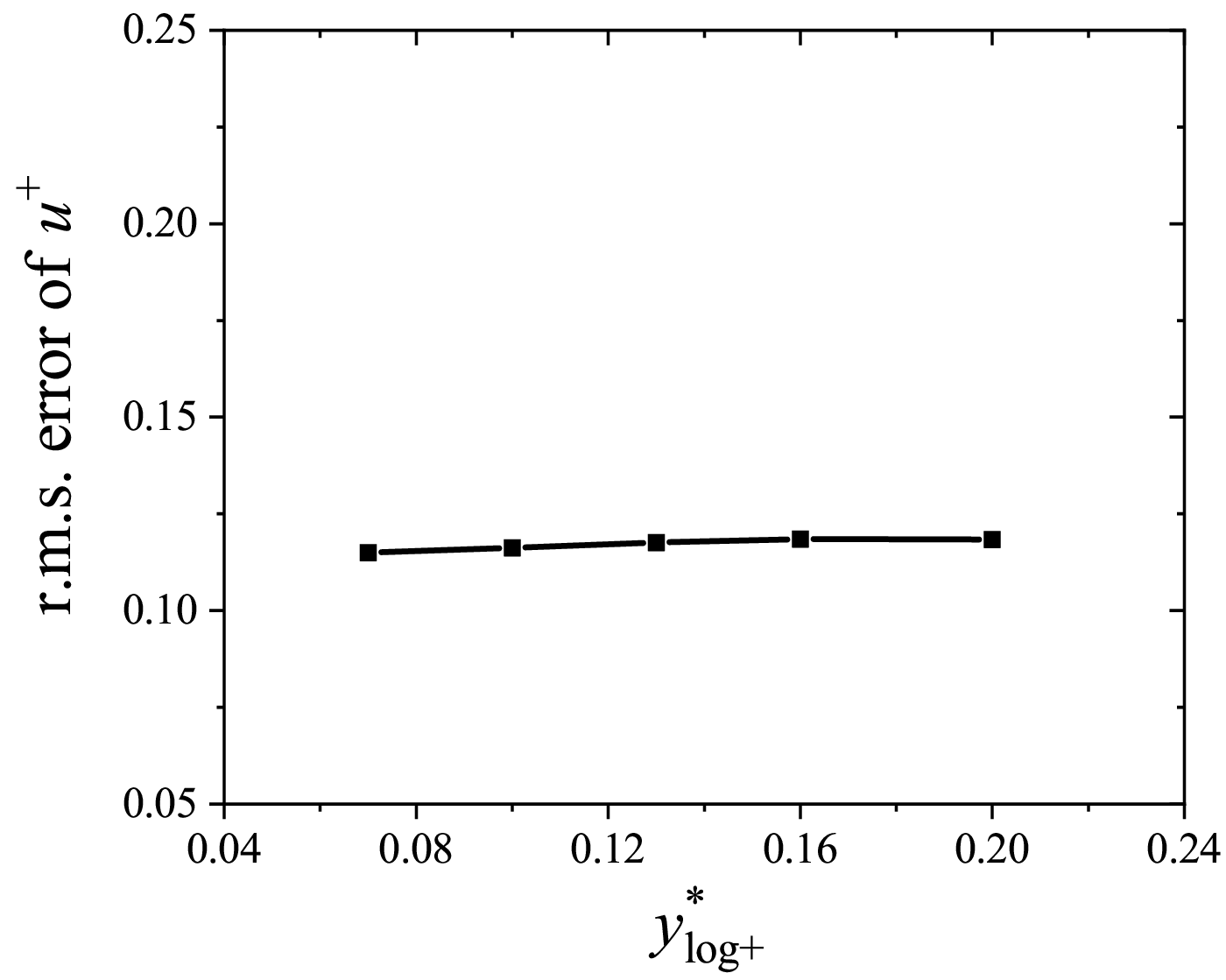}
    \includegraphics[width=0.35\linewidth]{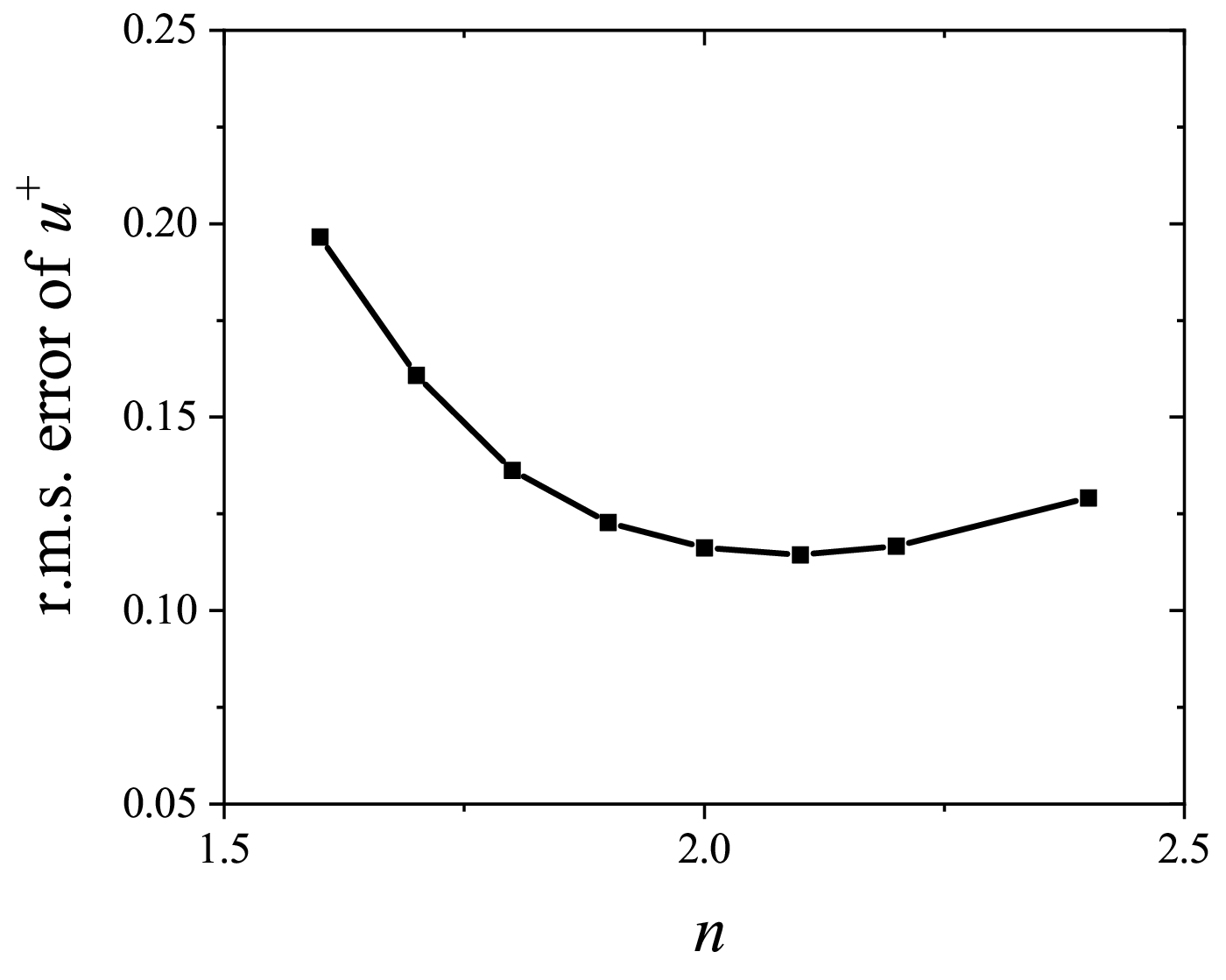}
    \\(e)\quad\quad\quad\quad\quad\quad\quad\quad\quad\quad\quad\quad\quad\quad\quad\quad\quad\quad\quad(f)\\
    \includegraphics[width=0.35\linewidth]{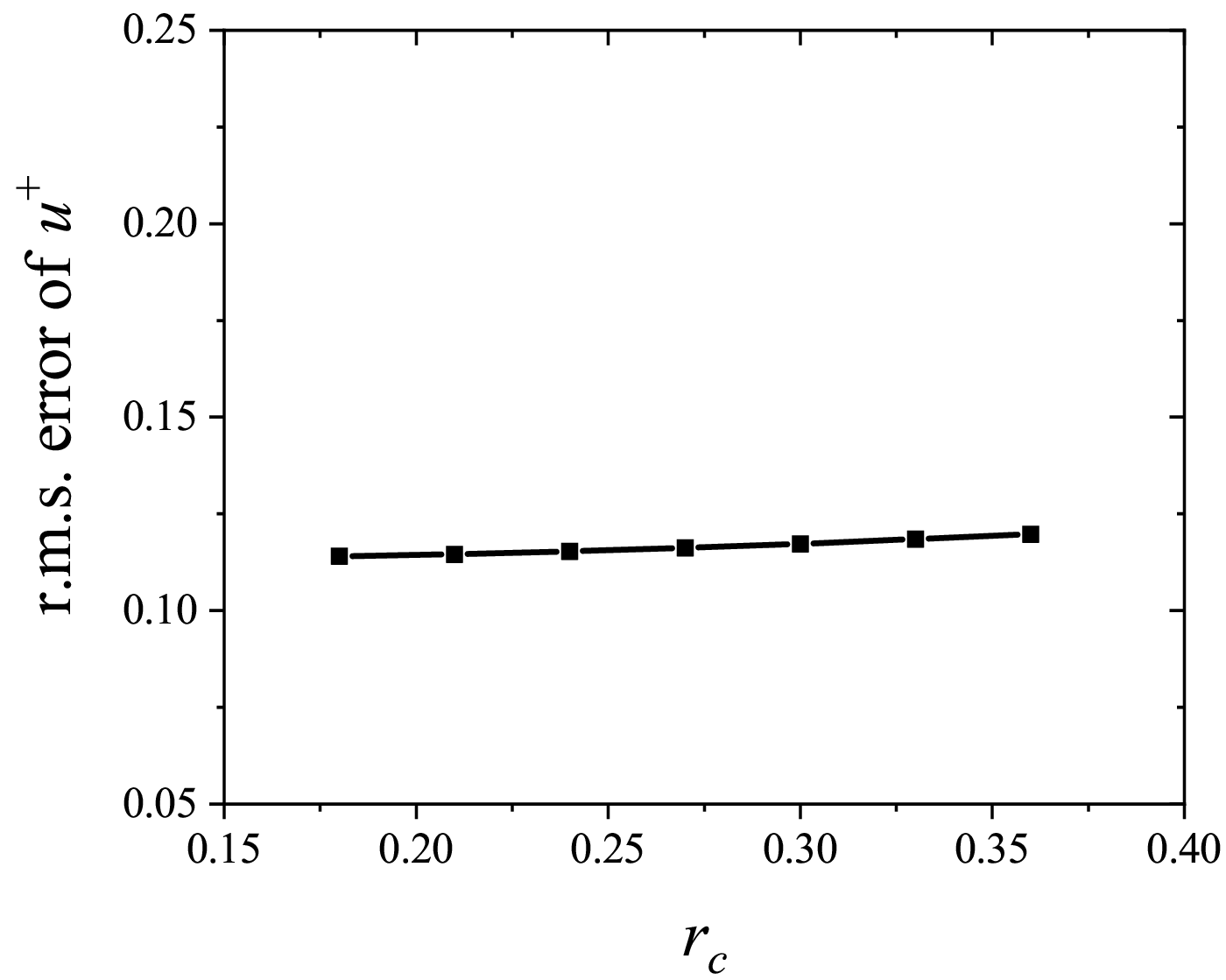}
    \includegraphics[width=0.35\linewidth]{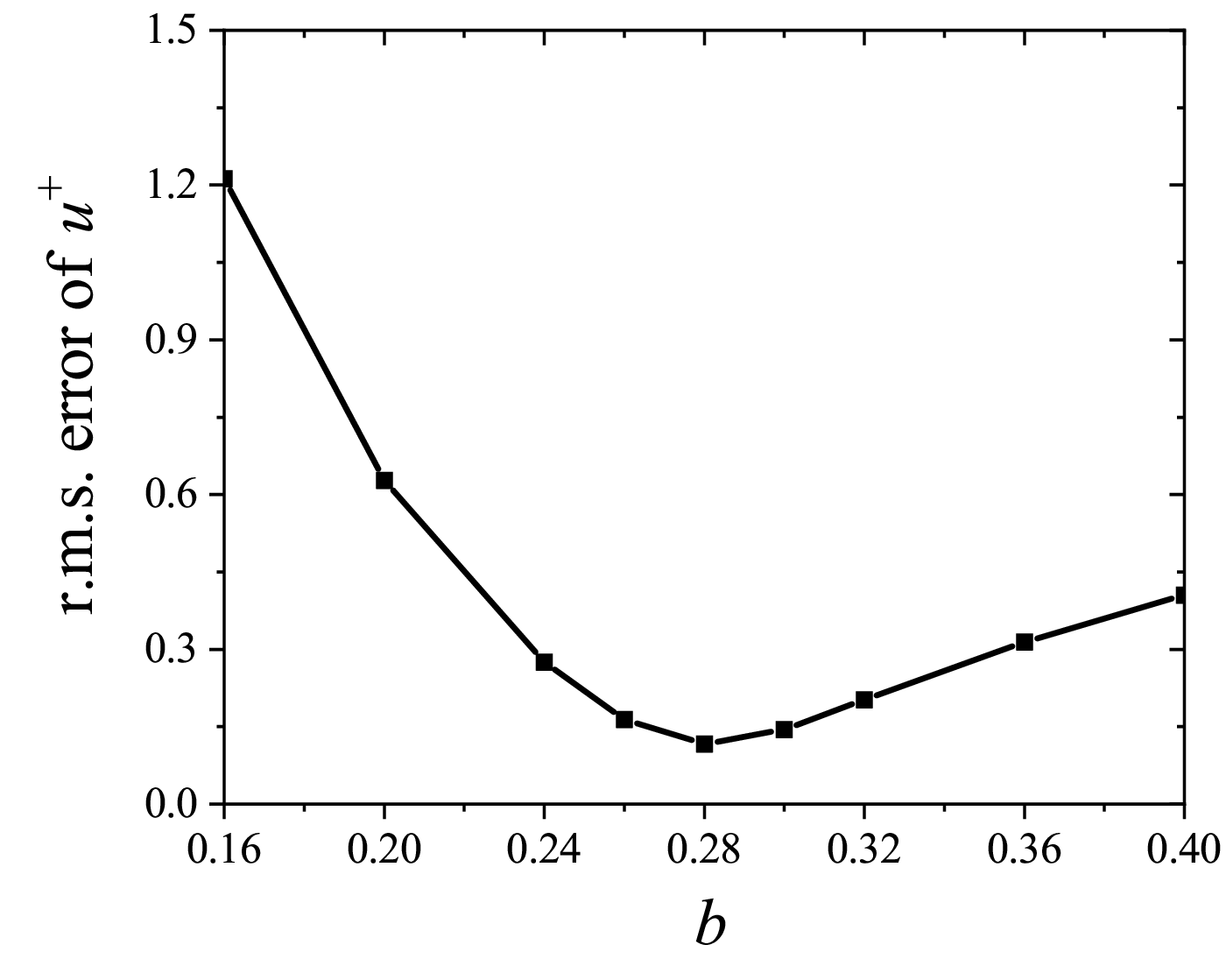}
    \\(g)\quad\quad\quad\quad\quad\quad\quad\quad\quad\quad\quad\quad\quad\quad\quad\quad\quad\quad\quad(h)\\
 \caption{Root-mean-square error in $u^+$ predicted by the current model against the pipe-flow DNS and PSP cases in Table \ref{tab:cases}, as a function of (a) $\gamma$, (b) $y_m^+$, (c) $\zeta$, (d) $y_{\rm log-}^+$, (e) $y_{\rm log+}^*$, (f) $n$, (g) $r_c$, and (h) $b$. In (b), $\kappa$ denotes the K\'{a}rm\'{a}n constant of ZPG TBLs.}
 \label{fig:para_error}
\end{figure}

A numerical test indicates that, whereas $\zeta$ and $y_{\rm log-}^+$ are constrained by Eq. (\ref{eq:ylog-append}), the specific values of $\zeta$ and $y_{\rm log-}^+$ are not highly sensitive to the PSP datasets. Here, after computing the r.m.s. error of $u^+$ in the DNS and PSP datasets in Table \ref{tab:cases} (the HiReff cases are used for independent assessment), we recommend $\zeta=0.05\pm0.01$ (Fig. \ref{fig:para_error}(c)), which yields an onset thickness of the log-law region at $y_{\rm log-}^+=1500$, within the uncertainty range from 1100 to 2400. This estimate is consistent with Refs. \cite{Monkewitz2021,Nagib2026,Yamamoto2026}.

High-Reynolds-number experimental data for channel flows are difficult to obtain. Here, we temporarily assume that $\zeta$ and $y_{\rm log-}^+$ take the same values as those in pipe flows.

\section{\label{Append:n}Crossover steepness $n$ and crossover thickness $b$ between the log layer and the bulk region}
The present work uses Cantwell's matching function, $F(y^{*})=\left[1+\left({y^{*}}/{b}\right)^{n}\right]^{-1/n}$, to connect the mixing length expressions in the log layer and the bulk region. For $y^{*}\ll b$, the expansion of $F$ reads
\begin{equation}
F(y^{*})=1-\frac{1}{n}\Bigl(\frac{y^{*}}{b}\Bigr)^{n}+O\!\left(y^{*2n}\right).
\label{eq:F}
\end{equation}
Within the present model for pipe and channel flows, the log-layer structure of the mixing length is $l_m^{*}=\kappa y^{*}\left(1-y^*/2\right)F(y^{*})$, and the mean shear satisfies
\begin{equation}
\frac{\mathrm{d}u^{+}}{\mathrm{d}y^{*}}=\frac{\sqrt{1-y^*}}{l_m^{*}}=\frac{1-\frac{1}{2}y^*-\frac{1}{8}{y^*}^2+O({y^*}^3)}{\kappa y^{*}\left(1-y^*/2\right)F}.
\label{eq:S_append}
\end{equation}
Consequently,
\begin{equation}
\mathit{\Xi}=y^{*}\frac{\mathrm{d}u^{+}}{\mathrm{d}y^{*}}=\frac{1}{\kappa}\Bigl[1-\frac{1}{8}{y^*}^2+\frac{1}{n}\Bigl(\frac{y^{*}}{b}\Bigr)^{n}+\cdots\Bigr].
\label{eq:Xi_append}
\end{equation}
Comparing with Eq. (\ref{eq:Xi_Coles}), we derive $n=2$ for pipe and channel flows, and
\begin{equation}
{\pi^2\Pi}=\frac{1}{2b^2}-\frac{1}{8}.
\label{eq:bPi_append}
\end{equation}
Hence $n$ is not a free fitting parameter but is determined by the scaling of the Reynolds shear stress. Asymptotically, $n$ is the \emph{contact order} at which the mean-velocity defect and the indicator function $\mathit{\Xi}$ depart from the log law. A smaller $n$ lets the outer (wake-type) correction set in earlier and more gradually, whereas a larger $n$ preserves the logarithmic behavior to higher order before a sharper transition to the bulk plateau. 

For ZPG TBLs, the total shear stress obeys the defect law $\tau^+=1-y^{*3/2}$, so that 
\begin{equation}
\frac{\mathrm{d}u^{+}}{\mathrm{d}y^{*}}=\frac{\sqrt{1-{y^*}^{3/2}}}{l_m^{*}}=\frac{1-\tfrac{1}{2}y^{*3/2}-\tfrac{1}{8}y^{*3}+O\!\left(y^{*9/2}\right)}{\kappa y^{*}\left(1-{y^*}^{3/2}/2\right)F},
\label{eq:S_append_TBL}
\end{equation}
and
\begin{equation}
\mathit{\Xi}=y^{*}\frac{\mathrm{d}u^{+}}{\mathrm{d}y^{*}}=\frac{1}{\kappa}\Bigl[1-\frac{1}{8}{y^*}^3+\frac{1}{n}\Bigl(\frac{y^{*}}{b}\Bigr)^{n}+\cdots\Bigr].
\label{eq:Xi_append_TBL}
\end{equation}
Therefore, we find $n=3$, which indicates an intrinsically more extensive log-law region in ZPG TBLs than in pipe and channel flows. This $n$ value differs from that in Coles' law of the wake, suggesting that the Coles' wake function may be modified to capture ZPG TBLs.

Eq. (\ref{eq:bPi_append}) formally relates the crossover thickness $b$ between the log layer and the bulk region to Coles' wake parameter $\Pi$ in pipe and channel flows. However, this relation should not be regarded as a quantitative identity. For pipe flows, the reported value $\Pi\approx0.21$ \cite{Nagib2008} would imply $b\approx0.48$, which clearly is not supported by data. This discrepancy should not be interpreted as evidence that either local second-order correction is incorrect. The Cantwell matching function $F$ plays a role analogous to Coles' wake function, but in the mixing-length or mean-shear representation. It is related to the velocity wake through the mean momentum equation rather than being algebraically equivalent to Coles' velocity wake function. Since both functional forms are modeling ansatzes and distribute the wake contributions differently, their local quadratic coefficients cannot be compared directly without a common baseline decomposition and independent high-Reynolds-number asymptotic data. 

Here, we use empirical information on the outer peak of the log-law indicator function to estimate $b$. Around $y_{\rm III}^+$, the log-law indicator function of pipe flow becomes
\begin{equation}
\mathit{\Xi}= y^+\frac{\sqrt{1-y^*}}{\ell_m^+}=\frac{\sqrt{1-y^*}}{\kappa\left({1-\frac{1}{2}{y_{\rm log+}^*}}\right)\left[1+\left(\frac{y^*}{b}\right)^{n}\right]^{-1/n}\frac{1}{Z_{c}}\left[1+\left(\frac{r_{c}}{r}\right)^2\right]^{1/4}},
  \label{eq:b_pipe}
\end{equation}
where $\kappa=0.421$, $y_{\rm log+}^*=0.1$, $n=2$, $r_c=0.27$, and $Z_c=(1+r_c^2)^{1/4}$. At $y_{\rm III}^+$, $\mathit{\Xi}$ obeys the following equations
\begin{equation}
\frac{{\rm d} \mathit{\Xi}}{{\rm d} y^*}|_{y_{\rm III}^*}=0;\quad\quad  \mathit{\Xi}|_{y_{\rm III}^*}=\mathit{\Xi}_{\rm III}.
\label{eq:Xi_iii}
\end{equation}
In his PVM model, Heinz \cite{Heinz2018} has identified that $\mathit{\Xi}_{\rm III}\approx3.5$ in pipe flows. We adopt this estimate in the present study. Numerically solving the equations in (\ref{eq:Xi_iii}) with $\mathit{\Xi}_{\rm III}=3.5$ gives $b\approx0.28$ and $y_{\rm III}^*\approx0.55$.

Heinz also has proposed that $\mathit{\Xi}|_{y_{\rm III}^+}\approx3$ for channel flows, which gives $b\approx0.35$ and $y_{\rm III}^*\approx0.53$ at extreme Reynolds numbers.

Around $y_{\rm III}^+$ in ZPG TBLs, the log-law indicator function becomes
\begin{equation}
\mathit{\Xi}= y^+\frac{\sqrt{1-(y^*)^{3/2}}}{\ell_m^+}=\frac{\sqrt{1-(y^*)^{3/2}}}{\kappa\left({1-\frac{1}{2}{{y_{\rm log+}^*}^{3/2}}}\right)\left[1+\left(\frac{y^*}{b}\right)^{n}\right]^{-1/n}},
  \label{eq:b_TBL}
\end{equation}
where $\kappa=0.384$ and $n=3$. For ZPG TBLs, $\mathit{\Xi}|_{y_{\rm III}^+}$ is almost invariant at finite Reynolds numbers (Fig. \ref{fig:TBL_diag}). Therefore, we use the DNS case TBL-2k from Sillero et al. \cite{Sillero2013} and find $\mathit{\Xi}_{\rm III}=5.5$ (Fig. \ref{fig:TBL_diag}(a)). Solving the equations in (\ref{eq:Xi_iii}) gives $b\approx0.22$ and $y_{\rm III}^*\approx0.68$ for ZPG TBLs.

\section{\label{Append:sensitivity}Model parameter sensitivity}
Figure \ref{fig:para_error} assesses how sensitive the model predictions are to the model parameters for the DNS and PSP datasets of pipe flows listed in Table \ref{tab:cases}. The r.m.s. error is the root mean square of $u^+-u_{\rm model}^+$ over all data points of all pipe-flow DNS and PSP datasets in Table \ref{tab:cases}. Overall, the values set in the current model for each parameter are approximately those that minimize the r.m.s. error. In particular, the minimum in Fig. \ref{fig:para_error}(c) yields the estimate $\zeta=0.05\pm0.01$, and the minimum in Fig. \ref{fig:para_error}(f) is consistent with the choice $n=2$. Fig. \ref{fig:para_error}(b) reveals that the model prediction is rather sensitive to $y_m^+$, which depends on the $\kappa$ of ZPG TBLs due to Eq. (\ref{eq:yV_append}). Interestingly, the pipe-flow data indicate $\kappa=0.384-0.39$ for ZPG TBLs. In Fig. \ref{fig:para_error}(d), the change of $y_{\rm log-}^+$ corresponds to a variation of $\kappa$ due to the constraint imposed by Eq. (\ref{eq:ylog-append}).

Figs. \ref{fig:para_error}(e) and \ref{fig:para_error}(g) show that the model predictions are insensitive to $y_{\rm log+}^*$ and $r_c$. Part of this insensitivity is intrinsic, since neither parameter affects the profile appreciably; the remainder follows from the fact that changes in $y_{\rm log+}^*$ and $r_c$ are compensated by a corresponding change in $b$, as implied by Eq. (\ref{eq:b_pipe}). Although they seem to be quantitatively somewhat redundant, these two parameters capture the genuine multilayer structure of pipe flow---the very reason the present model retains them and holds them fixed. In the Cantwell model, the core layer is just omitted. 

\begin{acknowledgments}
We thank A. J. Smits, B. J. McKeon, I. Marusic, J. Jim\'enez, S. Pirozzoli, P. Schlatter, M. Lee, R. D. Moser, J. M. \"{O}sterlund, M. Vallikivi, J. Yao,  and S. Hoyas for sharing their datasets on the website. We are grateful to Y. Yamamoto and N. Furuichi for sharing their DNS and experimental data. Without the inspiration and verification from these data, the work in this paper would not have been possible. The author is indebted to Z. S. She for instructing him in the SED theory.
\end{acknowledgments}


\bibliography{MVP}

\end{document}